\documentclass[12pt,reqno]{amsart}
\usepackage[margin=1.25in,letterpaper]{geometry}
\usepackage{setspace}
\usepackage{lmodern}
\usepackage{mathtools,amssymb,amsthm,booktabs,tabularx,array,graphicx,microtype,xcolor}
\usepackage[numbers,sort&compress]{natbib}
\usepackage[font=small,labelfont=sc,labelsep=period,justification=centering]{caption}
\usepackage{hyperref}

\hypersetup{
  hidelinks,
  hypertexnames=false,
  bookmarksdepth=2,
  pdftitle={Higher-Order Deep Debiasing for Nonlinear Functionals of Regression},
  pdfauthor={Victor Chernozhukov and Chengchun Shi},
  pdfsubject={Higher-order deep debiasing for nonlinear regression functionals}
}

\allowdisplaybreaks[2]
\newcommand{\E}{\mathbb{E}}
\newcommand{\Var}{\operatorname{Var}}
\newcommand{\Cov}{\operatorname{Cov}}
\newcommand{\SD}{\operatorname{SD}}
\newcommand{\R}{\mathbb{R}}
\newcommand{\Pn}{\mathbb{P}_n}
\newcommand{\Un}{\mathbb{U}_n}
\newcommand{\ip}[2]{\langle #1,#2\rangle}
\newcommand{\norm}[1]{\lVert #1\rVert}
\newcommand{\op}{\mathrm{op}}

\newcommand{\ad}{\rightsquigarrow}
\newcommand{\ind}{\mathbf{1}}
\newcommand{\gh}{\widehat{g}}
\newcommand{\ah}{\widehat{\alpha}}
\newcommand{\Kh}{\widehat{K}}
\newcommand{\Pih}{\widehat{\Pi}}
\newcommand{\thh}{\widehat{\theta}}
\newcommand{\calT}{\mathcal{T}}
\newcommand{\calH}{\mathcal{H}}

\numberwithin{equation}{section}
\theoremstyle{plain}
\newtheorem{theorem}{Theorem}[section]
\newtheorem{proposition}[theorem]{Proposition}
\newtheorem{lemma}[theorem]{Lemma}
\newtheorem{corollary}[theorem]{Corollary}
\usepackage{etoolbox}
\theoremstyle{definition}
\newtheorem{remark}[theorem]{Remark}
\newtheorem{example}{Example}
\AtBeginEnvironment{remark}{\pushQED{\qed}}
\AtEndEnvironment{remark}{\popQED}
\AtBeginEnvironment{example}{\pushQED{\qed}}
\AtEndEnvironment{example}{\popQED}

\begin{document}

\title[Higher-Order Deep Debiasing for Nonlinear Functionals]{Higher-Order Deep Debiasing for Nonlinear Functionals of Regression}

\author[V. Chernozhukov]{Victor Chernozhukov}
\address{Department of Economics and Center for Statistics and Data Science, Massachusetts Institute of Technology, Cambridge, MA 02139, USA.}
\email{vchern@mit.edu}

\author[C. Shi]{Chengchun Shi}
\address{Department of Statistics, London School of Economics and Political Science, London WC2A 2AE, UK.}
\email{C.Shi7@lse.ac.uk}

\thanks{Revised December 16, 2026. We developed this paper in collaboration with Gemini Neon; the main formal results of the paper have been verified in Lean~4 using GPT-Astra~6.2. The authors take full responsibility for its contents.}

\subjclass[2020]{Primary 62G05, 62G20; secondary 62F12, 62P20}
\keywords{Debiased machine learning, higher-order U-statistics, nonlinear functionals, Jensen-debiased leave-one-out updates, bias-aware inference, generalized method of moments.}

\begin{abstract}
Smooth nonlinear functionals of conditional expectations arise in many statistical and econometric problems, including treatment-effect heterogeneity, McFadden consumer welfare, Shannon entropy, and smoothed optimal policy values. First-order Neyman-orthogonal scores remove first-order regularization bias in semiparametric two-step estimation using machine learning, but generally leave a quadratic remainder that can dominate sampling variation when the first-stage regression converges more slowly than $n^{-1/4}$.

This paper develops general $m$-th order deep debiasing U-statistic estimators (DDML-U) for smooth nonlinear functionals, with particular emphasis on a third-order construction (DDML-U3) that cancels the leading quadratic and cubic regression terms under exact working-space reproduction. Rather than projecting onto high-dimensional series bases, we project first-stage residuals onto a low-dimensional nonparametrically learned working space, with computation linear in sample size at fixed rank and explicit variance bounds under leverage and moment conditions. We also develop a Jensen-debiased leave-one-out estimator (DDML-JLOO), derive fast delete-one jackknife standard errors and one-sided sensitivity intervals under imperfect debiasing, and extend the methodology to nonlinear generalized method of moments.
\end{abstract}

\maketitle

\section{Introduction}\label{sec:intro}

Many structural and policy parameters of interest in econometrics and statistics take the form of smooth nonlinear functionals of an unknown conditional expectation $g_0(x) := \E[Y \mid X = x]$,
\begin{equation}\label{eq:nonlinear-target}
 \theta_0 := \E[\phi(W, g_0)],
\end{equation}
where $W$ denotes an observation containing covariates $X$ and outcome $Y$, and $g \mapsto \phi(W, g)$ is a smooth functional. This formulation encompasses direct pointwise functionals $\phi(W, g) = \phi(X, g(X))$, counterfactual functionals $\phi(W, g) = \phi(Z, g(1, Z))$ (where $X = (D, Z)$ separates a binary treatment indicator $D \in \{0, 1\}$ from controls $Z$), functionals of conditional average treatment effects $\phi(W, g) = \psi(g(1, Z) - g(0, Z))$, and outcome-weighted functionals $\phi(W, g) = Y\psi(g(X))$. The same formulation extends coordinate-wise to fixed-dimension nonlinear generalized method of moments (GMM) systems defined implicitly by $\E[\psi(W, \theta_0, g_0)] = 0$.

There are many potentially important empirical settings in which the target parameter is genuinely nonlinear in $g_0$, including measures of treatment-effect heterogeneity (Levy et al.~\cite{levy2021}), McFadden discrete-choice welfare (McFadden~\cite{mcfadden1974}), Shannon entropy and choice-probability functionals in dynamic discrete choice (Hotz and Miller~\cite{hotzmiller1993}; Sims~\cite{sims2003}; Mat\v{e}jka and McKay~\cite{matejka2015}), and smoothed optimal policy values (Whitehouse, Austern, and Syrgkanis~\cite{whitehouse2025}). In contrast to an unconditional expectation, estimation of~\eqref{eq:nonlinear-target} requires a first-stage estimate $\gh$ of $g_0$. When the covariate vector $X$ is high-dimensional, plugging a flexible machine-learning or nonparametric estimate $\gh$ directly into~\eqref{eq:nonlinear-target} induces both regularization bias and overfitting bias. Sample-split first-order Neyman-orthogonal scores (Chernozhukov et al.~\cite{dml,ceink2022}; ordinary debiased machine learning, DML) eliminate overfitting bias and first-order regularization bias, but leave quadratic, cubic, and higher-order bias terms with respect to the first-stage error $\delta_g := \gh - g_0$. Whenever $\gh$ converges to $g_0$ more slowly than $n^{-1/4}$, these nonlinear bias terms can dominate sampling variation and invalidate standard $\sqrt{n}$-asymptotic normality and confidence-interval coverage.

To see the source of this bias, consider the direct pointwise functional $\phi(W, g) = \phi(X, g(X))$ under sample splitting, where an auxiliary training sample $\calT$ yields the first-stage fit $\gh$ and an independent evaluation sample $W_1, \dots, W_n$ ($n \ge 3$) is used for second-stage estimation (extended to full-sample $K$-fold cross-fitting in Section~\ref{sec:inference}). Writing $\phi^{(r)} := \partial_g^r \phi(X, \gh(X))$ and expanding $\phi(X, g_0(X)) = \phi(X, \gh(X) - \delta_g(X))$ around $\gh$ yields
\begin{equation}\label{eq:taylor}
 \theta_0
 = \E[\phi^{(0)}]
   - \E[\phi^{(1)}\delta_g]
   + \tfrac{1}{2}\E[\phi^{(2)}\delta_g^2]
   - \tfrac{1}{6}\E[\phi^{(3)}\delta_g^3]
   + \tfrac{1}{24}\E[\phi^{(4)}(X, \widetilde{g})\delta_g^4],
\end{equation}
where $\phi^{(4)}(X,\widetilde g)$ denotes the segment average $4\int_0^1(1-t)^3\phi^{(4)}(X,\gh-t\delta_g)\,dt$ and expectations are conditional on $\calT$. Ordinary first-order DML cancels the linear term $-\E[\phi^{(1)}\delta_g]$ in~\eqref{eq:taylor}, leaving a conditional bias whose leading terms are quadratic, $-\tfrac{1}{2}\E[\phi^{(2)}\delta_g^2]$, and cubic, $+\tfrac{1}{6}\E[\phi^{(3)}\delta_g^3]$.

Removing these higher-order terms presents several challenges. First, nonlinear products of regression residuals can introduce bias through conditional outcome noise, while updating the regression inside a curved functional converts sampling variance of the update into mean bias. Second, when a low-dimensional working model only partially captures the regression error or has an estimated Gram matrix, debiasing leaves approximation and calibration errors that must be controlled. Third, counterfactual nonlinear functionals involve additional interactions between errors in the estimated regression and propensity score. Addressing these challenges while keeping sampling variability, boundary behavior, and computational cost under control motivates the methodology developed below.

The purpose of this paper is to develop a methodology and asymptotic theory for higher-order debiasing of smooth nonlinear functionals of regression. The present focus is on general $m$-th order star-shaped U-statistic estimators (DDML-U, with DDML-U$m$ denoting order $m$) for direct and counterfactual targets, with particular attention to the third-order ($m = 3$) construction (DDML-U3), which completes the quadratic remainder and removes the cubic regression term under exact reproduction. To keep computation linear in $n$ at fixed rank, we project first-stage residual signal onto a low-dimensional machine-learned working space $\calH_k$ spanned by $k$ basis functions (typically $k \in \{1, \dots, 4\}$). We also develop Jensen-debiased leave-one-out hybrids (DDML-JLOO and Causal DDML-JLOO) and clarify when boundary behavior favors U-statistics, establish an exact $O(nk^2)$ delete-one jackknife variance estimator that accounts for the higher-order variance components, construct one-sided bias-aware sensitivity intervals under signed bias budgets, and extend the estimators to fixed-dimension nonlinear GMM and generalized estimating equation systems with Hansen $J$-testing, allowing us to cover an even broader collection of applications.

On the theoretical side, we derive exact finite-sample conditional bias identities together with fixed-$k$ and growing-$k$ variance bounds and convergence rates. Under exact working-space reproduction, direct degree-$m$ estimation leaves a regression remainder of order $\|\delta_g\|_{m+1}^{m+1}$. For a counterfactual mean the corresponding rate also involves the propensity error. We establish pointwise oracle inference and consistent joint jackknife covariance estimation. The simulation experiments include a scalar Hotz--Miller inversion and three supplementary designs.

\subsection*{Relationship to the Literature}

The estimators developed here build on the theory of higher-order influence functions (HOIFs) introduced by Robins, Li, Tchetgen, and van der Vaart~\cite{robins2008} and Robins, Li, Mukherjee, Tchetgen Tchetgen, and van der Vaart~\cite{robins2017}, together with numerically stable and adaptive refinements by Bonvini and Kennedy~\cite{bonvini2022} and Liu and Li~\cite{liu2023}. For quadratic functionals such as $\E[g_0(X)^2]$, higher-order U-statistics enter through chain-shaped kernels that correct estimated Gram matrices. For general smooth nonlinear functionals, our order-3 construction introduces star-shaped kernels that cancel cubic regression bias under exact reproduction, paired with chain-shaped propensity corrections. In related work, Mackey, Syrgkanis, and Zadik~\cite{mackey2018} establish the $n^{-1/(2m+2)}$ rate conditions of $m$-th order Neyman orthogonality, Bonhomme, Jochmans, Newey, and Weidner~\cite{bonhomme2026} develop higher-order Neyman orthogonality in parametric moment-condition models (where the \emph{finite-dimensional} nuisance structure permits analytic moment expansions), and Escanciano and Terschuur~\cite{escanciano2026} analyze second-order orthogonal corrections selected under a variance budget.

Lipkovitz~\cite{lipkovitz2026} obtains higher-order Neyman orthogonality by exploiting the structure of difference-in-differences and related treatment designs. Under suitable restrictions on the outcome regression and covariate distributions, her estimator remains consistent whenever any one of several nuisance functions is correctly specified. This multiple cancellation property delivers higher-order orthogonality without requiring additional higher-order bias corrections.

Our low-dimensional learned working space $\calH_k$ induces a working parametric model with the direct and joint counterfactual bias orders described in Remark~\ref{rem:working-parametric} and an explicit orthogonal remainder outside it. Related learned-kernel and multi-step debiasing ideas appear in narrower settings that we have analyzed, including second-order debiasing for linear functionals (Chernozhukov and Shi~\cite{ddml2026}, where an exact projection terminates at order~2 by idempotence) and iterative Bellman-residual debiasing in sequential off-policy evaluation (Shi, Wan, Chernozhukov, and Song~\cite{shi2021}). Smooth nonlinear functionals $\E[\phi(W, g_0)]$ raise additional issues, namely higher-order nonlinearity bias, an $O(k/n)$ Jensen bias in leave-one-out regression updates, and counterfactual cubic mixed bias, which motivate the star-shaped U-statistics and DDML-JLOO hybrids studied in this paper.

Finally, the inference and sensitivity procedures combine classical Hoeffding U-statistic variance decompositions (Hoeffding~\cite{hoeffding}) and Efron--Stein jackknife variance bounds (Efron and Stein~\cite{efronstein}) with omitted-variable sensitivity calibration (Chernozhukov et al.~\cite{sensitivity}) and bias-enlarged confidence intervals (Knafl, Sacks, and Ylvisaker~\cite{knafl1985}; Donoho~\cite{donoho1994}; Bull~\cite{bull2012}). When $\phi$ is globally convex or concave in $g$, the sign of the leading quadratic approximation bias is known. If the remaining terms are controlled at the standard-error scale, the corresponding interval needs widening on only one side.

\subsection*{Notation}

In what follows, throughout Sections~\ref{sec:estimators}--\ref{sec:theory}, all expectations $\E[\cdot]$, variances $\Var(\cdot)$, covariances $\Cov(\cdot)$, and $L^q(P_X)$ norms $\norm{f}_q := (\E[|f(X)|^q])^{1/q}$ ($1 \le q < \infty$) and $\norm{f}_\infty := \operatorname{ess\,sup}_x |f(x)|$ are taken conditional on the auxiliary training sample $\calT$ unless stated otherwise. For a linear operator $A$ on $L^2(P_X)$, we write $\norm{A}_{\op} := \sup_{\norm{f}_2 \le 1}\norm{Af}_2$ for its operator norm, and $\ip{f}{h} := \E[f(X)h(X)]$ denotes the $L^2(P_X)$ inner product.

We write $a_n \lesssim b_n$ when $a_n \le C b_n$ for a universal constant $C > 0$ independent of $n$ and $k$, and $a_n \asymp b_n$ when both $a_n \lesssim b_n$ and $b_n \lesssim a_n$ hold. Weak convergence in distribution is denoted by $\ad$, empirical averages over the $n$ evaluation observations by $\Pn f := n^{-1}\sum_{i=1}^n f(W_i)$, and ordered distinct-index U-averages over $r$-tuples by $\Un^{(r)} f := (n)_r^{-1}\sum_{i_1,\dots,i_r\,\mathrm{dist.}} f(W_{i_1}, \dots, W_{i_r})$, where $(n)_r := n(n-1)\cdots(n-r+1)$ is the falling factorial. A summary of recurring symbols is collected in Appendix~\ref{app:notation}.

\subsection*{Organization}

The paper is organized as follows. Section~\ref{sec:estimators} introduces the four canonical examples, explains the higher-order debiasing mechanisms, and presents the scalar estimators: direct and counterfactual order-3 deep debiasing, low-dimensional learned kernels, the DDML-JLOO and Causal DDML-JLOO hybrids, fast $O(nk^2)$ jackknife standard errors and cross-fitting, the general $m$-th order construction, and one-sided bias-aware sensitivity intervals. Section~\ref{sec:gmm} extends these methods to fixed-dimension GMM and generalized estimating equations. Section~\ref{sec:sim} reports three simulation experiments covering the four scalar benchmarks, counterfactual boundary-pole stability, and Hotz--Miller dynamic discrete choice GMM. Section~\ref{sec:theory} establishes the formal asymptotic and finite-sample theory for the estimators in Sections~\ref{sec:estimators} and~\ref{sec:gmm}. Section~\ref{sec:conclusion} compares the framework with related literature, summarizes practical guidelines, and notes directions for future work. The deferred appendix provides notation, additional discussion, and implementation remarks (Appendix~\ref{app:notation}), all proofs together with the general universal $Y$-dependent expansion DDML-GU (Appendix~\ref{app:proofs}), and three supplementary simulation designs (Appendix~\ref{app:extra-sim}).
The companion paper by Chernozhukov and Shi~\cite{ddmlguide} provides additional empirical motivation, step-by-step implementation guidance, empirical applications, and calibrated computational experiments.

\section{Higher-Order Deep Debiasing for Nonlinear Functionals}\label{sec:estimators}

This section and Section~\ref{sec:gmm} present the estimators, their debiasing mechanisms, and practical implementation trade-offs under standard moment and regularity conditions; all formal theorems, propositions, and exact assumptions are consolidated in Section~\ref{sec:theory}. Recall from Section~\ref{sec:intro} that $\Un^{(r)} f = (n)_r^{-1}\sum_{i_1,\dots,i_r\,\mathrm{dist.}} f(W_{i_1},\dots,W_{i_r})$ denotes the distinct-observation U-statistic average over the evaluation sample. Restricting every sum to distinct indices is the basic device behind all of our bias calculations: because evaluation observations with distinct indices are independent given the training sample $\calT$, their expectations factor and prevent own-observation bias.

\subsection{Canonical nonlinear functionals}\label{sec:econ-examples}

We focus on four canonical nonlinear functionals of $g_0$ that illustrate different settings and curvature regimes.

\begin{example}[Explained variation and treatment-effect heterogeneity]\label{ex:variance}
A basic measure of heterogeneity is the regression second moment $\theta_0 = \E[g_0(X)^2]$, which determines explained variation, average conditional variance $\E[\Var(Y \mid X)] = \E[Y^2] - \E[g_0(X)^2]$, and the standard deviation $\SD(g_0(X)) = (\E[g_0(X)^2] - \E[g_0(X)]^2)^{1/2}$. In a two-arm causal setting with conditional average treatment effect $\tau_0(Z) := g_0(1, Z) - g_0(0, Z)$, the analogous quadratic functional $\E[\tau_0(Z)^2]$ identifies the treatment-effect standard deviation $\SD(\tau_0(Z)) = (\E[\tau_0(Z)^2] - \E[\tau_0(Z)]^2)^{1/2}$ (Levy et al.~\cite{levy2021}), expressing heterogeneity in the same units as the average treatment effect. Because $\phi''(g) = 2$ is constant and all higher derivatives vanish ($\phi^{(r)} \equiv 0$ for $r \ge 3$), quadratic functionals isolate the quadratic term and Gram-matrix estimation error without cubic or higher-order Taylor terms.
\end{example}

\begin{example}[McFadden consumer welfare]\label{ex:mcfadden}
In a binary logit choice model (McFadden~\cite{mcfadden1974}) with an outside option normalized to zero utility and systematic utility $v(X)$ for the inside option, the choice probability is $g_0(X) = e^{v(X)}/(1 + e^{v(X)}) \in (0, 1)$. Expected consumer surplus (up to the marginal utility of income) equals the expected inclusive value $\E[\log(1 + e^{v(X)})] = \E[-\log(1 - g_0(X))]$, a direct nonlinear functional of $g_0(X)$. Under a binary policy intervention $D \in \{0, 1\}$, the counterfactual welfare change $\Delta W = \E[-\log(1 - g_0(1, Z))] - \E[-\log(1 - g_0(0, Z))]$ is a difference of two single-arm counterfactual functionals of the form $\E[\phi(Z, g_0(d, Z))]$. Here $\phi(g) = -\log(1 - g)$ is strictly convex with derivatives $\phi^{(r)}(g) = (r - 1)!/(1 - g)^r > 0$ for all $r \ge 1$, so both curvature $\phi''(g) = (1 - g)^{-2}$ and skewness $\phi'''(g) = 2(1 - g)^{-3}$ vary across covariates and diverge near the upper boundary $g = 1$.
\end{example}

\begin{example}[Expected Shannon entropy]\label{ex:entropy}
For a binary outcome $Y \in \{0, 1\}$ with conditional probability $g_0(X) = \Pr(Y = 1 \mid X) \in (0, 1)$, expected conditional Shannon entropy is $\theta_0 = \E[H(g_0(X))]$ with $H(g) := -g\log g - (1 - g)\log(1 - g)$. It measures the value of information carried by $X$ about $Y$ through the mutual information $H(\E[Y]) - \E[H(g_0(X))]$, and also arises in dynamic discrete choice inversion and rational-inattention models (Hotz and Miller~\cite{hotzmiller1993}; Sims~\cite{sims2003}; Mat\v{e}jka and McKay~\cite{matejka2015}). Unlike McFadden welfare, $H(g)$ is strictly concave with $H''(g) = -[g(1 - g)]^{-1} < 0$ and $H'''(g) = (1 - 2g)/[g(1 - g)]^2$, so curvature diverges symmetrically near both boundaries $g = 0$ and $g = 1$ while skewness changes sign at $g = 1/2$. Because $H^{(4)}(g)$ diverges near both poles, local Taylor accuracy depends sensitively on the expansion point when the pilot fit is heavily biased.
\end{example}

\begin{example}[Smoothed optimal policy value]\label{ex:policy}
When $g_0(X) \in \R$ represents a conditional payoff (or, in a two-arm setting, a conditional average treatment effect) compared against a decision threshold $c$, the optimal policy value $\E[\max(g_0(X) - c, 0)]$ has a kink at $g_0(X) = c$. Replacing the kink with log-sum-exp smoothing at temperature $\tau > 0$ yields the entropy-regularized policy value $\theta_0 = \E[\tau\log(1 + e^{(g_0(X) - c)/\tau})]$ (Whitehouse, Austern, and Syrgkanis~\cite{whitehouse2025}). This functional is globally convex and smooth on all of $\R$, with $\phi''(g) = \tau^{-1}\sigma_\tau(g)(1 - \sigma_\tau(g))$, where $\sigma_\tau(g) := (1 + e^{-(g - c)/\tau})^{-1}$ is the soft assignment probability. Unlike the boundary-pole functionals in Examples~\ref{ex:mcfadden} and~\ref{ex:entropy}, its curvature and higher derivatives are concentrated locally around the decision boundary $g_0 \approx c$, and smaller values of $\tau$ increase the size of derivatives across every order $m$.
\end{example}

For simplicity, Examples~\ref{ex:variance}--\ref{ex:policy} and this section focus on a single regression function or a single counterfactual arm. Functionals depending on multiple regression functions or multi-valued treatments (such as $\E[\tau_0(Z)^2]$ and $\SD(\tau_0(Z))$ in Example~\ref{ex:variance}, which involve products of two arm-specific regressions) require arm-specific residuals and mixed directional derivatives. Section~\ref{sec:gmm} treats systems of nonlinear moment conditions (GMM and GEE) depending on one or more parallel regression nuisances $g_0 = (g_{0,1}, \dots, g_{0,q})'$. General targets $\E[\phi(W, g_0)]$ that depend directly on the outcome $Y$ (such as nonlinear policy targets or propensity-weighted outcomes) are treated by the universal expansion in Appendix~\ref{app:universal-mth}. For additional motivations, empirical examples, and calibrated computational experiments covering these functionals, see the companion guide by Chernozhukov and Shi~\cite{ddmlguide}.

\subsection{Core mechanisms and overview of the debiasing architecture}\label{sec:mechanisms}

We begin by developing the main ideas for correcting the higher-order bias terms in~\eqref{eq:taylor}, which motivate the proposed estimators. Throughout Sections~\ref{sec:estimators}--\ref{sec:theory}, an auxiliary training sample $\calT$ is used to estimate the first-stage regression $\gh$ and a low-dimensional working space $\calH_k = \operatorname{span}\{b_1, \dots, b_k\}$ spanned by a $k$-vector of basis functions $b(x) := (b_1(x), \dots, b_k(x))'$, while the second-stage estimator of $\theta_0$ is computed on the independent evaluation sample $W_1, \dots, W_n$ ($n \ge 3$). Write $\widehat{\varepsilon}_i := Y_i - \gh(X_i)$ for the first-stage residual, which satisfies $\E[\widehat{\varepsilon}_i \mid X_i] = -\delta_g(X_i)$ conditional on $\calT$, and $\phi_i^{(r)} := \partial_g^r \phi(X_i, \gh(X_i))$.

Correcting the quadratic and cubic terms in the expansion~\eqref{eq:taylor} is not straightforward. A direct attempt to estimate $\delta_g(X_i)^2$ by squaring the own first-stage residual $\widehat{\varepsilon}_i$ fails because
\begin{equation}\label{eq:own-residual-leak}
 \E[\widehat{\varepsilon}_i^2 \mid X_i] = \delta_g(X_i)^2 + \Var(Y_i \mid X_i),
\end{equation}
which contaminates the bias correction with the unknown conditional outcome variance $\Var(Y_i \mid X_i)$. To estimate nonlinear products of first-stage errors without own-observation variance bias, we borrow independent proxies for $-\delta_g(X_i)$ from other observations in the evaluation sample by projecting their residuals onto the low-dimensional working space $\calH_k$.

To formalize this projection, we use a finite-rank \emph{projection kernel}: a two-argument weighting function that expresses population linear regression onto $b(X)$ as an expectation over $X$. Specifically, letting $\Sigma_{\calH} := \E[b(X)b(X)' \mid \calT]$ denote the population Gram matrix of $b$ and $W_{\calH}$ a training-sample estimate of $\Sigma_{\calH}^{-1}$, the population projection kernel $K$, its $L^2(P_X)$ orthogonal projection $\Pi$ onto $\calH_k$, and their training-sample counterparts $\Kh$ and $\Pih$ are defined by
\begin{align}\label{eq:kernel-proj-def}
 K(x, x') &:= b(x)'\Sigma_{\calH}^{-1} b(x'), & (\Pi f)(x) &:= \E[K(x, X) f(X) \mid \calT], \nonumber\\
 \Kh(x, x') &:= b(x)' W_{\calH} b(x'), & (\Pih f)(x) &:= \E[\Kh(x, X) f(X) \mid \calT].
\end{align}
Intuitively, $(\Pi f)(x) = b(x)'\Sigma_{\calH}^{-1}\E[b(X)f(X) \mid \calT]$ is simply the population linear regression of $f(X)$ on $b(X)$ evaluated at $x$, and the fitted kernel operator $\Pih$ replaces $\Sigma_{\calH}^{-1}$ by its training-sample estimate $W_{\calH}$. Because $\Kh$ is built from the basis $b$ of $\calH_k$, the operator $\Pih$ acts only inside $\calH_k$ and vanishes on $\calH_k^\perp$, so $\Pih = \Pi\Pih\Pi$.

\begin{figure}[!htbp]
\centering
\includegraphics[width=0.76\linewidth]{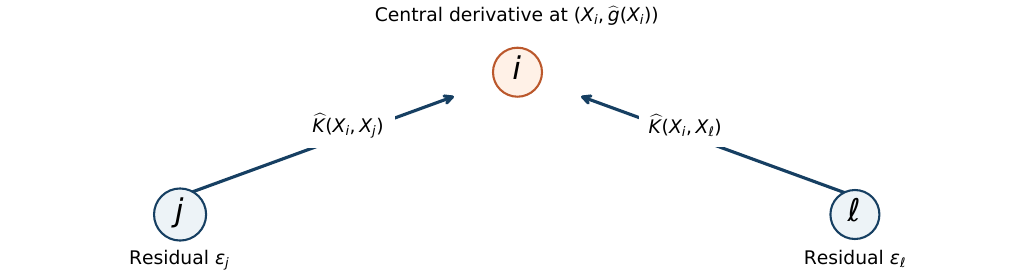}
\caption{How three observations enter the order-3 correction. Observation $i$ supplies the point at which we evaluate the derivative. The other two observations supply $\Kh(X_i,X_j)\widehat{\varepsilon}_j$ and $\Kh(X_i,X_\ell)\widehat{\varepsilon}_\ell$. Conditional on $X_i$ and the training sample, the two terms are independent and each has mean $-(\Pih\delta_g)(X_i)$.}
\label{fig:star-kernel}
\end{figure}

Conditional on $(X_i, \calT)$, a kernel-weighted residual $\Kh(X_i, X_j)\widehat{\varepsilon}_j$ from another observation $j \ne i$ is independent of $\widehat{\varepsilon}_i$ and has mean $-(\Pih\delta_g)(X_i)$. Pairing $\widehat{\varepsilon}_i$ with another observation $j \ne i$ yields a pairwise (order-2) U-statistic that removes the leading quadratic bias inside the working space $\calH_k$. Borrowing two other observations $j$ and $\ell$ ($i, j, \ell$ all distinct) produces a \emph{star-shaped} triple U-statistic centered at observation $i$, as illustrated in Figure~\ref{fig:star-kernel}, where $\Kh(X_i, X_j)\widehat{\varepsilon}_j$ and $\Kh(X_i, X_\ell)\widehat{\varepsilon}_\ell$ serve as conditionally independent proxies for $-(\Pih\delta_g)(X_i)$ and permit estimation of both $(\Pih\delta_g(X_i))^2$ and $\delta_g(X_i)(\Pih\delta_g(X_i))^2$ without own-observation (``diagonal'') variance bias.

We say that the working space achieves \emph{exact regression bias recovery} when $\delta_g \in \calH_k$ (equivalently $\Pi\delta_g = \delta_g$), and that the fitted kernel achieves \emph{exact reproduction} when $\Pih\delta_g = \delta_g$. In general, because $\Pih = \Pi\Pih\Pi$, the remaining error $(I - \Pih)\delta_g$ splits into two transparent pieces:
\begin{equation}\label{eq:repro-decomp}
 \underbrace{(I - \Pih)\delta_g}_{\text{reproduction error}}
 =
 \underbrace{(I - \Pi)\delta_g}_{\text{approximation error}}
 +
 \underbrace{(\Pi - \Pih)\Pi\delta_g}_{\text{Gram estimation error}}.
\end{equation}
The first component, $\delta_g^\perp := (I - \Pi)\delta_g$, is the part of $\delta_g$ outside $\calH_k$. The second lies inside $\calH_k$ and is controlled by the Gram estimation error $\omega_{\calH} := \norm{\Pi - \Pih}_{\op}$. Exact regression bias recovery (namely $\delta_g \in \calH_k$) together with an exact Gram matrix ($\omega_{\calH} = 0$) gives exact reproduction. \emph{Crucially}, rather than taking $b(x)$ from a prespecified growing sieve, \emph{we learn $b(x)$ itself on the training sample using machine learning} (Section~\ref{sec:rank1}), keeping $k$ small and avoiding the curse of dimensionality, variance inflation, and Gram-matrix ill-conditioning typical of ordered sieves.

For direct nonlinear functionals, moving from order~2 to order~3 addresses two separate sources of remaining bias.

\emph{First, cubic nonlinearity bias.} Even when the fitted kernel operator exactly reproduces the regression error ($\Pih\delta_g = \delta_g$), order-2 debiasing removes the quadratic Taylor term but generally leaves the cubic bias $+\tfrac{1}{6}\E[\phi^{(3)}\delta_g^3]$, which still requires $\norm{\delta_g}_3 = o_p(n^{-1/6})$. A triple correction pairing $\phi_i^{(3)}\widehat{\varepsilon}_i$ with two independent residual proxies replaces this cubic term by
\[
 \frac{1}{6}\E\!\left[\phi^{(3)}\delta_g\big(\delta_g^2 - (\Pih\delta_g)^2\big)\right],
\]
which vanishes identically under exact reproduction. The remaining fourth-order Taylor bias is then negligible on the root-$n$ scale whenever $\norm{\delta_g}_4 = o_p(n^{-1/8})$.

\emph{Second, residual quadratic bias under imperfect projection.} The conditional expectation of the pairwise correction is $+\tfrac{1}{2}\E[\phi^{(2)}\delta_g(\Pih\delta_g)]$. Combining it with the quadratic bias of ordinary DML leaves
\[
 -\frac{1}{2}\E\!\left[\phi^{(2)}\delta_g(I - \Pih)\delta_g\right].
\]
For a fixed regression error, this remainder is generally linear in the reproduction error~\eqref{eq:repro-decomp}. Even with an exact Gram matrix ($\omega_{\calH} = 0$), varying local curvature $\phi^{(2)}(X, \gh(X))$ means that the curvature-weighted product $\E[\phi^{(2)}(\Pi\delta_g)\delta_g^\perp]$ of the projected and orthogonal error components need not vanish. Likewise, under exact regression bias recovery (namely $\delta_g \in \calH_k$) with an estimated Gram matrix, the bias scales linearly in $\omega_{\calH}$. Doubling the pairwise correction and subtracting a star-shaped triple correction completes the weighted square, leaving
\[
 -\frac{1}{2}\E\!\left[\phi^{(2)}\big((I - \Pih)\delta_g\big)^2\right].
\]
The remaining quadratic bias is therefore second-order in the combined reproduction error~\eqref{eq:repro-decomp}.

For counterfactual nonlinear functionals, estimation of the propensity score introduces additional interactions between the regression and propensity errors. Section~\ref{sec:order3} develops the corresponding corrections after introducing the counterfactual estimation framework.

Two practical points matter in finite samples. Learning a small working space $\calH_k$ ($k \in \{1, \dots, 4\}$) from training residuals limits both the sampling variability of the residual proxies and the computational cost of higher-order corrections. Alternatively, updating the regression before evaluating a nonlinear score introduces bias through the variability of the update and can create instability near probability boundaries. Sections~\ref{sec:order3}--\ref{sec:bias-aware} construct the direct and counterfactual order-3 estimators, the learned working space, the Jensen-debiased leave-one-out hybrids, fast jackknife inference, the general $m$-th order extension, and one-sided sensitivity intervals.

\subsection{Direct and counterfactual order-3 deep debiasing}\label{sec:order3}

Consider first the direct pointwise target $\theta_0 = \E[\phi(X, g_0(X))]$. Recall that $\gh$ is fitted on the training sample $\calT$ with error $\delta_g := \gh - g_0$. The evaluation residual $\widehat{\varepsilon}_i := Y_i - \gh(X_i)$ then has conditional mean $-\delta_g(X_i)$ given $(X_i, \calT)$, and we write $\phi_i^{(r)} := \partial_g^r \phi(X_i, \gh(X_i))$ for the $r$-th derivative evaluated at $\gh$.

Using the independent residual proxies introduced in Section~\ref{sec:mechanisms}, we construct the direct order-1, order-2, and order-3 estimators as follows. Each correction averages over distinct evaluation records, with derivatives evaluated at the training fit $\gh$:
\begin{align}
 \thh^{(1)} &:= \frac{1}{n}\sum_{i=1}^n \big\{\phi_i^{(0)} + \phi_i^{(1)}\widehat{\varepsilon}_i\big\}, \label{eq:est1}\\
 \thh^{(2)} &:= \thh^{(1)} + \frac{1}{2}\,\Un^{(2)}\big[\phi_i^{(2)}\Kh(X_i, X_j)\widehat{\varepsilon}_i\widehat{\varepsilon}_j\big], \label{eq:est2}\\
 \thh^{(3)} &:= \thh^{(1)}
   + \Un^{(2)}\big[\phi_i^{(2)}\Kh(X_i, X_j)\widehat{\varepsilon}_i\widehat{\varepsilon}_j\big]
   - \frac{1}{2}\,\Un^{(3)}\big[\phi_i^{(2)}\Kh(X_i, X_j)\Kh(X_i, X_\ell)\widehat{\varepsilon}_j\widehat{\varepsilon}_\ell\big] \nonumber\\
  &\qquad\quad + \frac{1}{6}\,\Un^{(3)}\big[\phi_i^{(3)}\Kh(X_i, X_j)\Kh(X_i, X_\ell)\widehat{\varepsilon}_i\widehat{\varepsilon}_j\widehat{\varepsilon}_\ell\big]. \label{eq:est3}
\end{align}
In~\eqref{eq:est3}, the pairwise coefficient is doubled relative to~\eqref{eq:est2} so that, together with the negative triple term, it implements weighted quadratic completion. The final triple term supplies the cubic correction. Both triple sums share a common center $i$ and two distinct leaves $j$ and $\ell$ (Figure~\ref{fig:star-kernel}), avoiding own-observation diagonal bias (of order $O(k/n)$, revisited in Section~\ref{sec:jloo}). Corollary~\ref{prop:bias-direct} in Section~\ref{sec:theory-order3} establishes the exact finite-sample conditional bias identities~\eqref{eq:bias2-direct}--\eqref{eq:bias3-direct} for $\thh^{(2)}$ and $\thh^{(3)}$ (summarized in Table~\ref{tab:order123}, Section~\ref{sec:conclusion}).

\subsubsection*{Counterfactual nonlinear functionals with unknown propensity}

We now turn to counterfactual targets $\theta_0 = \E[\phi(Z, g_0(1, Z))]$, where the outcome $Y$ is observed only for treated units ($D = 1$). Abbreviate $g_0(z) := g_0(1, z) = \E[Y \mid D = 1, Z = z]$ for the treated regression, $e_0(z) := \Pr(D = 1 \mid Z = z)$ for the true propensity score, and $\ah_i := D_i / \widehat{e}(Z_i)$ for the estimated inverse-propensity weight. Write $A_i := \ah_i - 1$ for the balance discrepancy of observation $i$ (with conditional mean $\widetilde{\delta}_\alpha(Z_i) := e_0(Z_i)/\widehat{e}(Z_i) - 1$ given $(Z_i, \calT)$), and write $D_i\widehat{\varepsilon}_i := D_i(Y_i - \gh(Z_i))$ so that $Y_i$ is evaluated only on treated units.
Under standard unconfoundedness and consistency, this statistical target identifies the counterfactual functional $\E[\phi(Z, \E[Y(1) \mid Z])]$.

To borrow copies of $\delta_g(z)$ without introducing propensity error into the kernel, we construct the correction kernel $\Kh_1(z, z') = b(z)'W_{\calH,1} b(z')$ directly on the treated arm with $W_{\calH,1} \approx \E[D b(Z)b(Z)']^{-1}$. Its associated projection operator is $(\Pih_1 f)(z) := \E[D \Kh_1(z, Z)f(Z)]$, and the corresponding treated-arm orthogonal projection onto $\calH_k$ is $(\Pi_1 f)(z) := b(z)'\E[D b(Z)b(Z)']^{-1}\E[D b(Z)f(Z)]$. Conditional on $(Z_i = z, \calT)$, the kernel-weighted treated residual has mean $\E[\Kh_1(z, Z_j)D_j\widehat{\varepsilon}_j \mid \calT] = -(\Pih_1\delta_g)(z)$, free of the fitted propensity score. On a calibration sample of size $N_G$, the empirical Gram matrix is $N_G^{-1}\sum_{i=1}^{N_G}D_i b(Z_i)b(Z_i)'$: dividing by the full sample size $N_G$ rather than the treated count automatically incorporates the treatment probability $e_0(Z)$.

Using $\Kh_1$, the order-1 and order-2 counterfactual estimators are
\begin{align}
 \thh_{\rm c}^{(1)} &:= \frac{1}{n}\sum_{i=1}^n \big\{\phi_i^{(0)} + \ah_i\phi_i^{(1)}\widehat{\varepsilon}_i\big\}, \label{eq:c-est1}\\
 \thh_{\rm c}^{(2)} &:= \thh_{\rm c}^{(1)}
   - \Un^{(2)}\big[A_i\phi_i^{(1)}\Kh_1(Z_i, Z_j)D_j\widehat{\varepsilon}_j\big]
   + \frac{1}{2}\,\Un^{(2)}\big[\ah_i\phi_i^{(2)}\widehat{\varepsilon}_i\Kh_1(Z_i, Z_j)D_j\widehat{\varepsilon}_j\big]. \label{eq:c-est2}
\end{align}
The first-order counterfactual score~\eqref{eq:c-est1} contains the bilinear mixed bias $-\E[\widetilde{\delta}_\alpha\phi^{(1)}\delta_g]$ between the propensity and regression errors. The first correction in~\eqref{eq:c-est2} reduces this term to
\[
 -\E\big[\widetilde{\delta}_\alpha\phi^{(1)}(I - \Pih_1)\delta_g\big],
\]
which is the usual propensity-regression interaction present even for linear functionals.

For nonlinear functionals, however, the pairwise curvature correction in~\eqref{eq:c-est2} creates an additional bias channel. Because
\[
 \E[\ah_i\widehat{\varepsilon}_i \mid Z_i, \calT] = -\big(1 + \widetilde{\delta}_\alpha(Z_i)\big)\delta_g(Z_i),
\]
and the treated-arm residual proxy has conditional mean $-(\Pih_1\delta_g)(Z_i)$, the curvature correction in~\eqref{eq:c-est2} has conditional expectation
\[
 \frac{1}{2}\E\!\left[(1 + \widetilde{\delta}_\alpha)\phi^{(2)}\delta_g(\Pih_1\delta_g)\right].
\]
The component without $\widetilde{\delta}_\alpha$ is the direct analogue of the pairwise quadratic correction. The additional component
\[
 \frac{1}{2}\E\!\left[\widetilde{\delta}_\alpha\phi^{(2)}\delta_g(\Pih_1\delta_g)\right]
\]
is a propensity-induced cubic mixed bias: it carries one power of the propensity error and two powers of the regression error, persists even under exact treated-arm reproduction ($\Pih_1\delta_g = \delta_g$), and has no analogue for linear functionals. Removing this interaction alongside a further treated-arm chain step and the two direct nonlinear corrections yields the order-3 counterfactual estimator:
\begin{align}
 \thh_{\rm c}^{(3)} &:= \thh_{\rm c}^{(1)}
   - 2\,\Un^{(2)}\big[A_i\phi_i^{(1)}\Kh_1(Z_i, Z_j)D_j\widehat{\varepsilon}_j\big]
   + \Un^{(3)}\big[A_i\phi_i^{(1)}\Kh_1(Z_i, Z_j)D_j\Kh_1(Z_j, Z_\ell)D_\ell\widehat{\varepsilon}_\ell\big] \nonumber\\
  &\quad + \Un^{(2)}\big[\ah_i\phi_i^{(2)}\widehat{\varepsilon}_i\Kh_1(Z_i, Z_j)D_j\widehat{\varepsilon}_j\big]
   - \frac{1}{2}\,\Un^{(3)}\big[\phi_i^{(2)}\Kh_1(Z_i, Z_j)\Kh_1(Z_i, Z_\ell)D_j\widehat{\varepsilon}_j D_\ell\widehat{\varepsilon}_\ell\big] \nonumber\\
  &\quad - \Un^{(3)}\big[A_i\phi_i^{(2)}\Kh_1(Z_i, Z_j)\Kh_1(Z_i, Z_\ell)D_j\widehat{\varepsilon}_j D_\ell\widehat{\varepsilon}_\ell\big] \nonumber\\
  &\quad + \frac{1}{6}\,\Un^{(3)}\big[\ah_i\phi_i^{(3)}\widehat{\varepsilon}_i\Kh_1(Z_i, Z_j)\Kh_1(Z_i, Z_\ell)D_j\widehat{\varepsilon}_j D_\ell\widehat{\varepsilon}_\ell\big]. \label{eq:c-est3}
\end{align}
The first line of~\eqref{eq:c-est3} applies a second treated-arm chain step, reducing the bilinear mixed bias to $-\E[\widetilde{\delta}_\alpha\phi^{(1)}(I - \Pih_1)^2\delta_g]$. The second line implements weighted quadratic completion, leaving $-\tfrac{1}{2}\E[\phi^{(2)}((I - \Pih_1)\delta_g)^2]$. The third line cancels the leading propensity-induced cubic interaction; combined with the doubled pairwise curvature term in the second line, it leaves the net mixed curvature remainder
\[
 \E\big[\widetilde{\delta}_\alpha\phi^{(2)}(\Pih_1\delta_g)(I - \Pih_1)\delta_g\big],
\]
which vanishes under exact treated-arm reproduction. The final line supplies the cubic nonlinearity correction. Corollary~\ref{prop:bias-causal} in Section~\ref{sec:theory-order3} establishes the exact finite-sample conditional bias identity~\eqref{eq:bias3-causal} for $\thh_{\rm c}^{(3)}$; under exact treated-arm reproduction ($\Pih_1\delta_g = \delta_g$), all terms of total degree at most three in the regression and propensity errors vanish, leaving only fourth-order remainders $\widetilde{\delta}_\alpha\delta_g^3$ and $\delta_g^4$. Table~\ref{tab:cf-blocks} summarizes the four correction blocks of~\eqref{eq:c-est3}.

\begin{table}[!htbp]
\centering\small
\caption{Four correction blocks in the order-3 counterfactual estimator $\thh_{\rm c}^{(3)}$ in~\eqref{eq:c-est3}.}
\label{tab:cf-blocks}
\footnotesize\setlength{\tabcolsep}{4pt}\begin{tabularx}{\linewidth}{@{}>{\raggedright\arraybackslash}p{0.28\linewidth}>{\raggedright\arraybackslash}p{0.34\linewidth}>{\raggedright\arraybackslash}X@{}}
\toprule
Bias component & Correction block in~\eqref{eq:c-est3} & Leading remaining bias \\
\midrule
Bilinear propensity--regression bias & Line~1: two-link treated-arm chain correction & $-\E[\widetilde{\delta}_\alpha\phi^{(1)}(I - \Pih_1)^2\delta_g]$ \\
Residual quadratic bias & Line~2: weighted quadratic completion & $-\tfrac{1}{2}\E[\phi^{(2)}((I - \Pih_1)\delta_g)^2]$ \\
Propensity-induced cubic mixed bias & Line~3 (with doubled Line~2 pairwise term): propensity-weighted star correction & $\E[\widetilde{\delta}_\alpha\phi^{(2)}(\Pih_1\delta_g)(I - \Pih_1)\delta_g]$ \\
Cubic nonlinearity bias & Line~4: cubic star correction & $\tfrac{1}{6}\E[\phi^{(3)}\delta_g(\delta_g^2 - (\Pih_1\delta_g)^2)]$ \\
\bottomrule
\end{tabularx}
\end{table}

In terms of computation, for any rank-$k$ kernel $\Kh(x, x') = b(x)'W_{\calH}b(x')$, define the $k$-vectors and $k \times k$ matrix aggregates
\begin{equation}\label{eq:comp-aggregates}
 z_j := W_{\calH}b(X_j)\widehat{\varepsilon}_j,
 \qquad
 S_1 := \sum_{j=1}^n z_j,
 \qquad
 S_2 := \sum_{j=1}^n z_j z_j',
\end{equation}
replacing $z_j$ with $W_{\calH,1}b(Z_j)D_j\widehat{\varepsilon}_j$ in the treated-arm case. All distinct-index star sums in $\thh^{(3)}$ and $\thh_{\rm c}^{(3)}$ can be evaluated exactly in $O(nk^2)$ operations (reducing to $O(n)$ for fixed $k$) by subtracting the $j = \ell$ diagonal from a squared sum using $S_1$ and $S_2$; Remark~\ref{rem:fast-u3} in Appendix~\ref{app:remarks} records the complete algebraic identities, including the $O(nk^2)$ evaluation of the two-link treated chain.

\subsection{One- and low-dimensional learned kernels}\label{sec:rank1}

Section~\ref{sec:order3} takes the kernel $\Kh$ (or its treated-arm counterpart $\Kh_1$) as given. We now describe how to learn the working space $\calH_k$ in practice, a construction shared by the order-3 U-statistics of Section~\ref{sec:order3} and the DDML-JLOO estimators of Section~\ref{sec:jloo}. Because the working-space rank enters both Gram estimation and sampling variance, learning a small number of directions from first-stage residuals allows $\calH_k$ to adapt to the regression error while keeping $k$ small and fixed.

\subsubsection*{Construction, curvature weighting, and low-dimensional augmentation}

Constructing a low-dimensional learned kernel on the training sample $\calT$ proceeds in three steps: (i) partition $\calT$ into pilot, residual-learning, and Gram-calibration subsamples $\calT_1, \calT_2, \calT_G$ (or use inner out-of-fold splits as in Design~C.1) and fit $\gh$ on $\calT_1$, (ii) compute residuals $\widehat{\varepsilon}_i = Y_i - \gh(X_i)$ on $\calT_2$ and train a flexible learner predicting $\widehat{\varepsilon}_i$ from $X_i$ to obtain a scalar direction $\widehat{f}(x)$, and (iii) normalize by $\widehat{\nu}_f := |\calT_G|^{-1}\sum_{i \in \calT_G}\widehat{f}(X_i)^2$ to form the minimal rank-one kernel
\begin{equation}\label{eq:rank1-kernel}
 \Kh(x, x') := \frac{\widehat{f}(x)\widehat{f}(x')}{\widehat{\nu}_f}.
\end{equation}
When the local curvature $\phi''(X, \gh(X))$ varies substantially across covariates (as in entropy-regularized policy value near $g_0 \approx 0$ or McFadden surplus near $g_0 \approx 1$), weighting the residual regression by the absolute local curvature,
\begin{equation}\label{eq:curv-weighted}
 \widehat{f} \in \arg\min_{f \in \mathcal{F}} \frac{1}{|\calT_2|}\sum_{i \in \calT_2} \big|\phi''(X_i, \gh(X_i))\big|\,\big(\widehat{\varepsilon}_i - f(X_i)\big)^2 + \lambda\,\mathcal{J}(f),
\end{equation}
(where $\mathcal{F}$ is a candidate learner class, $\mathcal{J}(f)$ is a complexity penalty, and $\lambda \ge 0$ is a tuning parameter) concentrates regularization capacity on the covariate regions that contribute most to nonlinear bias.

\begin{figure}[!htbp]
\centering
\includegraphics[width=0.84\linewidth]{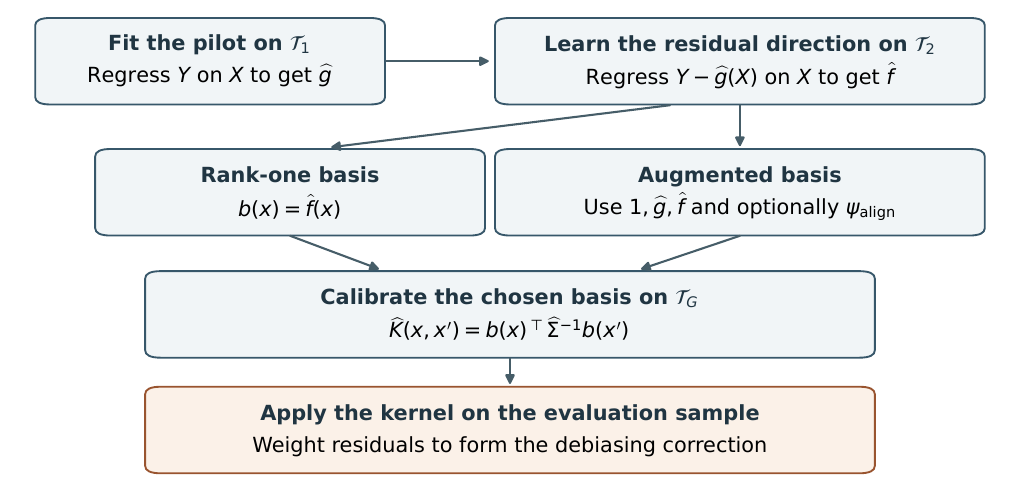}
\caption{From training residuals to the debiasing kernel. For the rank-one basis the Gram matrix is the scalar $\widehat{\nu}_f$ in~\eqref{eq:rank1-kernel}. For an augmented basis it contains the empirical cross-products of the selected features.}
\label{fig:kernel-workflow}
\end{figure}

Augmenting $\widehat{f}(x)$ to a small fixed dimension $k \in \{2, 3, 4\}$ allows the projection to incorporate additional calibration directions. Consider the nested working spaces
\begin{equation}\label{eq:nested-spaces}
 \calH_1 := \operatorname{span}\{\widehat{f}\}
 \;\subset\;
 \calH_3 := \operatorname{span}\{1, \gh, \widehat{f}\}
 \;\subset\;
 \calH_4 := \operatorname{span}\{1, \gh, \widehat{f}, \psi_{\rm align}\},
\end{equation}
with kernel $\Kh_{\calH}(x, x') := b(x)'\widehat{\Sigma}_{\calH}^{-1}b(x')$, where $\widehat{\Sigma}_{\calH}$ is the training-sample Gram matrix of the basis $b$ spanning $\calH$ (ridge-stabilized if nearly collinear). Each added basis function has a specific role: $1$ enforces mean calibration ($\E[(I - \Pi_{\calH})\delta_g] = 0$), the span of $1$ and $\gh$ reproduces every affine function of the pilot under population projection, and an optional bounded alignment feature $\psi_{\rm align}$ (such as bounded $\phi''(X, \gh)$, $\ah(X)$, or a second residual learner $\widehat{f}_2$) aligns the space with the functional's weight. Because the spaces are nested, the relative approximation error $\rho_{\calH} := \norm{(I - \Pi_{\calH})\delta_g}_2 / \norm{\delta_g}_2$ decreases monotonically: $\rho_{\calH_4} \le \rho_{\calH_3} \le \rho_{\calH_1}$. In terms of the induced working parametric model formalized in Remark~\ref{rem:working-parametric} below, moving from $\calH_1$ to $\calH_3$ or $\calH_4$ adds two or three calibration parameters while retaining exact higher-order orthogonality inside $\calH_k$. For counterfactual targets, the treated-arm kernel $\Kh_1$ follows the same residual-learning and Gram-calibration procedure using treated residuals with the Gram matrix normalized by the full calibration sample size, so that $\Kh_1$ is free of propensity-score error. Figure~\ref{fig:kernel-workflow} summarizes both choices of basis from training to evaluation (Table~\ref{tab:features}, Section~\ref{sec:conclusion}).

\subsubsection*{Bias-rate relaxation and tail conditioning}

With $\Sigma_{\calH} := \E[bb' \mid \calT]$ and inverse estimate $W_{\calH}$, the Gram estimation error $\omega_{\calH} := \|\Pi_{\calH} - \Pih\|_{\op} = \|I - \Sigma_{\calH}^{1/2}W_{\calH}\Sigma_{\calH}^{1/2}\|_{\op}$ is of order $O_p(n_G^{-1/2})$ for a well-conditioned fixed-rank basis calibrated on $n_G$ independent observations (see Section~\ref{sec:theory-rank1} for the exact operator-rate conditions). With $n_G \asymp n$, under the regularity conditions of Theorem~\ref{prop:rank1-rates}, root-$n$ inference for direct DDML-U3 requires $\rho_{\calH}\|\delta_g\|_2 = o_p(n^{-1/4})$ for the residual quadratic bias and $\|\delta_g\|_4 = o_p(n^{-1/8})$ for the fourth-order Taylor remainder.

For example, a first-stage fit converging at only $\norm{\delta_g}_2 = O_p(n^{-1/6})$ still attains root-$n$ inference whenever $\rho_{\calH} = o_p(n^{-1/12})$ and $\|\delta_g\|_4 = o_p(n^{-1/8})$, at $O(n)$ computational cost and $O(n^{-2})$ degenerate variance. Theorem~\ref{prop:rank1-rates} in Section~\ref{sec:theory-rank1} formalizes these bias and variance rates for both $\thh^{(3)}$ and the low-rank DDML-JLOO hybrid developed next. In particular, if $\calH_k$ contains a residual learner $\widehat{f}$ satisfying $\|\delta_g + \widehat{f}\|_2 = o_p(n^{-1/4})$, best approximation gives $\rho_{\calH}\|\delta_g\|_2 \le \|\delta_g + \widehat{f}\|_2$, though inner out-of-fold fitting does not by itself enforce this rate or sample-split Gram calibration.

\begin{remark}[Expansion-point overshoot and regularization bias]\label{rem:expansion-point}
Two qualitative mechanisms affect finite-sample order-3 behavior. First, writing $\delta_g = b_{\rm bias} + \nu$ at a fixed covariate value (mean training error $b_{\rm bias}$ plus centered noise $\nu$) gives $\E[\delta_g^3] = b_{\rm bias}^3 + 3 b_{\rm bias}\E[\nu^2] + \E[\nu^3]$, so both systematic shrinkage and asymmetric noise contribute to cubic bias. Second, on boundary-sensitive functionals such as Shannon entropy (where $H^{(4)}(g) = -2/g^3 - 2/(1-g)^3$ diverges near $g \in \{0, 1\}$), an order-3 expansion around a heavily biased pilot $\gh$ can overshoot zero bias even when the learned direction is exact. Updating the expansion point first via a training-fold update or low-rank DDML-JLOO can mitigate this overshoot (Design~C.3).
\end{remark}

\subsection{Post-hoc update breakdown and the Jensen-debiased LOO hybrid}\label{sec:jloo}

As an alternative to the explicit order-3 U-statistics of Section~\ref{sec:order3}, we now consider updating the regression fit directly via leave-one-out projection onto $\calH_k$ before evaluating the DML score. The main issue is that plugging a random leave-one-out update into a curved functional converts update variance into mean bias through Jensen's inequality. For linear functionals, a pairwise kernel U-statistic is algebraically identical to ordinary DML evaluated at the leave-one-out regression update (Chernozhukov and Shi~\cite{ddml2026}),
\begin{equation}\label{eq:g-loo}
 \widetilde{g}_{-i}(x) := \gh(x) + \Delta_{-i}(x), \qquad
 \Delta_{-i}(x) := \frac{1}{n-1}\sum_{j \ne i}\Kh(x, X_j)\widehat{\varepsilon}_j.
\end{equation}
One might attempt the same plug-in construction for a nonlinear functional $\phi$, forming the naive leave-one-out DML estimator
\begin{equation}\label{eq:est-loo}
 \thh_{\rm LOO} := \frac{1}{n}\sum_{i=1}^n \Big\{\phi\big(X_i, \widetilde{g}_{-i}(X_i)\big) + \phi'\big(X_i, \widetilde{g}_{-i}(X_i)\big)\big(Y_i - \widetilde{g}_{-i}(X_i)\big)\Big\}.
\end{equation}

When $\phi$ is nonlinear, however, this plug-in estimator incurs a first-order variance bias. Write $g_{\rm upd}(x) := \gh(x) - (\Pih\delta_g)(x) = g_0(x) + ((I - \Pih)\delta_g)(x)$ for the population mean of $\widetilde{g}_{-i}(x)$ given $\calT$. Although $\widetilde{g}_{-i}(X_i)$ is independent of $Y_i$ given $(X_i,\calT)$ and centered at $g_{\rm upd}(X_i)$, it fluctuates around $g_{\rm upd}(X_i)$ with conditional variance
\[
 v_{-i}(x) := \Var(\Delta_{-i}(x) \mid \calT) = \frac{1}{n-1}\Var(\Kh(x, X')\widehat{\varepsilon}' \mid \calT).
\]
For a linear score, random fluctuations around $g_{\rm upd}(X_i)$ average out, whereas for a curved score they do not. Consider the quadratic example $\phi(g) = g^2$: here the leave-one-out DML score equals $2\widetilde{g}_{-i}Y_i - \widetilde{g}_{-i}^2$, whose conditional mean given $(X_i, \calT)$ is $g_0^2 - \E[(\widetilde{g}_{-i} - g_0)^2 \mid X_i, \calT] = g_0^2 - ((I - \Pih)\delta_g)^2 - v_{-i}(X_i)$. Even if $g_{\rm upd} = g_0$ exactly, the leave-one-out variance $v_{-i}(X_i)$ introduces a downward bias $-v_{-i}(X_i)$. Proposition~\ref{thm:jensen} in Appendix~\ref{app:proofs} shows that the same Jensen mechanism governs every smooth nonlinear functional: naive leave-one-out DML carries a curvature-weighted diagonal-variance bias $-\tfrac{1}{2}\E[\phi''(X, g_{\rm upd})v_{-i}(X)]$. This own-observation term is typically of order $k/n$, which already reaches the $n^{-1/2}$ scale once $k \asymp \sqrt{n}$.

Because the Jensen bias is driven by the variance $v_{-i}(X_i)$ of the sample mean $\Delta_{-i}(X_i)$, it can be estimated directly from the same leave-one-out summands. For each observation $i$, set $U_{ij} := \Kh(X_i, X_j)\widehat{\varepsilon}_j$ ($j \ne i$). Conditional on $(\calT, X_i)$, the summands $\{U_{ij}\}_{j \ne i}$ are $n - 1$ i.i.d.\ random variables whose sample variance divided by $n - 1$ is
\begin{align}\label{eq:vhat-loo}
 \widehat{v}_{-i}(X_i)
 &:= \frac{1}{(n-1)(n-2)}\sum_{j \ne i}\big(U_{ij} - \Delta_{-i}(X_i)\big)^2 \nonumber\\
 &\;= \frac{1}{(n-1)(n-2)}\left(\sum_{j \ne i} U_{ij}^2 - (n-1)\Delta_{-i}(X_i)^2\right).
\end{align}
Using $S_2$ from~\eqref{eq:comp-aggregates} (Remark~\ref{rem:fast-u3}), $\widehat{v}_{-i}(X_i)$ can be computed for all $i$ simultaneously in $O(nk^2)$ operations. Adding back $+\tfrac{1}{2}\phi''(X_i, \widetilde{g}_{-i}(X_i))\widehat{v}_{-i}(X_i)$ cancels the leading Jensen bias and defines the \emph{Jensen-debiased leave-one-out (DDML-JLOO)} hybrid estimator:
\begin{align}\label{eq:jloo}
 \thh_{\rm JLOO}
 &:= \frac{1}{n}\sum_{i=1}^n \Big\{\phi\big(X_i, \widetilde{g}_{-i}(X_i)\big)
    + \phi'\big(X_i, \widetilde{g}_{-i}(X_i)\big)\big(Y_i - \widetilde{g}_{-i}(X_i)\big) \nonumber\\
 &\qquad\qquad + \frac{1}{2}\phi''\big(X_i, \widetilde{g}_{-i}(X_i)\big)\widehat{v}_{-i}(X_i)\Big\}.
\end{align}

To see why the remaining Jensen error is of order $O(k^2/n^2)$, observe that $\widehat{v}_{-i}(X_i)$ is exactly unbiased for $v_{-i}(X_i)$. The only discrepancy from evaluating $\phi''$ at $\widetilde{g}_{-i}$ rather than $g_{\rm upd}$ arises from the product of the fluctuation $\zeta_{-i} := \widetilde{g}_{-i} - g_{\rm upd} = O_p(\sqrt{k/n})$ with $\widehat{v}_{-i} = O_p(k/n)$, whose covariance and second-order expansion both scale at most as $O(k^2/n^2)$.

When $\Pih\delta_g = \delta_g$, the population update equals $g_0$ and the leading bias vanishes; more generally, the leading bias of $\thh_{\rm JLOO}$ is quadratic in $(I - \Pih)\delta_g$, with curvature evaluated at $g_{\rm upd}$. Theorem~\ref{prop:jloo} in Section~\ref{sec:theory-jloo} and Remark~\ref{rem:jloo-four-axes} in Appendix~\ref{app:remarks} establish exact finite-sample unbiasedness of $\widehat{v}_{-i}$, the $O(k^2/n^2)$ bias bound, and the comparison with $\thh^{(m)}$.

\subsubsection*{Extension to counterfactual targets}

For counterfactual targets $\theta_0 = \E[\phi(Z, g_0(1, Z))]$, form the treated-arm leave-one-out update and counterfactual score:
\begin{align*}
 \Delta_{-i}(z) &:= \frac{1}{n - 1}\sum_{j \ne i} \Kh_1(z, Z_j)D_j\widehat{\varepsilon}_j,
 \qquad
 \widetilde{g}_{-i}(z) := \gh(z) + \Delta_{-i}(z), \\
 U_{ij} &:= \Kh_1(Z_i, Z_j)D_j\widehat{\varepsilon}_j,
 \qquad
 s_{{\rm cLOO}, i} := \phi(Z_i, \widetilde{g}_{-i}) + \ah_i\phi'(Z_i, \widetilde{g}_{-i})(Y_i - \widetilde{g}_{-i}).
\end{align*}
Recall that $\ah_i = D_i / \widehat{e}(Z_i)$ has conditional mean $1 + \widetilde{\delta}_\alpha(Z_i)$ given $(Z_i, \calT)$. When $\widetilde{g}_{-i}$ is substituted into $s_{{\rm cLOO}, i}$, the propensity error $\widetilde{\delta}_\alpha$ multiplies the fluctuation $\zeta_{-i} = \widetilde{g}_{-i} - g_{\rm upd}$ twice, creating an additional propensity-weighted Jensen bias $-\widetilde{\delta}_\alpha(Z_i)\phi''(Z_i, g_{\rm upd})v_{-i}(Z_i)$.

The total leading Jensen bias is therefore $-\big(\tfrac{1}{2} + \widetilde{\delta}_\alpha(Z_i)\big)\phi''(Z_i, g_{\rm upd})v_{-i}(Z_i)$. Because $\E[\ah_i - \tfrac{1}{2} \mid Z_i, \calT] = \tfrac{1}{2} + \widetilde{\delta}_\alpha(Z_i)$, replacing the direct weight $\tfrac{1}{2}$ by $\ah_i - \tfrac{1}{2}$ cancels both terms simultaneously and defines the \emph{Causal DDML-JLOO hybrid estimator}:
\begin{align}\label{eq:cjloo}
 \thh_{\rm cJLOO}
 &:= \frac{1}{n}\sum_{i=1}^n \Big\{\phi\big(Z_i, \widetilde{g}_{-i}(Z_i)\big)
    + \ah_i\,\phi'\big(Z_i, \widetilde{g}_{-i}(Z_i)\big)\big(Y_i - \widetilde{g}_{-i}(Z_i)\big) \nonumber\\
 &\qquad\qquad + \Big(\ah_i - \frac{1}{2}\Big)\phi''\big(Z_i, \widetilde{g}_{-i}(Z_i)\big)\widehat{v}_{-i}(Z_i)\Big\}.
\end{align}

Theorem~\ref{prop:cjloo} in Section~\ref{sec:theory-jloo} shows that $\thh_{\rm cJLOO}$ reduces both the direct and propensity-weighted $O(k/n)$ Jensen biases to $O(k^2/n^2)$ (with constants depending on propensity overlap), and that the population update equals $g_0$ whenever $\Pih_1\delta_g = \delta_g$.

\begin{remark}[Boundary and tail stability]\label{rem:alignment-tail}
For McFadden welfare or Shannon entropy, derivatives grow rapidly near the probability boundaries $0$ and $1$, so random leave-one-out updates $\widetilde{g}_{-i}$ can occasionally drift near or outside $(0, 1)$. In practice, one can either smoothly extend $\phi$ outside the boundary or clip $\widetilde{g}_{-i}$ into the interior (treating the clipped version as a modified estimator whose bias also reflects the rare clipping event). By contrast, the order-3 U-statistic evaluates all derivatives at the fixed training fit $\gh$. Design~2 compares these choices near the upper boundary (see Remark~\ref{rem:leverage-design} in Appendix~\ref{app:comparisons} on working-space leverage).
\end{remark}

\subsection{Hoeffding variance, fast jackknife SE, and cross-fitting}\label{sec:inference}

We now turn to sampling uncertainty and cross-fitting for the degree-3 U-statistic estimators of Section~\ref{sec:order3}, exploiting the low-rank kernel structure from Section~\ref{sec:rank1}. (The exact $O(nk^2)$ jackknife below is specific to degree-3 U-statistics; general order-$m$ variance bounds are discussed in Sections~\ref{sec:mth-order} and~\ref{sec:theory-order3}.) Reusing the ordinary DML standard error is generally inadequate for $\thh^{(3)}$. Even when the pairwise and triple degenerate U-statistic components are negligible, adding quadratic and cubic corrections alters the first-order influence function whenever $\norm{\delta_g}_2$ is non-negligible in finite samples. Evaluating the DML score variance at a biased fit $\gh$ can therefore substantially underestimate the true sampling standard deviation of $\thh^{(3)}$, as Design~1 illustrates for Shannon entropy.

To make this precise, write $s_1(W_i) := \phi(X_i, \gh(X_i)) + \phi'(X_i, \gh(X_i))\widehat{\varepsilon}_i$ for the first-order DML score of observation $i$ (or $\phi(Z_i, \gh(Z_i)) + \ah_i\phi'(Z_i, \gh(Z_i))\widehat{\varepsilon}_i$ in the counterfactual case). Then $\thh^{(3)} = \binom{n}{3}^{-1}\sum_{i<j<l} q(W_i, W_j, W_l)$, where $q$ is the symmetrization over all $6$ permutations of
\begin{align*}
 Q(w_1, w_2, w_3)
 &:= s_1(w_1) + \phi_1^{(2)}\Kh(x_1, x_2)\widehat{\varepsilon}_1\widehat{\varepsilon}_2 \\
 &\qquad - \frac{1}{2}\phi_1^{(2)}\Kh(x_1, x_2)\Kh(x_1, x_3)\widehat{\varepsilon}_2\widehat{\varepsilon}_3
    + \frac{1}{6}\phi_1^{(3)}\Kh(x_1, x_2)\Kh(x_1, x_3)\widehat{\varepsilon}_1\widehat{\varepsilon}_2\widehat{\varepsilon}_3.
\end{align*}
Set $\mu_q := \E[q(W_1, W_2, W_3) \mid \calT] = \theta_0 + b_3$. Following Hoeffding~\cite{hoeffding}, we decompose the centered kernel $q - \mu_q$ into three mutually orthogonal components:
\begin{align*}
 h_1(w_1) &:= \E[q(w_1, W_2, W_3) \mid \calT] - \mu_q, \qquad \phi_{\rm eff} := 3 h_1, \\
 h_2(w_1, w_2) &:= \E[q(w_1, w_2, W_3) \mid \calT] - \mu_q - h_1(w_1) - h_1(w_2), \\
 h_3(w_1, w_2, w_3) &:= q(w_1, w_2, w_3) - \mu_q - \sum_{a=1}^3 h_1(w_a) - \sum_{1 \le a < b \le 3} h_2(w_a, w_b).
\end{align*}
Here $\phi_{\rm eff}$ is the effective first-order influence function, while $h_2$ and $h_3$ are degenerate pairwise and triple noise terms. (The same Hoeffding expansion and jackknife formula apply verbatim to any degree-3 U-statistic kernel $q$, including the counterfactual estimator~\eqref{eq:c-est3} and the general functionals in Section~\ref{sec:mth-order}.)

Proposition~\ref{prop:hoeffding3} in Appendix~\ref{app:proofs} decomposes the exact conditional variance of $\thh^{(3)}$ into $\sigma_{1,n}^2/n + 18\sigma_{2,n}^2/(n(n-1)) + 6\sigma_{3,n}^2/(n(n-1)(n-2))$, where $\sigma_{1,n}^2 := \E[\phi_{\rm eff}^2]$, $\sigma_{2,n}^2 := \E[h_2^2] = O(k)$, and $\sigma_{3,n}^2 := \E[h_3^2] = O(k^2)$ under the regularity conditions of Section~\ref{sec:theory}; the degenerate variance contribution is therefore $O(k/n^2 + k^2/n^3)$, which reduces to $O(n^{-2})$ at fixed rank $k$. Let $\psi_0(W) := \phi(X, g_0(X)) + \phi'(X, g_0(X))\{Y - g_0(X)\}$ denote the oracle efficient score (with the analogous counterfactual score when $D$ is present) and set $\phi_0 := \psi_0 - \theta_0$. Whenever $k = o(n)$, the conditional bias is $o_p(n^{-1/2})$, and $\phi_{\rm eff}$ approaches $\phi_0$ in $L^2(P)$, order-3 DDML attains the semiparametric efficiency bound $\sqrt{n}(\thh^{(3)} - \theta_0) \ad N(0, \E[\phi_0^2])$ (Theorem~\ref{prop:oracle3} in Section~\ref{sec:theory-inference}).

In finite samples, it is desirable to have a variance estimator that tracks $\sigma_{1,n}^2/n = \Var(\phi_{\rm eff})/n$ automatically without deriving a closed form for $\phi_{\rm eff}$ or risking negative estimates. The delete-one jackknife (Efron and Stein~\cite{efronstein}),
\begin{equation}\label{eq:vjack}
 \widehat{V}_{\rm jack}^{(3)} := \frac{n-1}{n}\sum_{s=1}^n \big(\thh_{-s}^{(3)} - \overline{\thh}_{\rm jack}^{(3)}\big)^2,
 \qquad
 \overline{\thh}_{\rm jack}^{(3)} := \frac{1}{n}\sum_{s=1}^n \thh_{-s}^{(3)},
\end{equation}
meets both requirements. It is always nonnegative, has first-order contribution $\sigma_{1,n}^2/n$ in conditional expectation, and mildly inflates the negligible degenerate components by factors of $2$ and $3$. Moreover, for any rank-$k$ kernel all $n$ leave-one-out values $\thh_{-s}^{(3)}$ (for $n \ge 4$) can be computed simultaneously in $O(nk^2)$ operations rather than recomputing the estimator $n$ times.

Theorem~\ref{prop:jackknife3} in Section~\ref{sec:theory-inference} gives this $O(nk^2)$ algorithm (using precomputed $k$-vectors and $k \times k$ matrices built from $S_1$, $S_2$, and basis outer products) and verifies these expectation properties. To use the full sample of $N$ observations without discarding training data, we partition the data into $K$ folds $I_1, \dots, I_K$ of sizes $n_\ell := |I_\ell| \asymp N$, fit $(\gh_{-\ell}, \Kh_{-\ell})$ outside fold $I_\ell$, and average $\thh_{\rm CF}^{(3)} := \sum_{\ell=1}^K (n_\ell/N)\thh_\ell^{(3)}$. Corollary~\ref{cor:cf3} in Section~\ref{sec:theory-inference} establishes the full-sample oracle expansion and consistent standard errors for $\thh_{\rm CF}^{(3)}$.

Two practical cross-fitting details (preferring fewer folds such as $K = 2$ when $k$ is moderate to limit degenerate variance, and rescaling $\widehat{\Sigma}_{\calH}^{-1}$ by $1 - k/n_{\rm tr}$ when $k/n_{\rm tr}$ is non-negligible) are collected in Remark~\ref{rem:folds-gram} of Appendix~\ref{app:remarks}.

\subsection{General \texorpdfstring{$m$}{m}-th order extension}\label{sec:mth-order}

Both the direct and counterfactual order-3 estimators of Section~\ref{sec:order3} extend directly to arbitrary debiasing order $m \ge 3$ by combining $(m-1)$-step linear chains with degree-$r$ star U-statistics up to $r = m$. Write $k_j(\cdot) := \Kh(\cdot, X_j)$ for the direct kernel column and $k_{1,ij} := \Kh_1(Z_i, Z_j)D_j\widehat{\varepsilon}_j$ for the treated-arm kernel residual.

For direct pointwise functionals $\theta_0 = \E[\phi(X, g_0(X))]$, the $r$-th-order bias term $\E[\phi^{(r)}\delta_g^r]$ can be estimated without own-observation variance leakage by pairing $\phi_i^{(r)}\widehat{\varepsilon}_i$ at center $i$ with $r - 1$ independent kernel-weighted residuals from distinct observations $j_1, \dots, j_{r-1}$. Each extra leaf adds one Taylor order per U-statistic degree. Extending~\eqref{eq:est3} to order $m \ge 3$ yields the \emph{direct degree-$m$ DDML estimator}
\begin{equation}\label{eq:est-m-riesz}
 \thh^{(m)}
 := \thh^{(3)}
    + \sum_{r=4}^{m} \frac{1}{r!}\,\Un^{(r)}\Big[\phi_i^{(r)} k_{j_1}(X_i)\cdots k_{j_{r-1}}(X_i)\,\widehat{\varepsilon}_i\widehat{\varepsilon}_{j_1}\cdots\widehat{\varepsilon}_{j_{r-1}}\Big].
\end{equation}

For counterfactual targets $\theta_0 = \E[\phi(Z, g_0(1, Z))]$ with estimated inverse-propensity weight $\ah_i = D_i/\widehat{e}(Z_i)$ and balance discrepancy $A_i = \ah_i - 1$, every higher-order derivative $\phi_i^{(r)}$ remains free of $Y_i$ and shares the same scalar weight $\ah_i$. Extending~\eqref{eq:c-est3} to order $m \ge 3$ replaces the two-step linear correction with the $(m - 1)$-step treated-arm chain
\begin{equation}\label{eq:bmix-chain}
 \widehat{B}_{\rm mix}^{(m-1)}
 := \sum_{s=1}^{m-1} (-1)^{s-1}\binom{m-1}{s}\,\Un^{(s+1)}\!\Big[A_i\phi_i^{(1)}\Kh_1(Z_i, Z_{j_1})D_{j_1}\cdots\Kh_1(Z_{j_{s-1}}, Z_{j_s})D_{j_s}\widehat{\varepsilon}_{j_s}\Big],
\end{equation}
and pairs each degree-$r$ star $\ah_i\phi_i^{(r)}\widehat{\varepsilon}_i\prod_{s=1}^{r-1}k_{1,ij_s}$ ($3 \le r \le m$) with an $A_i$-weighted mixed-bias cancellation star for $3 \le r \le m - 1$:
\begin{align}\label{eq:est-m-causal}
 \thh_{\rm c}^{(m)}
 &:= \thh_{\rm c}^{(1)} - \widehat{B}_{\rm mix}^{(m-1)}
    + \Un^{(2)}\big[\ah_i\phi_i^{(2)}\widehat{\varepsilon}_i k_{1,ij}\big]
    - \frac{1}{2}\,\Un^{(3)}\big[\phi_i^{(2)} k_{1,ij}k_{1,il}\big]
    - \Un^{(3)}\big[A_i\phi_i^{(2)} k_{1,ij}k_{1,il}\big] \nonumber\\
 &\qquad + \sum_{r=3}^{m} \frac{1}{r!}\,\Un^{(r)}\!\Big[\ah_i\phi_i^{(r)}\widehat{\varepsilon}_i\prod_{s=1}^{r-1} k_{1,ij_s}\Big]
    - \sum_{r=3}^{m-1} \frac{1}{r!}\,\Un^{(r+1)}\!\Big[A_i\phi_i^{(r)}\prod_{s=1}^{r} k_{1,ij_s}\Big].
\end{align}
At $m = 3$, the final sum in~\eqref{eq:est-m-causal} is empty and $\thh_{\rm c}^{(3)}$ reduces identically to~\eqref{eq:c-est3}. When $D_i \equiv 1$ and $\ah_i \equiv 1$ ($A_i \equiv 0$), $\thh_{\rm c}^{(m)}$ reduces identically to the direct estimator~\eqref{eq:est-m-riesz}.

Under the leverage conditions of Section~\ref{sec:theory-order3}, the highest-order degenerate component of a degree-$m$ star contributes at most $O(k^{m-1}/n^m)$ to the variance, keeping growing rank $k$ controlled at every order $m$. For a rank-one kernel $\Kh(x, x') = f(x)f(x')/\widehat{\nu}_f$, Newton--Girard power-sum identities evaluate the distinct-index degree-$m$ sums in $O(nm^2)$ operations instead of $O(n^m)$ (equation~\eqref{eq:newton} in Section~\ref{sec:theory-order3}). Inside the $k$-dimensional \emph{working parametric model} $g_\beta(x) := \gh(x) + b(x)'\beta$ induced by $\calH_k$, exact reproduction removes bias through order $m$ in the regression error for the direct estimator and through total order $m$ in the regression and propensity errors for the counterfactual estimator, while outside $\calH_k$ the orthogonal remainder $\delta_g^\perp$ is isolated (Theorem~\ref{prop:mth-order} and Remark~\ref{rem:working-parametric} in Section~\ref{sec:theory-order3}). Raising the debiasing order $m$ eliminates additional Taylor terms inside $\calH_k$ (at the cost of stronger smoothness and moment requirements), but it does not eliminate orthogonal approximation error $\delta_g^\perp$ outside $\calH_k$, which motivates the sensitivity bounds below.

Finally, consider a general smooth functional $\theta_0 = \E[\phi(W, g_0)]$ that may depend directly on the outcome $Y$ (such as non-quadratic residual risk $\E[\rho(Y - g_0(X))]$, propensity-weighted outcomes $\E[Y w(D, g_0(X))]$, or nonlinear control-function moments). Suppose that the expected first Gateaux derivative admits a Riesz representer $\alpha_0(\cdot; g) \in L^2(P_X)$ satisfying
\begin{equation}\label{eq:general-riesz}
 \E\big[D_g\phi(W, g)[h]\big] = \E\big[\alpha_0(X; g)h(X)\big]
\end{equation}
for every direction $h$. Given a training-sample estimate $\ah(\cdot; \gh)$ of $\alpha_0(\cdot; \gh)$, the corresponding first-order debiased score is
\[
 \phi(W, \gh) + \ah(X; \gh)\{Y - \gh(X)\}.
\]
Because the central derivative $D^r\phi(W_i, \gh)$ may depend on $Y_i$ and thus correlate with the central residual $\widehat{\varepsilon}_i$, multiplying $D^r\phi(W_i, \gh)$ by $\widehat{\varepsilon}_i$ is no longer valid in general. The universal degree-$m$ expansion (DDML-GU, $\thh_{\rm univ}^{(m)}$) in Appendix~\ref{app:universal-mth} (Proposition~\ref{prop:univ-mth}) instead pairs each $r$-th derivative with $r$ separate residual leaves, trading one Taylor order (order $m - 1$ at degree $m$) and $\omega_{\calH}^2$ quadratic completion for full generality. Likewise, Remark~\ref{rem:gen-jloo} in Appendix~\ref{app:remarks} gives the low-dimensional JLOO trace correction for general $\E[\phi(W, g_0)]$ using the same Riesz-based score, which Section~\ref{sec:gmm} applies coordinate-wise to GMM estimating equations.

\subsection{Bias-aware inference and sensitivity bounds}\label{sec:bias-aware}

Even after higher-order debiasing, a high-dimensional learner can leave a non-negligible orthogonal remainder $\delta_g^\perp = (I - \Pi_{\calH})\delta_g$ outside $\calH_k$ (as in Design~C.1 of Appendix~\ref{app:extra-sim}, where $\rho_{\calH_3} \approx 0.61$ regardless of whether one uses DDML-U3, DDML-JLOO, or higher order $m$). Rather than estimating and removing this out-of-space bias, we conduct a sensitivity analysis given any consistent standard error for the chosen estimator. Adapting the omitted-variable sensitivity framework of Chernozhukov, Cinelli, Newey, Sharma, and Syrgkanis~\cite{sensitivity}, we translate an analyst-specified budget on the remaining nuisance error into bias-enlarged confidence intervals (Knafl, Sacks, and Ylvisaker~\cite{knafl1985}; Donoho~\cite{donoho1994}; Bull~\cite{bull2012}).

Direct nonlinear functionals admit two simplifications relative to standard two-factor sensitivity analysis (Chernozhukov et al.~\cite{sensitivity}). First, for direct targets the leading bias depends on a single outcome-error budget. Let $\mathbb{P}_{\calT_G} f := |\calT_G|^{-1}\sum_{i \in \calT_G} f(W_i)$ denote the empirical average over the independent calibration subsample $\calT_G \subset \calT$ (Section~\ref{sec:rank1}), and write $s_Y^2 := \mathbb{P}_{\calT_G}[(Y - \gh(X))^2]$ and $\bar{M}_2 := \mathbb{P}_{\calT_G}[|\phi''(X, \gh(X))|]$ for the calibration-sample residual and curvature scales (a global bound $M_2 = \sup|\phi''|$ may replace $\bar{M}_2$). Let $\bar{g} = \gh$ for DDML-U$m$ ($m \ge 3$) and $\bar{g} = g_{\rm upd}$ for DDML-JLOO. For $q_Y \ge 0$, we impose the following budget at the expansion point of the chosen estimator:
\begin{equation}\label{eq:q-budget-direct}
 \E\big[|\phi''(X, \bar{g}(X))|\,((I - \Pih)\delta_g(X))^2 \mid \calT\big]
 \;\le\; q_Y\,\bar{M}_2\,s_Y^2,
 \qquad
 B_{q_Y}^{\rm quad} := \frac{1}{2}\,q_Y\,\bar{M}_2\,s_Y^2.
\end{equation} When curvature varies across $X$,~\eqref{eq:q-budget-direct} is a curvature-weighted error bound rather than an unweighted mean squared error bound.

Second, the sign of the remaining quadratic bias is often known in advance. When $\phi(x, \cdot)$ is globally convex ($\phi'' \ge 0$, as for explained variance, McFadden surplus, and entropy-regularized policy value), the quadratic term is nonpositive, so $b_{\rm quad} \in [-B_{q_Y}^{\rm quad}, 0]$. When $\phi(x, \cdot)$ is globally concave ($\phi'' \le 0$, as for Shannon entropy), the quadratic term is nonnegative, so $b_{\rm quad} \in [0, B_{q_Y}^{\rm quad}]$. Instead of widening both endpoints symmetrically by $\pm B_{q_Y}^{\rm quad}$, we widen only the upper endpoint for convex targets and only the lower endpoint for concave targets, which halves the bias-aware width penalty (Proposition~\ref{prop:bias-aware} gives the formal coverage conditions).

For the counterfactual target, apply~\eqref{eq:q-budget-direct} with $Z, \Pih_1$ in place of $X, \Pih$, using the treated-arm calibration residual scale $s_Y^2 := \mathbb{P}_{\calT_G}[D(Y - \gh(Z))^2]/\mathbb{P}_{\calT_G}[D]$, the full-sample curvature scale $\bar{M}_2 := \mathbb{P}_{\calT_G}[|\phi''(Z, \gh(Z))|]$, and $\bar{g} = \gh$ for DDML-U$m$ ($m \ge 3$) or $\bar{g} = \gh - \Pih_1\delta_g$ for Causal DDML-JLOO. The mixed term in~\eqref{eq:bias-m-causal} or~\eqref{eq:cjloo-bias} (Theorem~\ref{prop:mth-order} and Theorem~\ref{prop:cjloo} in Section~\ref{sec:theory}) is $-\E[\widetilde{\delta}_\alpha\phi'(Z, \bar{g})h]$, where $h = (I - \Pih_1)^{m-1}\delta_g$ for DDML-U$m$ (so $h = (I - \Pih_1)^2\delta_g$ at $m = 3$) and $h = (I - \Pih_1)\delta_g$ for Causal DDML-JLOO. To calibrate the propensity-error scale without first-order plug-in bias in $\widehat{e}$, we follow Chernozhukov et al.~\cite{sensitivity} and use the Neyman-orthogonal Riesz-norm estimator evaluated at $\gh$ on $\calT_G$:
\begin{equation}\label{eq:s-alpha-def}
 s_\alpha^2 := \mathbb{P}_{\calT_G}\!\left[\frac{2\,\phi'(Z, \gh(Z))^2}{\widehat{e}(Z)} - \frac{D\,\phi'(Z, \gh(Z))^2}{\widehat{e}(Z)^2}\right].
\end{equation} In finite samples, $s_\alpha^2$ is floored at zero before taking its square root.
Writing $\alpha_0(D, Z) := (D/e_0(Z))\phi'(Z, \gh(Z))$ and $\ah_{\phi}(D, Z) := (D/\widehat{e}(Z))\phi'(Z, \gh(Z))$ for the true and fitted derivative-weighted Riesz representers at $\gh$, on an independent draw conditional on $\calT$ the summand in~\eqref{eq:s-alpha-def} has mean $\nu_0^2 - \Delta_\alpha^2$, where $\nu_0^2 := \E[\alpha_0^2 \mid \calT]$ and $\Delta_\alpha^2 := \E[(\ah_{\phi} - \alpha_0)^2 \mid \calT] = \E[\widetilde{\delta}_\alpha^2 \phi'(Z, \gh)^2/e_0(Z) \mid \calT]$. Because $e_0(Z) \le 1$, a relative Riesz-error budget $\Delta_\alpha^2/\nu_0^2 \le q_\alpha \in [0, 1)$ implies $\|\widetilde{\delta}_\alpha\phi'(Z, \gh)\|_2^2 \le \Delta_\alpha^2 \le \frac{q_\alpha}{1 - q_\alpha}(\nu_0^2 - \Delta_\alpha^2)$. Imposing the calibration-sample budgets $\|h\|_2^2 \le q_Y s_Y^2$ and $\|\widetilde{\delta}_\alpha\phi'(Z, \bar{g})\|_2^2 \le q_\alpha s_\alpha^2/(1 - q_\alpha)$ (using $\gh$ as the computable calibration proxy for $\bar{g}$ under Causal DDML-JLOO, just as in $\bar{M}_2$), Cauchy--Schwarz gives
\begin{align}\label{eq:hybrid-budget}
 B_{q_Y, q_\alpha}^{\rm mix} &:= s_Y s_\alpha \sqrt{\frac{q_Y q_\alpha}{1 - q_\alpha}}, \nonumber\\
 B_{\rm low} &:= B_{q_Y, q_\alpha}^{\rm mix} + B_{q_Y}^{\rm quad}\ind\{\phi'' \le 0\},
 \qquad
 B_{\rm up} := B_{q_Y, q_\alpha}^{\rm mix} + B_{q_Y}^{\rm quad}\ind\{\phi'' \ge 0\}.
\end{align}

Given a consistent standard error $\widehat{\mathrm{SE}}$ for $\thh$ (such as the $O(nk^2)$ jackknife SE) and nominal level $1 - \gamma$ with $z := z_{1-\gamma/2} := \Phi^{-1}(1 - \gamma/2)$, these bounds yield the one-sided direct intervals
\begin{align}\label{eq:ci-onesided}
 \mathcal{I}_n^{\rm conv}(q_Y) &:= \big[\thh - z\,\widehat{\mathrm{SE}},\;\; \thh + B_{q_Y}^{\rm quad} + z\,\widehat{\mathrm{SE}}\big] \qquad (\phi'' \ge 0), \nonumber\\
 \mathcal{I}_n^{\rm conc}(q_Y) &:= \big[\thh - B_{q_Y}^{\rm quad} - z\,\widehat{\mathrm{SE}},\;\; \thh + z\,\widehat{\mathrm{SE}}\big] \qquad (\phi'' \le 0),
\end{align}
and, for counterfactual targets, the hybrid interval
\begin{equation}\label{eq:ci-cf}
 \mathcal{I}_n^{\rm cf}(q_Y, q_\alpha)
 := \big[\thh - B_{\rm low} - z\,\widehat{\mathrm{SE}},\;\; \thh + B_{\rm up} + z\,\widehat{\mathrm{SE}}\big].
\end{equation}
For a direct target on a single split under the conditions of Proposition~\ref{prop:bias-aware} (with a positive, training-measurable bound $B_{q_Y}^{\rm quad}$), following Donoho~\cite{donoho1994} one can shorten the interval by shifting the center to $\thh + \tfrac{1}{2}B_{q_Y}^{\rm quad}$ (convex) or $\thh - \tfrac{1}{2}B_{q_Y}^{\rm quad}$ (concave) and using the folded-normal critical value $\operatorname{cv}_\gamma(B_{q_Y}^{\rm quad}/(2\widehat{\mathrm{SE}}))$ (see Remark~\ref{rem:stoye-scale} in Appendix~\ref{app:remarks} on observed versus population sensitivity scales relative to Imbens and Manski~\cite{imbensmanski2004} and Stoye~\cite{stoye2009}). For a two-arm contrast $\theta_1 - \theta_0$ with arm-level bias bounds $[l_d, u_d]$, the contrast bias lies in $[l_1 - u_0, u_1 - l_0]$, and its sampling variance is estimated by applying the delete-one jackknife directly to the paired leave-one-out differences.

\section{Extension to Fixed-Dimension GMM and GEE Estimating Equations}\label{sec:gmm}

So far, we have studied scalar functionals $\theta_0 = \E[\phi(W, g_0)]$ that admit an explicit closed-form target. In many structural econometric and biostatistical problems, however, the parameter of interest $\theta_0 \in \R^d$ is defined implicitly as the root of a fixed vector of nonlinear estimating equations depending on unknown regression functions. Following the automatic debiased GMM framework of Chernozhukov, Newey, and Singh~\cite{cns2022} and the locally robust semiparametric GMM construction of Chernozhukov, Escanciano, Ichimura, Newey, and Robins~\cite{ceink2022}, our higher-order U-statistic and JLOO estimators lift directly to this setting.

Let $\theta_0 \in \Theta \subset \R^d$ be uniquely identified by a fixed vector of $r \ge d$ smooth moment conditions
\begin{equation}\label{eq:gmm-moment}
 M(\theta_0) := \E\big[\psi(W, \theta_0, g_0)\big] = 0 \in \R^r,
\end{equation}
where $g_0 = (g_{0,1}, \dots, g_{0,q})'$ is a fixed-dimensional vector of $q \ge 1$ parallel regression nuisances, with each coordinate $g_{0,a}(X^{(a)}) := \E[Y^{(a)} \mid X^{(a)}]$ (or an arm-specific conditional mean $\E[Y^{(a)} \mid D^{(a)} = 1, X^{(a)}]$) and each moment coordinate $\psi_j(W, \theta, g)$ ($j = 1, \dots, r$) smooth in $(\theta, g)$. The leading special case is a vector-valued outcome $Y = (Y^{(1)}, \dots, Y^{(q)})' \in \R^q$ sharing common regressors $X^{(a)} \equiv X$, so that $g_0(X) = \E[Y \mid X] \in \R^q$ (covering multinomial choice probabilities, multi-equation reduced forms, and multi-outcome GEE), while allowing distinct $X^{(a)}$ or arm indicators $D^{(a)}$ also accommodates multi-arm regressions such as $(g_0(1, Z), g_0(0, Z))$ in $\E[\tau_0(Z)^2]$. For any fixed $\theta \in \Theta$, each coordinate $M_j(\theta) := \E[\psi_j(W, \theta, g_0)]$ is a smooth nonlinear functional of $g_0$.

\begin{example}[Hotz--Miller dynamic discrete choice]\label{ex:gmm-worked}
Following Hotz and Miller~\cite{hotzmiller1993} and Chernozhukov, Escanciano, Ichimura, Newey, and Robins~\cite{ceink2022}, consider a binary dynamic discrete choice model in which an agent chooses between alternatives $j \in \{1, 2\}$ in a stationary continuing decision problem to maximize expected present discounted utility. We observe $T$ successive transitions per i.i.d.\ panel $W = (X_1', Y_{21}, \dots, X_T', Y_{2T}, X_{T+1}')'$. The discount factor is $\delta \in (0, 1)$, and per-period utility from choice $j$ is $U_{tj} = D_j(X_t)'\theta_0 + \varepsilon_{tj}$, where $\{X_t\}$ is a stationary first-order Markov state process (potentially high-dimensional), $\theta_0 \in \R^d$ is the structural utility parameter, and the taste shocks $(\varepsilon_{t1}, \varepsilon_{t2})$ are i.i.d.\ with a known distribution, independent at date $t$ of $X_t$ and past variables, and the next state $X_{t+1}$ is independent of $(\varepsilon_{t1}, \varepsilon_{t2})$ given $(X_t, Y_{2t})$. Assume that alternative $j = 1$ is a renewal choice (so the distribution of $X_{t+1}$ given $(X_t, Y_{1t} = 1)$ does not depend on $X_t$) with constant deterministic payoff $D_1(x) \equiv d_1$, and write $D(X_t) := D_2(X_t) - D_1(X_t)$ and $Y_{jt} \in \{0, 1\}$ for the indicator of choice $j$. Let $g_{10}(x) := \Pr(Y_{2t} = 1 \mid X_t = x)$ be the conditional choice probability of alternative~$2$, and let $\Lambda$ denote the CDF of $\varepsilon_{t1} - \varepsilon_{t2}$. Assuming interior choice probabilities, invertible $\Lambda$ on the relevant range, and finite expected values, Hotz--Miller inversion yields there is a known function $\Gamma(p)$ (for independent Type~I extreme value shocks, $\Lambda(a) = (1 + e^{-a})^{-1}$, $\Lambda^{-1}(p) = \log(p/(1 - p))$, and $\Gamma(p) = \gamma_{\rm E} - \log(1 - p)$ with Euler's constant $\gamma_{\rm E}$) such that
\[
 \Lambda^{-1}\big(g_{10}(X_t)\big)
 = D(X_t)'\theta_0 + \delta\,\E\big[\Gamma(g_{10}(X_{t+1})) \mid X_t, Y_{2t} = 1\big] - \delta\,g_{30},
\]
where $g_{30} := \E[\Gamma(g_{10}(X_{t+1})) \mid Y_{1t} = 1]$ is a scalar renewal continuation constant; because both the renewal payoff $d_1'\theta_0$ and the expected continuation value under renewal are constant, the ex ante value equals $\Gamma(g_{10}(x))$ up to a constant that cancels in the difference between the two continuation values.

Rather than forming a pseudo-log-likelihood score (which would introduce $\E[\Gamma(g_{10}(X_{t+1})) \mid X_t, Y_{2t} = 1]$ as a sequential regression of a generated outcome), we bundle $g_3$ into the finite-dimensional parameter vector $\theta_{\rm aug} := (\theta', g_3)' \in \R^{d+1}$ and multiply the inversion identity by $Z(X_t)Y_{2t}$ for any instrument vector $Z(X_t) \in \R^r$. By iterated expectations, the second-stage regression drops out completely, yielding the $(r + 1)$-dimensional CCP-inversion GMM system $\psi(W, \theta_{\rm aug}, g_1) = (\psi_1', \psi_2)'$ with
\begin{align*}
 \psi_1(W, \theta, g_3, g_1)
 &:= \frac{1}{T}\sum_{t=1}^{T} Z(X_t)\,Y_{2t}\Big[\Lambda^{-1}\big(g_1(X_t)\big) - D(X_t)'\theta - \delta\,\Gamma\big(g_1(X_{t+1})\big) + \delta\,g_3\Big], \\
 \psi_2(W, \theta, g_3, g_1)
 &:= \frac{1}{T}\sum_{t=1}^{T} Y_{1t}\Big[\Gamma\big(g_1(X_{t+1})\big) - g_3\Big].
\end{align*}
This moment system allows arbitrary transitions under choice~$2$ and depends only on the single choice probability $g_{10}$ ($q = 1$; for $J > 2$ alternatives with a renewal action, the same inversion depends on the $(J - 1)$-vector of parallel choice probabilities $g_{10} \in \R^{J-1}$). Because $\psi_1$ involves $Y_{2t}$ and evaluates $g_1$ at both $X_t$ and $X_{t+1}$, it is a smooth $Y$-dependent functional of $g_1$ on each i.i.d.\ panel $W_i$, so the universal U-statistic~\eqref{eq:est-m-univ} applies across distinct panels (using $Y_{21} - \gh_1(X_1)$ as the panel residual by stationarity while retaining all transitions in the derivative Riesz equation). Design~3 in Section~\ref{sec:sim} examines the persistent-state specialization ($X_2 = X_1$ under choice~$2$, with $g_{30}$ absorbed into the intercept), where the inversion holds pointwise in $X_1$.
\end{example}

\subsubsection*{Debiased moments for vector-valued nuisances}

To debias the vector nuisance $g_0 = (g_{0,1}, \dots, g_{0,q})'$, equip each coordinate $a \in \{1, \dots, q\}$ with a low-dimensional learned working space $\calH_{k_a}^{(a)} = \operatorname{span}\{b^{(a)}\}$ fitted on $\calT$ (or a single shared basis $b(x)$ when $X^{(a)} \equiv X$), kernel $\Kh_a$, projection operator $\Pih_a$, and residual $\widehat{\varepsilon}_i^{(a)} := Y_i^{(a)} - \gh_a(X_i^{(a)})$ for fully observed outcomes. Stacking these spaces gives the product working space $\calH_K := \calH_{k_1}^{(1)} \times \cdots \times \calH_{k_q}^{(q)}$ of total dimension $K := \sum_{a=1}^q k_a$, block-diagonal operator $\Pih := \operatorname{diag}(\Pih_1, \dots, \Pih_q)$, and stacked residual-proxy vector
\[
 z_j := \Big((W_{\calH,1}b^{(1)}(X_j^{(1)})\widehat{\varepsilon}_j^{(1)})', \dots, (W_{\calH,q}b^{(q)}(X_j^{(q)})\widehat{\varepsilon}_j^{(q)})'\Big)' \in \R^K.
\]
For each moment coordinate $j = 1, \dots, r$, let $\widehat{\alpha}_j(\cdot; \theta, g) = (\widehat{\alpha}_{j,1}, \dots, \widehat{\alpha}_{j,q})'$ denote the automatic first-order Riesz representer vector estimated by Riesz regression (Chernozhukov, Newey, and Singh~\cite{cns2022}) for the directional derivative $h \mapsto \E[D_g\psi_j(W, \theta, g)[h]] = \sum_{a=1}^q \E[\alpha_{0,j,a}(X^{(a)}; \theta, g)h_a(X^{(a)})]$.

When outcomes are fully observed with common regressors, $\psi_c$ depends only on $(X, \theta, g(X))$, and $\widehat{M}_c^{(1)}$ uses the exact gradient at $\gh$, the direct order-3 estimator~\eqref{eq:est3} extends to coordinate $c$ by replacing scalar derivatives with the gradient $\nabla_g\psi_{c,i} \in \R^q$, Hessian $H_{c,i} = \nabla_g^2\psi_{c,i} \in \R^{q \times q}$, and third-derivative tensor $T_{c,i} = \nabla_g^3\psi_{c,i}$ contracted against $\widehat{\varepsilon}_i$ and the distinct-index vector proxies $v_{ij} := (\Kh_1(X_i, X_j)\widehat{\varepsilon}_j^{(1)}, \dots, \Kh_q(X_i, X_j)\widehat{\varepsilon}_j^{(q)})' \in \R^q$:
\begin{equation}\label{eq:gmm-vec-u3}
 \widehat{M}_c^{(3)}(\theta)
 := \widehat{M}_c^{(1)}(\theta)
    + \Un^{(2)}\big[\widehat{\varepsilon}_i' H_{c,i} v_{ij}\big]
    - \frac{1}{2}\,\Un^{(3)}\big[v_{ij}' H_{c,i} v_{i\ell}\big]
    + \frac{1}{6}\,\Un^{(3)}\big[T_{c,i}[\widehat{\varepsilon}_i, v_{ij}, v_{i\ell}]\big].
\end{equation}
Because $i, j, \ell$ are distinct observations, within-observation cross-equation outcome covariance $\Cov(Y_i^{(a)}, Y_i^{(b)} \mid X_i)$ never leaks into the bias. For general $Y$-dependent moments (such as Example~\ref{ex:gmm-worked}) or arbitrary order $m \ge 3$, the universal degree-$m$ expansion~\eqref{eq:est-m-univ} in Appendix~\ref{app:universal-mth} applies directly to vector $g_0$ via the multilinear Gateaux derivatives $D_g^r\psi_j(W_i, \theta, \gh)$ and block-diagonal operator $\Pih$; even for $q = 1$, the universal construction uses separate residual leaves and cancels terms through order $m - 1$ under exact reproduction (whereas the specialized scores~\eqref{eq:est-m-riesz} and~\eqref{eq:est-m-causal} also use the center residual to reach order $m$ in the direct and joint expansions), with masked outcomes weighted as specified after Proposition~\ref{prop:univ-mth}.

\subsubsection*{GMM estimation, one-step Newton updates, and the JLOO hybrid}

Collecting the debiased moment coordinates into $\widehat{M}^{(m)}(\theta) = (\widehat{M}_1^{(m)}(\theta), \dots, \widehat{M}_r^{(m)}(\theta))'$ and taking a symmetric positive definite weighting matrix $\widehat{\Omega} \in \R^{r \times r}$ converging in probability to $\Omega \succ 0$, the deeply debiased GMM estimator minimizes
\begin{equation}\label{eq:gmm-obj}
 \thh_{\rm GMM}^{(m)} := \arg\min_{\theta \in \Theta} \widehat{M}^{(m)}(\theta)'\,\widehat{\Omega}\,\widehat{M}^{(m)}(\theta).
\end{equation}
Minimizing~\eqref{eq:gmm-obj} directly requires re-evaluating Riesz representers and U-statistics at every candidate $\theta$ inside a numerical optimizer. To avoid that repeated computation, one can start from a preliminary order-1 automatic DML pilot $\widetilde{\theta}$ satisfying $\norm{\widetilde{\theta} - \theta_0} = o_p(n^{-1/4})$ and take a single \emph{one-step Newton--GMM update}:
\begin{equation}\label{eq:gmm-onestep}
 \thh_{\rm 1\text{-}step}^{(m)} := \widetilde{\theta} - \big(\widehat{G}'\widehat{\Omega}\widehat{G}\big)^{-1}\widehat{G}'\widehat{\Omega}\,\widehat{M}^{(m)}(\widetilde{\theta}),
\end{equation}
where $\widehat{G} := \partial_\theta \widehat{M}^{(m)}(\widetilde{\theta}) \in \R^{r \times d}$ is the sample Jacobian of the debiased moment vector at $\widetilde{\theta}$. Evaluating $\widehat{G}$ at $\widetilde{\theta}$ cancels the pilot error $\widetilde{\theta} - \theta_0$ to first order (leaving an $O_p(\norm{\widetilde{\theta} - \theta_0}^2)$ remainder) while computing $\widehat{\alpha}_j(\cdot; \widetilde{\theta})$ and the debiased moments only once. Starting from $\widehat{\theta}^{(0)} := \widetilde{\theta}$, one can likewise run a fixed number $L \ge 1$ of iterated Newton--GMM steps,
\begin{equation}\label{eq:gmm-Lstep}
 \widehat{\theta}^{(t)}
 := \widehat{\theta}^{(t-1)}
    - \big(\widehat{G}_t'\widehat{\Omega}_t\widehat{G}_t\big)^{-1}\widehat{G}_t'\widehat{\Omega}_t\,\widehat{M}^{(m)}\big(\widehat{\theta}^{(t-1)}\big)
 \qquad (t = 1, \dots, L),
\end{equation}
updating the Jacobian $\widehat{G}_t := \partial_\theta \widehat{M}^{(m)}(\widehat{\theta}^{(t-1)})$ and weighting matrix $\widehat{\Omega}_t$ at each step; each extra step squares the pilot error and relaxes the required pilot rate (two steps require only $\norm{\widetilde{\theta} - \theta_0} = o_p(n^{-1/8})$).

For fully observed parallel outcomes with vector-valued nuisances ($q > 1$), the DDML-JLOO GMM hybrid is especially convenient because it avoids forming third-derivative tensors altogether. Using the stacked leave-one-out coefficient vector $\widehat{\gamma}_{-i} := (n - 1)^{-1}\sum_{j \ne i} z_j \in \R^K$ and its unbiased $K \times K$ covariance estimator of $\widehat{\gamma}_{-i}$ $\widehat{V}_{-i} := [(n - 1)(n - 2)]^{-1}\sum_{j \ne i}(z_j - \widehat{\gamma}_{-i})(z_j - \widehat{\gamma}_{-i})'$, form the coordinate-wise leave-one-out update $\widetilde{g}_{-i} = (\widetilde{g}_{-i,1}, \dots, \widetilde{g}_{-i,q})'$ with $\widetilde{g}_{-i,a}(x^{(a)}) := \gh_a(x^{(a)}) + b^{(a)}(x^{(a)})'\widehat{\gamma}_{-i}^{(a)}$. Applying the low-rank Jensen trace correction to each moment coordinate gives
\begin{align*}
 \widehat{M}_j^{\rm JLOO}(\theta)
 &:= \frac{1}{n}\sum_{i=1}^{n}\Big\{
  \psi_j(W_i, \theta, \widetilde{g}_{-i})
  + \sum_{a=1}^{q}\widehat{\alpha}_{j,a}(X_i^{(a)}; \theta, \widetilde{g}_{-i})\big(Y_i^{(a)} - \widetilde{g}_{-i,a}(X_i^{(a)})\big) \\
 &\qquad\qquad + \operatorname{tr}\!\big(\widehat{V}_{-i}(G_{\alpha, j, i} - \tfrac{1}{2}H_{\psi, j, i})\big)
 \Big\},
\end{align*}
where $H_{\psi, j, i}, G_{\alpha, j, i} \in \R^{K \times K}$ are the second-derivative and Riesz-derivative matrices along the $K$ basis directions of $\calH_K$ (defined explicitly in Remark~\ref{rem:gen-jloo}). Because all $q$ updates share the same evaluation records $j \ne i$, $\widehat{V}_{-i}$ automatically captures cross-equation residual covariance, the required derivatives can be evaluated in $O(nK^2)$ operations at fixed $q, r$, and $\widehat{M}^{\rm JLOO}(\widetilde{\theta})$ plugs directly into the one-step update~\eqref{eq:gmm-onestep}. Unlike the U-statistic moments above, $\widehat{M}^{\rm JLOO}(\theta)$ does not have a fixed U-statistic degree, so Proposition~\ref{prop:gmm-ext} below focuses on the finite-degree U-statistic GMM estimators.

\subsubsection*{Joint jackknife covariance, optimal weighting, and overidentification testing}

Let $\Sigma_M \in \R^{r \times r}$ denote the asymptotic covariance matrix of $\sqrt{n}\,\widehat{M}^{(m)}(\theta_0)$. For degree-3 U-statistic moments, we estimate $\Sigma_M$ at any $\theta$ by the rescaled joint delete-one jackknife covariance
\begin{equation}\label{eq:gmm-jack-cov}
 \widehat{\Sigma}_M(\theta) := (n - 1)\sum_{s=1}^{n}
 \big\{\widehat{M}_{-s}^{(3)}(\theta) - \overline{M}_{\rm jack}^{(3)}(\theta)\big\}
 \big\{\widehat{M}_{-s}^{(3)}(\theta) - \overline{M}_{\rm jack}^{(3)}(\theta)\big\}',
\end{equation}
where $\overline{M}_{\rm jack}^{(3)}(\theta) := n^{-1}\sum_{s=1}^{n}\widehat{M}_{-s}^{(3)}(\theta)$ and all $r$ coordinates of $\widehat{M}_{-s}^{(3)}(\theta)$ delete the same evaluation record $s$ (for the direct vector and specialized scalar scores, computed in $O(nK^2)$ operations per coordinate at fixed $q$, reducing to $O(nk^2)$ when $q = 1$). Standard two-step optimal GMM sets $L = 2$, $\widehat{\Omega}_1 = I_r$, and $\widehat{\Omega}_2 = \widehat{\Sigma}_M(\widehat{\theta}^{(1)})^{-1}$. When $r>d$ and the drift is $o_p(n^{-1/2})$, the Hansen statistic uses the final efficiently weighted iterate,
\[
 J_n^{(3)}:=n\,\widehat M^{(3)}(\widehat\theta^{(L)})^{\prime}\widehat\Omega_L
                 \,\widehat M^{(3)}(\widehat\theta^{(L)}).
\] In a just-identified GEE system ($r = d$), $\widehat{\Omega}$ drops out and~\eqref{eq:gmm-onestep} simplifies to $\thh_{\rm 1\text{-}step}^{(m)} = \widetilde{\theta} - \widehat{G}^{-1}\widehat{M}^{(m)}(\widetilde{\theta})$ with asymptotic covariance $G_0^{-1}\Sigma_M (G_0^{-1})'$. Proposition~\ref{prop:gmm-ext} in Section~\ref{sec:theory-gmm} establishes the asymptotic linear expansion, working-model orthogonality, consistency of $\widehat{\Sigma}_M$, the Hansen $J$-limit, and the fixed $L$-step rate relaxation; Design~3 in Section~\ref{sec:sim} evaluates this GMM construction on the overidentified Hotz--Miller model.

\section{Computational Experiments}\label{sec:sim}

This section reports three main simulation experiments: the four canonical scalar benchmarks with jackknife standard-error calibration (Design~1), counterfactual McFadden surplus near the $g = 1$ boundary comparing unregularized and ridge-regularized Causal DDML-JLOO with order-3 DDML (Design~2), and an overidentified Hotz--Miller dynamic discrete choice GMM model (Design~3). Three supplementary experiments covering high-dimensional $p = 120$ cross-fitting and bias-aware intervals (Design~C.1), finite-order bias and variance and order selection (Design~C.2), and Shannon-entropy overshoot with 3-record cubic completion (Design~C.3) appear in Appendix~\ref{app:extra-sim}. All fast $O(nk^2)$ triple U-statistics, $O(nk^2)$ leave-one-out jackknife standard errors, and $O(nm^2)$ Newton power-sum recurrences were verified against brute-force computation to machine precision ($< 10^{-14}$ relative error).

\subsubsection*{Design 1: Bias reduction and jackknife standard-error calibration}

We draw $n = 600$ evaluation observations across $400$ replications with $X \sim N(0, I_3)$ and project onto the 2-dimensional working space $\calH_2 = \operatorname{span}\{1, X_1\}$. Recall from Section~\ref{sec:mechanisms} that $\Kh(x, x') = b(x)'W_{\calH}b(x')$ has Gram operator error $\omega_{\calH} = \norm{\Pi - \Pih}_{\op}$ when $W_{\calH} = (1 - \omega_{\calH})\Sigma_{\calH}^{-1}$. Here $\Sigma_{\calH} = I_2$, and we set $W_{\calH} = 0.85\,I_2$ to introduce a deliberate $15\%$ Gram-reproduction error ($\omega_{\calH} = 0.15$) across Examples~\ref{ex:variance}--\ref{ex:policy}. For the continuous targets (explained variance $\theta_0 = 0.4550$ and policy value $\theta_0 = 0.5431$ at $c = 0$ and $\tau = 0.5$), $g_0(X) = 0.20 + 0.55 X_1 + 0.30 X_2 - 0.15 X_3$, $Y = g_0(X) + U$ with $U \sim N(0, 0.60^2)$, and $\delta_g(X) = c_\delta(0.85 + 0.75 X_1 + 0.18 X_2)$ with $c_\delta = 0.35$ (variance) and $c_\delta = 0.40$ (policy). For the binary-choice targets (McFadden surplus $\theta_0 = 1.1601$ and Shannon entropy $\theta_0 = 0.5946$), $\eta(X) = 0.70 + 0.65 X_1 + 0.30 X_2 - 0.15 X_3$, $g_0(X) = \operatorname{expit}(\eta(X))$ where $\operatorname{expit}(u) := (1 + e^{-u})^{-1}$, $Y \sim \operatorname{Bernoulli}(g_0(X))$, and $\gh(X) = \operatorname{expit}(\eta(X) - 0.22(2.2 + 1.8 X_1 + 0.35 X_2))$ clipped to $[0.04, 0.94]$.

\begin{table}[!htbp]
\centering
\caption{Design 1: Bias and standard-error calibration across four benchmarks.}
\label{tab:design1}
\scriptsize\setlength{\tabcolsep}{2.4pt}
\begin{tabular}{@{}lrrrrrrrr@{}}
\toprule
 & \multicolumn{4}{c}{Bias} & \multicolumn{3}{c}{Std.\ error (DDML-U3)} & 95\% Cov. \\
\cmidrule(lr){2-5}\cmidrule(lr){6-8}
Functional & DML & DDML-U2 & DDML-U3 & DDML-JLOO & True SD & DML & Jack. & (DDML-U3) \\
\midrule
Second moment & $-0.1620$ & $-0.0281$ & $-0.0080$ & $-0.0080$ & 0.0464 & 0.0548 & 0.0443 & 0.94 \\
McFadden surplus & $-0.0814$ & $-0.0361$ & $-0.0180$ & $-0.0123$ & 0.0615 & 0.0449 & 0.0614 & 0.94 \\
Shannon entropy & $+0.0366$ & $+0.0094$ & $+0.0042$ & $+0.0040$ & 0.0160 & 0.0075 & 0.0153 & 0.92 \\
Policy value & $-0.0187$ & $-0.0060$ & $-0.0025$ & $-0.0013$ & 0.0230 & 0.0235 & 0.0223 & 0.94 \\
\bottomrule
\end{tabular}
\par\smallskip\noindent\parbox{\linewidth}{\footnotesize\emph{Notes:} Evaluation sample $n = 600$, 400 replications, deliberate Gram-reproduction error $\omega_{\calH} = 0.15$, across $\E[g_0^2]$, $\E[-\log(1-g_0)]$, $\E[H(g_0)]$, and entropy-regularized policy value ($c = 0, \tau = 0.5$). True SD is the Monte Carlo standard deviation of DDML-U3, DML and Jack.\ are average ordinary DML and exact delete-one jackknife standard errors, and 95\% Cov.\ reports empirical coverage of DDML-U3 jackknife confidence intervals.}
\end{table}

It can be seen from Table~\ref{tab:design1} that absolute bias falls by a factor of 2.0 to 3.5 across the four targets when moving from order~2 to order~3. On McFadden surplus, the Monte Carlo standard deviation of order~3 is 0.0615, the average DML standard error is 0.0449, and the average jackknife standard error is 0.0614. On Shannon entropy, the corresponding figures are 0.0160, 0.0075, and 0.0153. Empirical coverage of the order-3 jackknife confidence intervals ranges from 92\% to 94\% across the four targets.

\subsubsection*{Design 2: Counterfactual McFadden surplus as working-space rank \texorpdfstring{$k$}{k} grows}

We estimate counterfactual McFadden consumer surplus $\theta_0 = \E[-\log(1 - g_0(1, Z))] = 1.1847$ from $n = 300$ observations ($400$ replications) with $Z \sim \operatorname{Uniform}([-1, 1]^{50})$, true treated choice probability $g_0(1, Z) = 0.68 + 0.16 Z_1 \in [0.52, 0.84]$, true propensity $e_0(Z) = \operatorname{expit}(0.60 Z_1)$, strongly misspecified propensity $\widehat{e}(Z) = \operatorname{expit}(0.60 Z_1 - 0.70)$, and regression error $\delta_g = -0.20 - 0.10 Z_1$ captured completely by $\calH_2 = \operatorname{span}\{1, Z_1\}$. We vary the working-space rank $k \in \{1, 2, 10, 20, 35, 50\}$ by appending irrelevant orthogonal coordinates $Z_2, \dots, Z_{k-1}$. We compare four estimators: naive causal LOO, half-corrected JLOO ($+\tfrac{1}{2}\phi''\widehat{v}_{-i}$), full Causal DDML-JLOO ($+(\ah_i - \tfrac{1}{2})\phi''\widehat{v}_{-i}$), and counterfactual order-3 DDML.
At $k = 1$, the basis is the normalized error direction; the target $\theta_0$ is computed by numerical integration over $Z_1$, and for JLOO we clip $\widetilde{g}_{-i}$ to $[0.02, 0.96]$ when evaluating $\phi$ and its derivatives while keeping the raw update in the outcome residual (here and in Design~C.2, RMSE is the square root of squared Monte Carlo bias plus sample variance).

\begin{table}[!htbp]
\centering
\caption{Design 2: Counterfactual McFadden surplus across working-space rank.}
\label{tab:design2}
\scriptsize\setlength{\tabcolsep}{3.0pt}
\begin{tabular}{@{}rrrrrrrr@{}}
\toprule
Rank & \multicolumn{4}{c}{Bias} & \multicolumn{3}{c}{RMSE} \\
\cmidrule(lr){2-5}\cmidrule(lr){6-8}
$k$ & Naive LOO & Half JLOO & DDML-JLOO & DDML-U3 & Naive LOO & DDML-JLOO & DDML-U3 \\
\midrule
1 & $-0.0299$ & $-0.0160$ & $-0.0047$ & $-0.0134$ & 0.1347 & 0.1390 & 0.1307 \\
2 & $-0.0584$ & $-0.0284$ & $-0.0031$ & $-0.0135$ & 0.1312 & 0.1316 & 0.1134 \\
10 & $-0.4796$ & $-0.0668$ & $+0.2879$ & $-0.0188$ & 0.5675 & 0.5234 & 0.1202 \\
20 & $-1.1013$ & $+0.2896$ & $+1.5758$ & $-0.0090$ & 1.2179 & 1.9675 & 0.1292 \\
35 & $-1.9545$ & $+1.4062$ & $+4.6863$ & $-0.0134$ & 2.0636 & 5.2482 & 0.1381 \\
50 & $-2.6806$ & $+3.0772$ & $+8.5654$ & $-0.0120$ & 2.8068 & 9.2541 & 0.1377 \\
\bottomrule
\end{tabular}
\par\smallskip\noindent\parbox{\linewidth}{\footnotesize\emph{Notes:} Counterfactual McFadden consumer surplus $\theta_0 = \E[-\log(1 - g_0(1, Z))] = 1.1847$ under strongly misspecified propensity ($n = 300$, 400 replications).}
\end{table}

Table~\ref{tab:design2} reports the results. At $k = 2$, the absolute biases of naive causal LOO, full Causal DDML-JLOO, and order-3 DDML are 0.0584, 0.0031, and 0.0135, and full Causal DDML-JLOO likewise has the smallest absolute bias at $k = 1$. In contrast, order-3 DDML attains the smallest RMSE across the entire rank grid. At $k = 50$, its RMSE is 0.1377, compared with 9.2541 for full Causal DDML-JLOO.

\paragraph{Ridge regularization for Causal DDML-JLOO at larger $k$.}
Table~\ref{tab:design2b} repeats Design~2 on fresh draws with the treated Gram matrix $\widehat{\Sigma}_1 = n_{\rm tr}^{-1}\sum_i D_i b_i b_i'$ estimated on $2{,}000$ training observations. We compare the near-exact inverse $(\widehat{\Sigma}_1 + 10^{-6}I)^{-1}$ against a ridge-stabilized inverse $(\widehat{\Sigma}_1 + \lambda_k I)^{-1}$ with $\lambda_k = 0.5k/n_1$ (a sample-adaptive rule using the evaluation treated count $n_1$), varying the upper probability cap ($0.96$ vs.\ $0.92$, with lower cap $0.02$ applied throughout each JLOO score).

\begin{table}[!htbp]
\centering
\caption{Design 2 with a training-sample Gram matrix.}
\label{tab:design2b}
\footnotesize\setlength{\tabcolsep}{4.5pt}
\begin{tabular}{@{}rlrrrrr@{}}
\toprule
Rank & & & & 95\% & $\Pr(g_{\rm raw}$ & $q_{99}$ \\
$k$ & Estimator & Bias & RMSE & Cov. & $> 0.90)$ & $(g_{\rm raw})$ \\
\midrule
2 & Straight DDML-JLOO & $+0.0032$ & 0.1352 & 0.9950 & 0.015 & 0.834 \\
& Ridge DDML-JLOO & $+0.0100$ & 0.1340 & 0.9950 & 0.012 & 0.829 \\
& Counterfactual DDML-U3 & $-0.0056$ & 0.1167 & 0.9400 & 0.000 & 0.539 \\
\midrule
10 & Straight DDML-JLOO & $+0.4668$ & 0.7999 & 0.7800 & 0.088 & 1.008 \\
& Ridge DDML-JLOO & $+0.1045$ & 0.2376 & 0.9600 & 0.050 & 0.949 \\
& Counterfactual DDML-U3 & $-0.0055$ & 0.1193 & 0.9650 & 0.000 & 0.539 \\
\midrule
20 & Straight DDML-JLOO & $+2.1989$ & 2.7834 & 0.2750 & 0.155 & 1.136 \\
& Ridge DDML-JLOO & $+0.2156$ & 0.3653 & 0.8650 & 0.066 & 0.992 \\
& Counterfactual DDML-U3 & $+0.0047$ & 0.1338 & 0.9600 & 0.000 & 0.539 \\
\midrule
50 & Straight DDML-JLOO & $+12.6483$ & 13.7843 & 0.0025 & 0.257 & 1.412 \\
& Ridge DDML-JLOO & $+0.2329$ & 0.3736 & 0.8100 & 0.053 & 0.991 \\
& Counterfactual DDML-U3 & $-0.0195$ & 0.1486 & 0.9875 & 0.000 & 0.539 \\
\bottomrule
\end{tabular}
\par\medskip
\begin{tabular}{@{}r rrrr@{}}
\toprule
Rank & \multicolumn{2}{c}{Original inverse} & \multicolumn{2}{c}{Ridge inverse} \\
\cmidrule(lr){2-3}\cmidrule(lr){4-5}
$k$ & RMSE, cap .96 & RMSE, cap .92 & RMSE, cap .96 & RMSE, cap .92 \\
\midrule
2 & 0.1352 & 0.1347 & 0.1336 & 0.1340 \\
10 & 0.7999 & 0.3587 & 0.4043 & 0.2376 \\
20 & 2.7834 & 1.0024 & 0.7062 & 0.3653 \\
50 & 13.7843 & 4.2258 & 0.6908 & 0.3736 \\
\bottomrule
\end{tabular}
\par\smallskip\noindent\parbox{\linewidth}{\footnotesize\emph{Notes:} Target $\theta_0 = 1.1847$, $n = 300$, 400 replications, treated Gram estimated on 2,000 training observations. In the upper panel the JLOO upper caps are $.96$ for the original inverse and $.92$ for ridge. JLOO coverage uses the empirical standard error of the individual scores (omitting dependence across leave-one-out updates), whereas Order 3 uses the exact delete-one jackknife. The last two columns summarize raw JLOO updates before clipping (mean exceedance frequency and mean within-replication 99th percentile), and the corresponding population values for $\gh$ under Order 3.}
\end{table}

At $k = 50$ with the upper cap fixed at .96, ridge regularization reduces RMSE from 13.7843 to 0.6908 (a factor of 20.0). With the cap at .92, ridge reduces RMSE from 4.2258 to 0.3736 (a factor of 11.3). At $k=50$, tightening the cap lowers RMSE under both inverse Gram matrices. At $k=2$, the ridge RMSE changes from 0.1336 to 0.1340. DDML-U3, which evaluates its derivatives at the training fit, achieves RMSE 0.1486 at $k = 50$, with jackknife interval coverage of 94.00\%, 96.50\%, 96.00\%, and 98.75\% across the four ranks.

\subsubsection*{Design 3: Overidentified Hotz--Miller dynamic discrete choice GMM}

To examine finite-sample GMM behavior in a stylized scalar specialization of Example~\ref{ex:gmm-worked}, we observe one state and choice per agent ($T=1$), with logit taste shocks $\Lambda(a) = (1 + e^{-a})^{-1}$ and $\Gamma(p) = -\log(1 - p)$ (up to the additive Euler constant absorbed into the intercept), $D(X_1) = (1, X_1)'$, and persistent state $X_2 = X_1$ under choice~$2$ (with $g_{30}$ normalized into the intercept). Drawing $X_1 \sim \mathrm{Uniform}[-1, 1]$ with discount factor $\delta = 0.85$ and true parameter (with a composite intercept) $\theta_0 = (\theta_{01}, \theta_{02})' = (-0.90, 0.85)'$, the true conditional choice probability $g_0(X_1) = \Pr(Y = 1 \mid X_1)$ solves the closed-form Hotz--Miller logit inversion
\[
 \log g_0(X_1) - (1 - \delta)\log\big(1 - g_0(X_1)\big) = \theta_{01} + \theta_{02} X_1,
\]
where the intercept absorbs the state-independent renewal continuation value. This gives the scalar overidentified moment system $\psi(W, \theta, g) := Z(X_1)\{\theta_1 + \theta_2 X_1 - \log g(X_1) + (1 - \delta)\log(1 - g(X_1))\}$.
We use three instruments $Z(X_1) = (1, X_1, X_1^2)'$, giving $r = 3$ moment equations for $d = 2$ parameters and one overidentifying restriction. We evaluate a simulated pilot $\gh$ obtained by shrinking the true log odds ($\operatorname{logit}\gh = 0.45\operatorname{logit}g_0 + 0.25$) using the 3-dimensional learned working space $\calH_3 = \operatorname{span}\{1, \gh, \widehat{f}\}$, where $\widehat{f}$ is fitted by ridge-regularized quadratic regression of the training residuals $Y - \gh(X_1)$ on $(1, X_1, X_1^2)$, with $n_{\rm tr} = n = 500$ and $400$ replications. For every estimator, we form optimal two-step GMM weights $\widehat{\Omega} = \widehat{\Sigma}_M^{-1}$ (using empirical moment covariances for plug-in and DML GMM, and exact delete-one jackknife covariances for order-2 DDML, order-3 DDML, and JLOO-GMM), compute 95\% sandwich confidence intervals for the composite intercept and slope, and test the overidentifying restriction against the 5\% $\chi^2_1$ critical value.
Because the moments are linear in $\theta$, the Newton linearization is exact for a fixed weight; for JLOO, we clip $\widetilde{g}_{-i}$ to $[0.02, 0.98]$ and compute its delete-one jackknife values directly.

\begin{table}[!htbp]
\centering
\caption{Design 3: Overidentified Hotz--Miller dynamic discrete choice GMM.}
\label{tab:design6}
\footnotesize\setlength{\tabcolsep}{5.5pt}
\begin{tabular}{@{}lrrrrrrr@{}}
\toprule
 & \multicolumn{2}{c}{$\theta_1$} & \multicolumn{2}{c}{$\theta_2$} & \multicolumn{2}{c}{95\% Coverage} & $J$-rej \\
\cmidrule(lr){2-3}\cmidrule(lr){4-5}\cmidrule(lr){6-7}
GMM Estimator & Bias & RMSE & Bias & RMSE & $\theta_1$ & $\theta_2$ & (5\%) \\
\midrule
Plug-in GMM & $+0.3312$ & 0.3312 & $-0.5279$ & 0.5279 & 0.000 & 0.000 & 1.000 \\
DML GMM & $+0.0686$ & 0.0821 & $-0.1127$ & 0.1345 & 0.690 & 0.693 & 0.083 \\
DDML-U2 GMM & $+0.0228$ & 0.0589 & $-0.0357$ & 0.0955 & 0.940 & 0.950 & 0.052 \\
DDML-U3 GMM & $+0.0090$ & 0.0598 & $-0.0138$ & 0.0977 & \textbf{0.950} & \textbf{0.965} & \textbf{0.048} \\
DDML-JLOO GMM & $+0.0096$ & 0.0622 & $-0.0164$ & 0.1019 & 0.948 & 0.970 & 0.045 \\
\bottomrule
\end{tabular}
\par\smallskip\noindent\parbox{\linewidth}{\footnotesize\emph{Notes:} Binary dynamic discrete choice GMM with $r = 3$ moments, $d = 2$ parameters ($\theta_0 = (-0.90, 0.85)'$, discount factor $\delta = 0.85$), $n = 500$, and 400 replications. Bold highlights DDML-U3 coverage and Hansen $J$-test calibration.}
\end{table}

It can be seen from Table~\ref{tab:design6} that coordinate-wise higher-order debiasing substantially improves both structural parameter coverage and Hansen $J$-test calibration. Because $-\log g_0(X)$ has pronounced curvature at low-to-moderate choice probabilities, plug-in GMM exhibits zero coverage and a 100\% $J$-test rejection rate. Ordinary DML GMM leaves substantial bias ($+0.0686$ for $\theta_1$ and $-0.1127$ for $\theta_2$), resulting in 69\% empirical coverage and an 8.3\% rejection rate for the 5\% Hansen $J$-test. DDML-U2 GMM reduces DML bias by roughly a factor of three and brings coverage close to nominal levels (94.0\% and 95.0\%). DDML-U3 GMM reduces the remaining bias by another factor of 2.5 (to $+0.0090$ and $-0.0138$), yields 95.0\% and 96.5\% jackknife sandwich coverage, and brings the $J$-test rejection rate to 4.8\%. Low-rank DDML-JLOO GMM yields comparable bias reduction, coverage (94.8\% and 97.0\%), and $J$-test size (4.5\%). The two order-3 RMSEs, 0.0598 and 0.0977, are slightly larger than their order-2 counterparts, 0.0589 and 0.0955.

\section{Theoretical Guarantees}\label{sec:theory}

This section collects the general $m$-th order bias, computation, and variance theory and its order-3 corollaries, learned-kernel rates, DDML-JLOO guarantees, oracle inference and jackknife results, bias-aware confidence intervals, and GMM asymptotics for the estimators developed in Sections~\ref{sec:estimators} and~\ref{sec:gmm}. All proofs appear in Appendix~\ref{app:proofs} in the same order.

\subsection{General \texorpdfstring{$m$}{m}-th order debiasing and order-3 corollaries}\label{sec:theory-order3}

To derive the bias at each degree $m$, we hold the training sample $\calT$ fixed and average over the independent evaluation sample. When the estimator is integrable over both samples, this average is a version of its conditional expectation given $\calT$. The order-3 bias formulas follow by taking $m=3$.

\begin{theorem}[General $m$-th order bias, $O(nm^2)$ rank-one computation, and Hoeffding variance]\label{prop:mth-order}
Fix an integer $m \ge 3$ and suppose that $\phi(x, \cdot)$ is $(m+1)$-times continuously differentiable along the segment between $\gh$ and $g_0$, with $n\ge m$. Conditional on $\calT$, assume absolute integrability of the target, the first-order score, each raw residual-weighted star and chain in the estimator under study, all derivative products in the bias identity, and the Taylor remainder along that segment. For the counterfactual estimator~\eqref{eq:est-m-causal}, assume in addition uniform overlap ($e_0(Z)$ and $\widehat{e}(Z)$ bounded away from zero). For $s=m+1$ put $R_s(\delta_g)=(-1)^s\E[\int_0^1(1-t)^{s-1}\phi^{(s)}(X,\gh-t\delta_g)\delta_g^s\,dt]/(s-1)!$ (use $Z$ in the treated case), which satisfies $R_{m+1}(\delta_g) = O(\norm{\delta_g}_{m+1}^{m+1})$ when $\phi^{(m+1)}$ is bounded.

\noindent (1)~\textbf{Exact conditional bias.} Conditional on $\calT$, assume that $Y_j$ and $\gh(X_j)$ are integrable in the direct case, or that $D_jY_j$ and $D_j\gh(Z_j)$ are integrable in the counterfactual case. The projected regression error is defined by its ordinary integral. Thus for almost every center, $\Kh(x,\cdot)\delta_g(\cdot)$ is integrable under $P_X$ in the direct case, or $\Kh_1(z,\cdot)\delta_g(\cdot)$ is integrable under $d\nu_1=e_0\,dP_Z$ in the counterfactual case. This follows from Cauchy--Schwarz when the regression error and the fitted basis functions belong to $L^2$ of the corresponding measure. The first moments of the complete stars and chains then suffice to average the observed residuals.
For the direct degree-$m$ estimator $\thh^{(m)}$ in~\eqref{eq:est-m-riesz},
 \begin{align}\label{eq:bias-m-riesz}
  \E[\thh^{(m)} \mid \calT] - \theta_0
  &= -\frac{1}{2}\E\big[\phi^{(2)}((I-\Pih)\delta_g)^2\big] \nonumber\\
  &\quad - \sum_{r=3}^{m} \frac{(-1)^r}{r!}\,\E\Big[\phi^{(r)}\delta_g\big(\delta_g^{r-1} - (\Pih\delta_g)^{r-1}\big)\Big]
    - R_{m+1}(\delta_g).
 \end{align}
 For the counterfactual degree-$m$ estimator $\thh_{\rm c}^{(m)}$ in~\eqref{eq:est-m-causal},
 \begin{align}\label{eq:bias-m-causal}
  \E[\thh_{\rm c}^{(m)} \mid \calT] - \theta_0
  &= -\E\big[\widetilde{\delta}_\alpha\phi^{(1)}(I-\Pih_1)^{m-1}\delta_g\big]
     - \frac{1}{2}\E\big[\phi^{(2)}((I-\Pih_1)\delta_g)^2\big] \nonumber\\
  &\quad + \E\big[\widetilde{\delta}_\alpha\phi^{(2)}(\Pih_1\delta_g)(I-\Pih_1)\delta_g\big] \nonumber\\
  &\quad - \sum_{r=3}^{m} \frac{(-1)^r}{r!}\,\E\Big[\phi^{(r)}\delta_g\big(\delta_g^{r-1} - (\Pih_1\delta_g)^{r-1}\big)\Big] \nonumber\\
  &\quad + \sum_{r=3}^{m-1} \frac{(-1)^r}{r!}\,\E\Big[\widetilde{\delta}_\alpha\phi^{(r)}(\Pih_1\delta_g)^{r-1}(I-\Pih_1)\delta_g\Big] \nonumber\\
  &\quad + \frac{(-1)^m}{m!}\,\E\Big[\widetilde{\delta}_\alpha\phi^{(m)}\delta_g(\Pih_1\delta_g)^{m-1}\Big]
     - R_{m+1}(\delta_g).
 \end{align}
 In particular, when $\Pih = \Pi$ (respectively $\Pih_1 = \Pi_1$) is an exact projection and the working space captures the regression error ($\delta_g \in \calH_k$), the direct bias equals $-R_{m+1}(\delta_g)$. In the counterfactual case it equals
\[
 \frac{(-1)^m}{m!}\E[\widetilde\delta_\alpha\phi^{(m)}\delta_g^m]-R_{m+1}(\delta_g).
\]
Thus bounded derivatives of orders $m,m+1$ give direct bias $O(\|\delta_g\|_{m+1}^{m+1})$ and counterfactual bias $O(\|\widetilde\delta_\alpha\|_{m+1}\|\delta_g\|_{m+1}^{m}+\|\delta_g\|_{m+1}^{m+1})$. The latter expansion is joint about the true regression and propensity. At fixed propensity error the first term can have regression degree $m$.

\noindent (2)~\textbf{Fast $O(nm^2)$ computation via Newton identities.} For a rank-one kernel $\Kh(x, x') = f(x)f(x')/\widehat{\nu}_f$, set $u_j := f(X_j)\widehat{\varepsilon}_j/\widehat{\nu}_f$ and $P_s^{(-i)} := \sum_{j=1}^n u_j^s - u_i^s$ ($s = 1, \dots, m$). The distinct-index sums $E_r^{(-i)} := \sum_{j_1,\dots,j_r\text{ dist.}\ne i} u_{j_1}\cdots u_{j_r}$ satisfy Newton's recurrence $E_0^{(-i)} = 1$ and
 \begin{equation}\label{eq:newton}
  E_r^{(-i)} = \sum_{s=1}^{r} (-1)^{s-1}\frac{(r-1)!}{(r-s)!}\,P_s^{(-i)}\,E_{r-s}^{(-i)} \qquad (r = 1, \dots, m),
 \end{equation}
 Only $0\le r\le m-1$ need to be normalized for the degree-$m$ estimator, including when $n=m$. The recurrence computes $\thh^{(m)}$ (and analogously $\thh_{\rm c}^{(m)}$ with $u_j := f_1(Z_j)D_j\widehat{\varepsilon}_j/\widehat{\nu}_{f_1}$, since its rank-one $(m - 1)$-step chain $\widehat{B}_{\rm mix}^{(m-1)}$ also evaluates in $O(nm)$ operations) exactly in $O(nm^2)$ operations.

\noindent (3)~\textbf{Variance at each order.} Fix $m$ and assume square integrability of the full symmetric kernel. Let $h_j$ ($2 \le j \le m$) denote the canonical order-$j$ Hoeffding projection of the symmetrized degree-$m$ U-statistic kernel of $\thh^{(m)}$ (or $\thh_{\rm c}^{(m)}$). For the direct estimator with an exact rank-$k$ projection, bounded derivatives through order $m$, and uniformly bounded conditional residual second moments ($\sup_x\E[\widehat{\varepsilon}^2 \mid X = x, \calT] \lesssim 1$), $\E[\Kh(X,X)^{m-1}\mid\calT]\lesssim k^{m-1}$ implies $\Var(\Un^{(m)}h_m\mid\calT)=O(k^{m-1}/n^m)$. If $\sup_x\Kh(x,x)\lesssim k$ and $\|\Pih\delta_g\|_\infty\lesssim1$, then $\E[h_j^2\mid\calT]\lesssim_m k^{j-1}$ for every $2\le j\le m$, so $k=o(n)$ suffices for all degenerate components to have variance $o(n^{-1})$. For the counterfactual estimator take an exact projection for $d\nu_1=e_0\,dP_Z$, and assume uniform overlap, bounded derivatives, uniformly bounded treated conditional residual second moments, $\sup_z\Kh_1(z,z)\lesssim k$, and $\|\Pih_1\delta_g\|_\infty\lesssim1$. Then $\E[h_j^2\mid\calT]\lesssim_m k^{j-1}$ for every $2\le j\le m$ and $k=o(n)$ again suffices. For any general square-integrable degree-$m$ kernel, the corresponding sufficient conditions are $\E[h_j^2\mid\calT]=o_p(n^{j-1})$ for $2\le j\le m$.
\end{theorem}

\begin{corollary}[Exact finite-sample bias of direct order-2 and order-3 DDML]\label{prop:bias-direct}
Under the conditions of Theorem~\ref{prop:mth-order} with $m = 3$, for every $n \ge 3$ the direct order-2 and order-3 estimators~\eqref{eq:est2}--\eqref{eq:est3} satisfy
\begin{align}
 \E[\thh^{(2)} \mid \calT] - \theta_0
 &= -\frac{1}{2}\E\big[\phi^{(2)}\delta_g(I-\Pih)\delta_g\big]
    + \frac{1}{6}\E\big[\phi^{(3)}\delta_g^3\big]
    - \frac{1}{24}\E\big[\phi^{(4)}(X,\widetilde{g})\delta_g^4\big], \label{eq:bias2-direct}\\
 \E[\thh^{(3)} \mid \calT] - \theta_0
 &= -\frac{1}{2}\E\big[\phi^{(2)}((I-\Pih)\delta_g)^2\big]
    + \frac{1}{6}\E\big[\phi^{(3)}\delta_g\big(\delta_g^2 - (\Pih\delta_g)^2\big)\big] \nonumber\\
 &\quad - \frac{1}{24}\E\big[\phi^{(4)}(X,\widetilde{g})\delta_g^4\big]. \label{eq:bias3-direct}
\end{align}
In particular, if $\phi^{(2)}$ is bounded and $\Pih = \Pi \Pih \Pi$ with Gram operator error $\omega_{\calH} = \norm{\Pi - \Pih}_{\op}$, then the quadratic remainder in~\eqref{eq:bias3-direct} is bounded by $\tfrac{1}{2}\norm{\phi^{(2)}}_\infty(\norm{\delta_g^\perp}_2 + \omega_{\calH}\norm{\Pi\delta_g}_2)^2$, and when $\Pih = \Pi$, $\delta_g \in \calH_k$, and $\phi^{(4)}$ is bounded, both quadratic and cubic terms vanish identically, leaving bias $O(\norm{\delta_g}_4^4)$.
\end{corollary}

\begin{corollary}[Exact finite-sample bias of counterfactual order-3 DDML]\label{prop:bias-causal}
Under the counterfactual conditions of Theorem~\ref{prop:mth-order} with $m = 3$, for every $n \ge 3$ the counterfactual order-3 estimator~\eqref{eq:c-est3} satisfies
\begin{align}
 \E[\thh_{\rm c}^{(3)} \mid \calT] - \theta_0
 &= -\E\big[\widetilde{\delta}_\alpha\phi^{(1)}(I-\Pih_1)^2\delta_g\big]
    - \frac{1}{2}\E\big[\phi^{(2)}((I-\Pih_1)\delta_g)^2\big] \nonumber\\
 &\qquad + \E\big[\widetilde{\delta}_\alpha\phi^{(2)}(\Pih_1\delta_g)(I-\Pih_1)\delta_g\big]
    + \frac{1}{6}\E\big[\phi^{(3)}\delta_g(\delta_g^2 - (\Pih_1\delta_g)^2)\big] \nonumber\\
 &\qquad - \frac{1}{6}\E\big[\widetilde{\delta}_\alpha\phi^{(3)}\delta_g(\Pih_1\delta_g)^2\big]
    - \frac{1}{24}\E\big[\phi^{(4)}(Z,\widetilde{g})\delta_g^4\big]. \label{eq:bias3-causal}
\end{align}
If in addition $\phi^{(1)}, \dots, \phi^{(4)}$ are bounded, $\delta_g \in \calH_k$ with treated-arm Gram operator error $\omega_{\calH,1} := \norm{\Pi_1 - \Pih_1}_{L^2(\nu_1)\to L^2(\nu_1)}$, and $\norm{\Pih_1\delta_g}_4 \lesssim \norm{\delta_g}_4$, then all terms of joint degree at most three in the regression and propensity errors vanish when $\omega_{\calH,1} = 0$, and more generally the remaining bias is of order
\[
 O\big(\omega_{\calH,1}^2\norm{\widetilde{\delta}_\alpha}_2\norm{\delta_g}_2
 + \omega_{\calH,1}^2\norm{\delta_g}_2^2
 + \omega_{\calH,1}\norm{\widetilde{\delta}_\alpha}_4\norm{\delta_g}_4^2
 + \omega_{\calH,1}\norm{\delta_g}_4^2\norm{\delta_g}_2
 + \norm{\widetilde{\delta}_\alpha}_4\norm{\delta_g}_4^3
 + \norm{\delta_g}_4^4\big).
\]
\end{corollary}

\begin{remark}[Induced working parametric model and higher-order orthogonality]\label{rem:working-parametric}
The working space $\calH_k = \operatorname{span}\{b_1, \dots, b_k\}$ induces a natural $k$-dimensional working parametric model conditional on the training sample $\calT$. Decompose the true regression function relative to the pilot $\gh$ as
\begin{equation}\label{eq:working-parametric}
 g_0(x) = g_{\beta_0}(x) - \delta_g^\perp(x), \qquad
 g_\beta(x) := \gh(x) + b(x)'\beta,
\end{equation}
where $\beta_0 := \Sigma_{\calH}^{-1}\E[b(X)(Y - \gh(X)) \mid \calT] \in \R^k$ is the $L^2(P_X)$-projection coefficient of $g_0 - \gh = -\delta_g$ onto $\calH_k$ (so $b'\beta_0 = -\Pi\delta_g$) and $\delta_g^\perp := (I - \Pi)\delta_g \perp \calH_k$ is the orthogonal approximation error. Setting $\delta_g^\perp = 0$ defines the finite-dimensional working parametric model $\{g_\beta : \beta \in \R^k\}$ with nuisance parameter $\beta \in \R^k$ identified by the moment condition $\E[b(X)(Y - g_\beta(X)) \mid \calT] = 0$ and target functional $\theta(\beta) := \E[\phi(W, g_\beta) \mid \calT]$.

In parametric moment-condition models (Bonhomme et al.~\cite{bonhomme2026}), higher-order Neyman orthogonality exploits the finite-dimensional parametric nuisance structure, which permits analytic moment expansions with respect to a low-dimensional nuisance vector. Inside our induced working parametric model (that is, when $\delta_g^\perp = 0$ and $\Pih = \Pi$), the direct bias identity~\eqref{eq:bias-m-riesz} of Theorem~\ref{prop:mth-order} gives, under a bounded $(m+1)$st derivative along the segment,
\[
 \E[\thh^{(m)}(g_\beta) \mid \calT] - \theta(\beta_0)
 = -R_{m+1}\big(b'(\beta - \beta_0)\big)
 = O\big(\norm{b'(\beta - \beta_0)}_{m+1}^{m+1}\big).
\]
For the counterfactual estimator the drift vanishes through total order $m$ in $(\beta-\beta_0,\widetilde\delta_\alpha)$ at $(\beta_0,0)$ under exact treated-arm reproduction. With a fixed propensity fit, the degree-$m$ regression term in~\eqref{eq:bias-m-causal} can remain. For the direct estimator, the first $m$ directional derivatives in $\beta$ vanish at $\beta_0$ provided its expected score is $C^m$ along the working model. The analogous derivative conclusions for the joint counterfactual paths require the same differentiability along those paths. For a general outcome-dependent target, Proposition~\ref{prop:univ-mth} gives a direct bound for the universal estimator's drift through order $m-1$.
\end{remark}

\subsection{Bias and variance rates for low-dimensional learned kernels}\label{sec:theory-rank1}

\begin{theorem}[Bias and variance rates for low-dimensional learned kernels]\label{prop:rank1-rates}
Consider a direct pointwise target and a fixed-rank kernel with uniformly bounded population-orthonormal features and bounded operator norm. Assume uniformly bounded conditional fourth residual moments and bounded derivatives of $\phi$ through order four on a convex domain containing the pilot, truth, population update and leave-one-out updates almost surely. For~\eqref{eq:rank1-bias3} and~\eqref{eq:rank1-jloo} assume $\|(I-\Pi_{\calH})\delta_g\|_3\lesssim\rho_{\calH}\|\delta_g\|_3$, with $\rho_{\calH}:=0$ when $\delta_g=0$. For inference assume finite positive variance of the oracle score defined in Section~\ref{sec:inference}.

\noindent (1)~\textbf{DDML-U3.} The conditional bias of $\thh^{(3)}$ satisfies
 \begin{equation}\label{eq:rank1-bias3}
  \big|\E[\thh^{(3)} \mid \calT] - \theta_0\big|
  \lesssim (\rho_{\calH}^2 + \omega_{\calH}^2)\norm{\delta_g}_2^2
           + (\rho_{\calH} + \omega_{\calH})\norm{\delta_g}_3^3
           + \norm{\delta_g}_4^4,
 \end{equation}
 with $O(n^{-2})$ pairwise and $O(n^{-3})$ triple degenerate variance, computed in $O(n)$ time.

\noindent (2)~\textbf{Low-rank DDML-JLOO hybrid.} For the Jensen-debiased leave-one-out estimator $\thh_{\rm JLOO}$ developed in Section~\ref{sec:jloo}, the conditional bias satisfies
 \begin{equation}\label{eq:rank1-jloo}
  \big|\E[\thh_{\rm JLOO} \mid \calT] - \theta_0\big|
  \lesssim (\rho_{\calH}^2 + \omega_{\calH}^2)\norm{\delta_g}_2^2
           + (\rho_{\calH}^3 + \omega_{\calH}^3)\norm{\delta_g}_3^3
           + n^{-2},
 \end{equation}
 computed in $O(n)$ time.

\noindent (3)~\textbf{Oracle inference.} Suppose $\omega_{\calH}=O_p(n^{-1/2})$, $\|\delta_g\|_4=o_p(n^{-1/8})$, and $\rho_{\calH}\|\delta_g\|_2=o_p(n^{-1/4})$. Both estimators have conditional bias $o_p(n^{-1/2})$ and both are asymptotically linear with the centered oracle score. In particular, under the stated fourth-moment rate, $\|\delta_g\|_2=O_p(n^{-1/6})$ and $\rho_{\calH}=o_p(n^{-1/12})$ suffice for the quadratic remainder.
\end{theorem}

For the direct estimators, one can equivalently verify the rate directly on the reproduction error $h := (I - \Pih)\delta_g$. Under the moment, smoothness, domain, kernel, and variance conditions of Theorem~\ref{prop:rank1-rates}, the condition $\|h\|_2 = o_p(n^{-1/4})$ suffices for the JLOO expansion in part~(3), and adding $\|\delta_g\|_4 = o_p(n^{-1/8})$ suffices for DDML-U3: boundedness of the fixed-rank kernel yields $\|\Pih\delta_g\|_\infty \lesssim \|\delta_g\|_2$, bounding the cubic remainder in~\eqref{eq:bias3-direct} by $C\|h\|_2\|\delta_g\|_4^2$, while the quadratic, fourth-order, and first-projection bounds follow directly (for JLOO, the population update is $g_0 + h$, giving score bias $O(\|h\|_2^2)$, fluctuation $O_p(\|h\|_2/\sqrt{n} + n^{-1})$, and mean remainder $O(n^{-1})$). Note that a fixed ridge penalty $\eta > 0$ can prevent $h$ from shrinking at this rate, since along any Gram eigenvector with eigenvalue $\lambda > 0$ population ridge regularization retains a fraction $\eta/(\lambda + \eta)$ of the error.

\subsection{Bias analysis of LOO, DDML-JLOO, and Causal DDML-JLOO}\label{sec:theory-jloo}

The exact $O(k/n)$ Jensen diagonal-variance bias of the naive leave-one-out estimator~\eqref{eq:est-loo} is formalized in Proposition~\ref{thm:jensen} of Appendix~\ref{app:proofs}. Theorems~\ref{prop:jloo} and~\ref{prop:cjloo} establish that DDML-JLOO and Causal DDML-JLOO cancel this leading Jensen bias down to $O(k^2/n^2)$.

\begin{theorem}[Exact finite-sample unbiasedness of $\widehat{v}_{-i}$ and bias of DDML-JLOO]\label{prop:jloo}
Suppose that $\phi(x, \cdot)$ is four times continuously differentiable with bounded derivatives through order 4 on a convex set containing $g_0$, $g_{\rm upd}$, and $\widetilde{g}_{-i}$ almost surely, and that $\Kh$ is a positive semidefinite kernel satisfying $\sup_x\Kh(x,x)\lesssim k$, $\sup_x\E[\Kh(x,X^{\prime})^2\mid\calT]\lesssim k$, $k\le Cn$ and bounded conditional fourth residual moments $\sup_x \E[\widehat{\varepsilon}^4 \mid X = x, \calT] \lesssim 1$. Then the variance estimator~\eqref{eq:vhat-loo} is exactly unbiased in finite samples, in the sense that $\E[\widehat{v}_{-i}(X_i) \mid \calT, X_i] = v_{-i}(X_i)$ identically for every $n \ge 3$. In addition, adding the curvature correction in~\eqref{eq:jloo} cancels the $O(k/n)$ Jensen bias down to $O(k^2/n^2)$. Namely, we obtain that
\begin{align}\label{eq:jloo-bias}
 \E[\thh_{\rm JLOO} \mid \calT] - \theta_0
 &= -\frac{1}{2}\E\big[\phi''(X, g_{\rm upd})((I-\Pih)\delta_g)^2\big] \nonumber\\
 &\quad + O\Big(\norm{(I-\Pih)\delta_g}_3^3 + \frac{k}{n}\norm{(I-\Pih)\delta_g}_2 + \frac{k^2}{n^2}\Big).
\end{align}
\end{theorem}

Remark~\ref{rem:jloo-four-axes} in Appendix~\ref{app:remarks} summarizes the four error axes comparing $\thh_{\rm JLOO}$ with $\thh^{(m)}$.

\begin{theorem}[Causal DDML-JLOO under working-space reproduction]\label{prop:cjloo}
Assume uniform overlap, the smoothness and moment conditions of Theorem~\ref{prop:jloo} on the treated arm, and $k\le Cn$. The treated-arm kernel is positive semidefinite with $\sup_z\Kh_1(z,z)\lesssim k$ and $\sup_z\E[D'\Kh_1(z,Z')^2\mid\calT]\lesssim k$. The correction in~\eqref{eq:cjloo} then cancels both leading Jensen terms, giving
\begin{align}\label{eq:cjloo-bias}
 \E[\thh_{\rm cJLOO} \mid \calT] - \theta_0
 &= -\E\big[\widetilde{\delta}_\alpha\phi'(Z, g_{\rm upd})(I-\Pih_1)\delta_g\big]
    - \frac{1}{2}\E\big[\phi''(Z, g_{\rm upd})((I-\Pih_1)\delta_g)^2\big] \nonumber\\
 &\qquad + O\Big(\norm{(I-\Pih_1)\delta_g}_3^3 + \frac{k}{n}\norm{(I-\Pih_1)\delta_g}_2 + \frac{k^2}{n^2}\Big).
\end{align}
In particular, if $\Pih_1 = \Pi_1$ is exact and the working space captures the regression error ($\delta_g \in \calH_k$), then the population update equals the true regression. The remaining stochastic bias is $O(k^2/n^2)$, including for a misspecified propensity satisfying overlap.
\end{theorem}

\subsection{Hoeffding variance, fast jackknife SE, and cross-fitting}\label{sec:theory-inference}

For any degree-$m$ estimator $\thh^{(m)}$ (direct or counterfactual), write $b_m := \E[\thh^{(m)} \mid \calT] - \theta_0$ for its conditional bias, $\phi_{\rm eff}$ for its centered first-order Hoeffding projection (scaled by $m$), $\sigma_{1,n}^2 := \E[\phi_{\rm eff}^2 \mid \calT]$ for its leading variance, and $\sigma_{j,n}^2 := \E[h_j^2 \mid \calT]$ ($2 \le j \le m$) for the conditional second moments of its higher-order canonical Hoeffding projections. The exact finite-sample degree-3 Hoeffding variance decomposition is recorded in Proposition~\ref{prop:hoeffding3} of Appendix~\ref{app:proofs} (and its $m = 3$ growing-rank scaling is subsumed by Theorem~\ref{prop:mth-order} Part~(3) above). We collect here the main degree-$m$ oracle-inference, jackknife, and cross-fitting guarantees.

\begin{theorem}[Root-$n$ oracle inference for degree-$m$ DDML]\label{prop:oracle3}
Fix an integer $m \ge 3$ and let $\thh^{(m)}$ denote either the direct estimator~\eqref{eq:est-m-riesz} or the counterfactual estimator~\eqref{eq:est-m-causal}. Suppose that the oracle efficient score has finite positive variance ($0 < \E[\phi_0^2] < \infty$), that the effective influence function approaches the oracle score in mean square ($\norm{\phi_{\rm eff} - \phi_0}_{L^2(P)} = o_p(1)$), that the degenerate Hoeffding projections vanish on the root-$n$ scale ($\sigma_{j,n}^2 = o_p(n^{j-1})$ for every $2 \le j \le m$), and that the conditional bias is asymptotically negligible ($b_m = o_p(n^{-1/2})$). Then $\thh^{(m)}$ has the pointwise asymptotically linear expansion with the efficient influence-function variance. Namely, we have that
\[
 \sqrt{n}\big(\thh^{(m)} - \theta_0\big)
 = \frac{1}{\sqrt{n}}\sum_{i=1}^n \phi_0(W_i) + o_p(1)
 \;\ad\; N\big(0, \E[\phi_0^2]\big).
\]
Efficiency as a regular estimator also requires this expansion under the relevant local submodels.
\end{theorem}

\begin{theorem}[Jackknife $(1, \dots, m)$ Hoeffding inflation and fast exact delete-one algorithms]\label{prop:jackknife3}
Fix an integer $m \ge 3$ and $n \ge m + 1$, and let $\thh^{(m)}$ denote either the direct estimator~\eqref{eq:est-m-riesz} or the counterfactual estimator~\eqref{eq:est-m-causal}.
Assume that its complete kernel is conditionally square-integrable. Hold the training fit, kernel and any weights fixed during each deletion.

\noindent (1)~\textbf{General-$m$ Efron--Stein inflation.} The delete-one jackknife variance estimator $\widehat{V}_{\rm jack}^{(m)} := \frac{n-1}{n}\sum_{s=1}^n (\thh_{-s}^{(m)} - \overline{\thh}_{\rm jack}^{(m)})^2$ (generalizing~\eqref{eq:vjack}) reproduces, in conditional expectation, the leading first-order variance $\sigma_{1,n}^2/n$ exactly while multiplying each order-$j$ degenerate variance component ($2 \le j \le m$) by $j(1 + O(n^{-1}))$:
\begin{equation}\label{eq:jack-exp}
 \E[\widehat{V}_{\rm jack}^{(m)} \mid \calT]
 = \frac{\sigma_{1,n}^2}{n}
   + \sum_{j=2}^{m} j\,\frac{n - 1}{n - j}\,\binom{m}{j}^2\binom{n}{j}^{-1}\sigma_{j,n}^2.
\end{equation}
In particular, at $m = 3$ the expected jackknife variance multiplies the second- and third-order degenerate components by factors of $2$ and $3$ up to $O(n^{-1})$. Moreover, under the oracle conditions of Theorem~\ref{prop:oracle3} and $\E[\phi_{\rm eff}^4 \mid \calT] = O_p(1)$, the jackknife variance is consistent: $n\widehat{V}_{\rm jack}^{(m)} \to_p \E[\phi_0^2]$.

\noindent (2)~\textbf{Fast exact delete-one computation.} At $m = 3$, for any rank-$k$ kernel $\Kh(x, x') = b(x)'W_{\calH}b(x')$, all $n$ leave-one-out estimates $\thh_{-s}^{(3)}$ ($s = 1, \dots, n$) can be computed exactly in $O(nk^2)$ total operations by subtracting the $i = s$, $j = s$, and $\ell = s$ contributions from the global sums of~\eqref{eq:est3} via matrix-vector products with the precomputed aggregates $S_1$, $S_2$ (Remark~\ref{rem:fast-u3}, Appendix~\ref{app:remarks}), and $\sum_i w_i b(X_i)b(X_i)'$, where $w_i := -\tfrac{1}{2}\phi_i^{(2)} + \tfrac{1}{6}\phi_i^{(3)}\widehat{\varepsilon}_i$ in the direct case. The treated estimator also uses the two endpoint sums of the chain in Remark~\ref{rem:fast-u3}. At any fixed order $m \ge 3$ for a rank-one kernel $\Kh(x, x') = f(x)f(x')/\widehat{\nu}_f$, the deletion identity
\begin{equation}\label{eq:newton-jack}
 E_r^{(-i,-s)}
 = \sum_{q=0}^{r} (-1)^q\frac{r!}{(r - q)!}\,u_s^q\,E_{r-q}^{(-i)}
 \qquad (i \ne s,\; 1 \le r \le m)
\end{equation}
decouples $i$ and $s$, computing all $n$ leave-one-out estimates $\thh_{-s}^{(m)}$ exactly in $O(nm^2)$ total operations.
\end{theorem}

\begin{corollary}[$K$-fold cross-fitted degree-$m$ DDML]\label{cor:cf3}
Fix an integer $m \ge 3$ and partition $N$ i.i.d.\ observations independently of their values into a fixed number $K$ of folds $I_1, \dots, I_K$ of sizes $n_\ell := |I_\ell| \asymp N$, fitting $(\gh_{-\ell}, \Kh_{-\ell})$ outside fold $I_\ell$. For each observation $i \in I_\ell$, let $\widehat{s}_i := \widehat{s}_{-\ell}(W_i) := \phi(X_i, \gh_{-\ell}(X_i)) + \phi'(X_i, \gh_{-\ell}(X_i))\{Y_i - \gh_{-\ell}(X_i)\}$ denote the out-of-fold DML score (or $\phi(Z_i, \gh_{-\ell}(Z_i)) + \ah_{-\ell}(W_i)\phi'(Z_i, \gh_{-\ell}(Z_i))\{Y_i - \gh_{-\ell}(Z_i)\}$ in the counterfactual case) with pooled mean $\overline{s} := N^{-1}\sum_{i=1}^N \widehat{s}_i$. If the oracle conditions of Theorem~\ref{prop:oracle3} and fold-wise $L^2$ score consistency $\norm{\widehat{s}_{-\ell} - \psi_0}_{L^2(P)} = o_p(1)$ hold on every fold, then the cross-fitted average $\thh_{\rm CF}^{(m)} := \sum_{\ell=1}^K (n_\ell/N)\thh_\ell^{(m)}$ has the full-sample oracle influence-function variance. Namely, we have that $\sqrt{N}(\thh_{\rm CF}^{(m)} - \theta_0) \ad N(0, \E[\phi_0^2])$, the pooled out-of-fold DML score variance $\widehat{\sigma}^2 := (N-1)^{-1}\sum_{i=1}^N (\widehat{s}_i - \overline{s})^2$ is consistent for $\E[\phi_0^2]$, and under $\E[\phi_{{\rm eff},\ell}^4 \mid \calT_{-\ell}] = O_p(1)$ on each fold the pooled cross-fitted jackknife variance $\widehat{V}_{\rm jack, CF}^{(m)} := \sum_{\ell=1}^K (n_\ell/N)^2 \widehat{V}_{{\rm jack},\ell}^{(m)}$ likewise satisfies $N\widehat{V}_{\rm jack, CF}^{(m)} \to_p \E[\phi_0^2]$ and yields asymptotically valid confidence intervals.
\end{corollary}

\subsection{Bias-aware confidence intervals}\label{sec:theory-mth}

\begin{proposition}[Bias-aware confidence intervals for nonlinear DDML]\label{prop:bias-aware}
Fix $0<\gamma<1$ and assume the standard error is positive with probability tending to one. For a single evaluation split let $b_n=\E[\thh\mid\calT]-\theta_0$, where $\thh$ is one of the direct or counterfactual estimators developed in Section~\ref{sec:estimators}. For fixed-fold cross-fitting use $b_n=\sum_\ell(n_\ell/N)(\E[\thh_\ell\mid\calT_\ell]-\theta_0)$ and the same weighted averages of the fold-specific bias bounds. Assume the centered statistic $(\thh-\theta_0-b_n)/\widehat{\mathrm{SE}}\ad N(0,1)$ with a relatively consistent standard error, and that the remainders beyond the budgeted terms are $o_p(\widehat{\mathrm{SE}})$.

\noindent (1)~\textbf{One-sided intervals for convex or concave direct targets.} Under the outcome-error budget~\eqref{eq:q-budget-direct} with nominal level $1 - \gamma$ and $z := z_{1-\gamma/2}$, the one-sided widened intervals $\mathcal{I}_n^{\rm conv}(q_Y)$ ($\phi'' \ge 0$) and $\mathcal{I}_n^{\rm conc}(q_Y)$ ($\phi'' \le 0$) defined in~\eqref{eq:ci-onesided} satisfy $\liminf_n\Pr(\theta_0\in\mathcal I_n(q_Y))\ge1-\gamma$. A split-sample refinement applies if, given $\calT$, the centered estimator divided by a training-measurable scale $s_n>0$ has a standard normal approximation in Kolmogorov distance in probability, $\widehat{\mathrm{SE}}/s_n\to_p1$, and $B/s_n=O_p(1)$ for $B=B_{q_Y}^{\rm quad}$. Center the interval at $\thh+B/2$ for a convex target or $\thh-B/2$ for a concave one. Use half-width $\widehat{\mathrm{SE}}\,\operatorname{cv}_\gamma(B/(2\widehat{\mathrm{SE}}))$, where $\operatorname{cv}_\gamma(t)$ is the $(1-\gamma)$-quantile of $|N(t,1)|$. This interval has the same coverage guarantee and is strictly shorter when $B>0$.

\noindent (2)~\textbf{Hybrid intervals for counterfactual targets.} Under the sensitivity budgets~\eqref{eq:q-budget-direct}--\eqref{eq:hybrid-budget} for convex or concave $\phi$, the hybrid interval $\mathcal{I}_n^{\rm cf}(q_Y, q_\alpha)$ defined in~\eqref{eq:ci-cf} satisfies $\liminf_{n\to\infty}\Pr(\theta_0 \in \mathcal{I}_n^{\rm cf}(q_Y, q_\alpha)) \ge 1 - \gamma$ (taking $B_{\rm low} = B_{\rm up} = B_{q_Y, q_\alpha}^{\rm mix} + B_{q_Y}^{\rm quad}$ when $\phi''$ changes sign).
\end{proposition}

Remark~\ref{rem:stoye-scale} in Appendix~\ref{app:remarks} clarifies observed versus population sensitivity scales and explains why Proposition~\ref{prop:bias-aware} avoids the local-to-zero pre-estimation failure of Imbens and Manski~\cite{imbensmanski2004} and Stoye~\cite{stoye2009}.

\subsection{Fixed-dimension deeply debiased GMM and GEE}\label{sec:theory-gmm}

\begin{proposition}[Fixed-dimension deeply debiased GMM and GEE]\label{prop:gmm-ext}
Fix $m,r,d,q$, with $r\ge d$ and $q\ge 1$ parallel regression nuisances $g_0 = (g_{0,1}, \dots, g_{0,q})'$ on the stacked working space $\calH_K$ ($K = \sum_{a=1}^q k_a$). Suppose $\theta_0$ is an interior, uniquely identified root, $G_0=\partial_\theta M(\theta_0)$ has full column rank, and $\widehat\Omega\to_p\Omega\succ0$. On a fixed neighborhood $U$ assume the sample Jacobian converges uniformly in probability to the continuous population Jacobian and the sample Hessian is uniformly $O_p(1)$. At $\theta_0$ let $b_m=\E[\widehat M^{(m)}(\theta_0)\mid\calT]=o_p(1)$. Assume the centered first-projection score vector (including the factor $m$) converges in conditional $L^2(P)$ in probability to a fixed centered square-integrable vector $\psi_*$, with $\Sigma_M=\E[\psi_*\psi_*']$. For each coordinate assume the bias conditions of Theorem~\ref{prop:mth-order} (when $q = 1$), its vector-derivative analogue~\eqref{eq:gmm-vec-u3} (for direct pointwise moments with fully observed outcomes and $m=3$), or Proposition~\ref{prop:univ-mth} (for general coordinates, with arm weights where required), together with $\E[h_j^2\mid\calT]=o_p(n^{j-1})$ for every $2\le j\le m$. For Parts (1) and (2) suppose $\|\widetilde\theta-\theta_0\|=o_p(n^{-1/4})$. Take $\widehat G=J_n:=\partial_\theta\widehat M^{(m)}(\widetilde\theta)$ or a consistent alternative with $r_{G,n}:=\|(\widehat G-J_n)(\widetilde\theta-\theta_0)\|=o_p(n^{-1/2})$.

\noindent (1)~\textbf{Asymptotic linear expansion and higher-order orthogonality.} The one-step estimator~\eqref{eq:gmm-onestep} (and any consistent minimizer of the GMM objective~\eqref{eq:gmm-obj}) admits the linear representation
 \begin{align}\label{eq:gmm-expansion}
  \thh_{\rm 1\text{-}step}^{(m)} - \theta_0
  &= -\big(G_0'\Omega G_0\big)^{-1}G_0'\Omega\,\widehat{M}^{(m)}(\theta_0) \nonumber\\
  &\quad + o_p\big(n^{-1/2} + \norm{b_m}\big) + O_p\big(\norm{\widetilde{\theta} - \theta_0}^2 + r_{G,n}\big).
 \end{align}
 In particular, inside the induced $K$-dimensional working parametric model (that is, when $\delta_g^\perp = 0$ and $\Pih = \Pi$), every direct coordinate $\widehat{M}_j^{(m)}(\theta_0)$ has zero drift through order $m$ in $\beta-\beta_0$ (and the counterfactual coordinate has zero drift through total order $m$ jointly in the regression and propensity errors at their true values as in Remark~\ref{rem:working-parametric}, while the universal vector coordinate $\widehat{M}_{j, {\rm univ}}^{(m)}(\theta_0)$ of Appendix~\ref{app:universal-mth} has zero drift through order $m-1$), and the leading nuisance drift of $\thh_{\rm 1\text{-}step}^{(m)}$ is the linear image $-(G_0'\Omega G_0)^{-1}G_0'\Omega\,b_m$ of the coordinate-wise bias vector $b_m := \E[\widehat{M}^{(m)}(\theta_0) \mid \calT]$.

\noindent (2)~\textbf{Joint jackknife covariance and overidentification test.} If the coordinate-wise bias vanishes faster than root-$n$ (that is, $b_m = o_p(n^{-1/2})$), then the one-step estimator is asymptotically normal:
 \[
  \sqrt{n}\big(\thh_{\rm 1\text{-}step}^{(m)} - \theta_0\big) \ad N(0, V_\theta),
  \qquad
  V_\theta := A_0\Sigma_M A_0',
 \]
where $A_0=(G_0'\Omega G_0)^{-1}G_0'\Omega$. For order 3 let $D_s(t)=(n-1)(\widehat M_{-s}^{(3)}(t)-n^{-1}\sum_a\widehat M_{-a}^{(3)}(t))$. Suppose $n^{-1}\sum_s\sup_{t\in U}\|\partial_tD_s(t)\|^2=O_p(1)$. The rescaled delete-one covariance $\widehat\Sigma_M=(n-1)^{-1}\sum_sD_s(\widetilde\theta)D_s(\widetilde\theta)'$ consistently estimates $\Sigma_M$. For coordinates of the form in Theorem~\ref{prop:jackknife3} (and their vector analogue~\eqref{eq:gmm-vec-u3}) it costs $O(nK^2)$ at fixed $q, r$. If $\Sigma_M\succ0$, $r>d$, and the final update uses $\widehat\Omega=\widehat\Sigma_M^{-1}$, then, writing $\thh_{\rm 1\text{-}step}^{(3)}$ for that update,
 \[
  J_n^{(3)}
  := n\,\widehat{M}^{(3)}\big(\thh_{\rm 1\text{-}step}^{(3)}\big)'\,\widehat{\Sigma}_M^{-1}\,\widehat{M}^{(3)}\big(\thh_{\rm 1\text{-}step}^{(3)}\big)
  \ad \chi^2_{r-d}.
 \]

\noindent (3)~\textbf{Fixed $L$-step iterated Newton--GMM.} Let $L \ge 1$ be a fixed number of iterations, and suppose the training-sample Riesz-representer map $\theta \mapsto \widehat{\alpha}_j(\cdot; \theta)$ is fixed on $\calT$ and smooth in $\theta$ on a neighborhood of $\theta_0$. Starting from $\widehat{\theta}^{(0)} := \widetilde{\theta}$ with $\norm{\widetilde{\theta} - \theta_0} = o_p(n^{-2^{-(L+1)}})$, consider the $L$-step Newton--GMM iterates $\widehat{\theta}^{(t)}$ ($t = 1, \dots, L$) defined in~\eqref{eq:gmm-Lstep} with $\widehat G_t=\partial_\theta\widehat M^{(m)}(\widehat\theta^{(t-1)})$ and $\widehat\Omega_t\to_p\Omega_t\succ0$. If $b_m=O_p(n^{-1/2})$, the final iterate has a root-$n$ rate and linear expansion with final weight $\Omega_L$. If $\sqrt n b_m\to_p b$ for a fixed vector $b$, its Gaussian limit has mean $-A_{0,L}b$ and covariance $A_{0,L}\Sigma_M A_{0,L}'$, with $A_{0,L}=(G_0'\Omega_LG_0)^{-1}G_0'\Omega_L$. At order 3, under the covariance conditions of Part (2) and optimal final weighting, the $J$-limit is noncentral $\chi^2_{r-d}$ with parameter $\|(I-P_G)\Sigma_M^{-1/2}b\|^2$, where $P_G$ projects onto the columns of $\Sigma_M^{-1/2}G_0$. Thus $b_m=o_p(n^{-1/2})$ gives centered normal inference and the central $J$-test. Two steps require $\|\widetilde\theta-\theta_0\|=o_p(n^{-1/8})$.
\end{proposition}

\section{Discussion and Future Directions}\label{sec:conclusion}

This section contrasts the proposed estimators with related higher-order debiasing frameworks, summarizes practical implementation choices, and notes two directions for further work.

\subsection{Comparison with existing higher-order debiasing frameworks}

Table~\ref{tab:lit-comparison} summarizes how our framework relates to five existing higher-order debiasing approaches discussed in Section~\ref{sec:intro}. Classical higher-order influence functions (Robins et al.~\cite{robins2008,robins2017}; Liu and Li~\cite{liu2023}) project onto prespecified growing sieves and use chain-shaped U-statistics to remove Gram-matrix errors on bilinear or quadratic targets, while Escanciano and Terschuur~\cite{escanciano2026} study second-order orthogonal U-statistic corrections and their variance cost along covariate directions. By contrast, we learn a low-dimensional kernel directly from first-stage residuals and introduce star-shaped U-statistics (and JLOO hybrids) to cancel successive Taylor terms under exact reproduction. Relative to methods tailored to linear functionals (Chernozhukov and Shi~\cite{ddml2026}), sequential Markov Bellman operators (Shi et al.~\cite{shi2021}), or parametric moment models with parametric nuisances (Bonhomme et al.~\cite{bonhomme2026}), projecting onto $\calH_k$ induces a $k$-dimensional working parametric model (Remark~\ref{rem:working-parametric}) with higher-order orthogonality under exact projection, $O(nk^2)$ jackknife variance estimation, and one-sided sensitivity bounds for the orthogonal remainder $\delta_g^\perp$.

\begin{table}[!htbp]
\centering\small
\caption{Comparison of six higher-order debiasing frameworks.}
\label{tab:lit-comparison}
\footnotesize\setlength{\tabcolsep}{4pt}\begin{tabularx}{\linewidth}{@{}>{\raggedright\arraybackslash}p{0.24\linewidth}>{\raggedright\arraybackslash}p{0.21\linewidth}>{\raggedright\arraybackslash}p{0.24\linewidth}>{\raggedright\arraybackslash}X@{}}
\toprule
Framework & Target parameter & Correction operator & Source of higher-order gain \\
\midrule
HOIFs: Robins, Li, Tchetgen, and van der Vaart (2008)~\cite{robins2008}; Robins, Li, Mukherjee, Tchetgen Tchetgen, and van der Vaart (2017)~\cite{robins2017}; Liu and Li (2023)~\cite{liu2023} & Bilinear, quadratic, and doubly robust functionals; nonparametric nuisances & Prespecified growing sieve projection with chain-shaped U-statistics & Drives projection bias to minimax rates via growing basis dimension $k$ and chain-shaped Gram-matrix error corrections. \\
Shi, Wan, Chernozhukov, and Song (2021)~\cite{shi2021} & Off-policy value in sequential Markov decision settings; nonparametric nuisances & Iterative Bellman-residual and conditional density-ratio operators & Eliminates products of nuisance errors across stages when a saturated finite-state/action (tabular) representation removes approximation error. \\
Bonhomme, Jochmans, Newey, and Weidner (2026)~\cite{bonhomme2026} & Parametric moment-condition models with parametric nuisances & Inverse-Jacobian augmentation and higher-order population moment expansions & Higher-order Neyman orthogonality exploits the finite-dimensional parametric nuisance structure via analytic moment expansions. \\
Escanciano and Terschuur (2026)~\cite{escanciano2026} & Semiparametric moment-condition models (e.g., PLM, ATE); nonparametric nuisances & Second-order orthogonal U-statistic corrections along covariate directions with variance-budgeted selection & Cancels quadratic nuisance-error products inside the selected span while characterizing and controlling the variance cost of second-order orthogonality. \\
Chernozhukov and Shi (2026)~\cite{ddml2026} & Linear functional $\E[m(W, g_0)] = \ip{\alpha_0}{g_0}$; nonparametric nuisances & Low-rank learned kernel $\Kh$ on first-stage residuals & Reduces bilinear mixed bias $-\ip{\delta_\alpha}{\delta_g}$. Exact projection halts at order~2 because $(I - \Pi)^m = I - \Pi$. \\
This paper: Chernozhukov and Shi (DDML-U, DDML-JLOO, DDML-GU) & Smooth nonlinear functional $\E[\phi(W, g_0)]$ and fixed-dimension GMM/GEE; nonparametric nuisance(s) $g_0$ & One- or low-dimensional learned kernel $\Kh$ (star + chain U-statistics or JLOO) & Under exact reproduction, U3 cancels joint terms through degree three; for $\delta_g \in \calH_k$, the direct U3 quadratic remainder is quadratic in Gram error, while cubic and universal terms can depend linearly on Gram error. \\
\bottomrule
\end{tabularx}
\end{table}

\subsection{Practical guidance and selecting the debiasing order}

The theoretical results and simulation evidence point to four concrete implementation choices (summarized alongside the order-1 to order-3 bias progression in Table~\ref{tab:order123} and the basis-feature roles in Table~\ref{tab:features}):
\begin{itemize}\setlength{\itemsep}{2pt}\setlength{\parskip}{0pt}\setlength{\topsep}{3pt}
\item \emph{Learned working space.} Start with the low-dimensional basis $\calH_3 = \operatorname{span}\{1, \gh, \widehat{f}\}$ fitted via nested inner out-of-fold residuals rather than halving the training sample. Exact projection then removes affine shrinkage while keeping $k/n_{\rm tr} \ll 0.05$ and preserving $O(n)$ computation.
\item \emph{DDML-U3 versus DDML-JLOO.} Match the estimator to the geometry of $\phi$: prefer DDML-U3 whenever $k$ is moderate or $\phi$ has boundary poles (or update the pilot to $\gh + \widehat{f}$ on the training fold before order-2 debiasing when the pilot is heavily biased near a boundary, as in Design~C.1). Use low-rank DDML-JLOO or Causal DDML-JLOO ($k \le 3$) for interior fits, adding ridge regularization to the Gram matrix if JLOO is used at larger $k$ (Table~\ref{tab:design2b}). Near a boundary, U3 evaluates derivatives at the pilot, whereas clipped JLOO can improve point accuracy (with formal inference requiring negligible clipping error or a separate analysis).
\item \emph{Order selection and inference.} For an exploratory order comparison, one can minimize $\widehat{\operatorname{MSE}}(m) := (\thh^{(m+1)} - \thh^{(m)})^2 + \widehat{V}_{\rm jack}^{(m)}$ over candidate orders $m$ (in Design~C.2 with 20 deletion groups, this selects $m = 3$ in $74.4\%$ of replications with RMSE $0.0980$ versus $0.0855$ for fixed U3; fixed-order inference does not cover post-selection inference on the evaluation sample). Use the $O(nk^2)$ delete-one jackknife standard error whenever $\norm{\delta_g}_2$ is non-negligible, and prefer fewer cross-fitting folds (such as $K = 2$) at moderate $k$ to limit degenerate U-statistic variance.
\item \emph{Sensitivity intervals.} When the unexplained error share $\rho_{\calH}$ remains substantial, report the one-sided bias-aware intervals~\eqref{eq:ci-onesided}--\eqref{eq:ci-cf} across plausible error budgets $q_Y$ (or $(q_Y, q_\alpha)$ for counterfactual targets).
\end{itemize}
Step-by-step implementation workflows, empirical illustrations, and calibrated computational experiments for these guidelines are developed in the companion paper by Chernozhukov and Shi~\cite{ddmlguide}.

\begin{table}[!htbp]
\centering\small
\caption{Order-1 to order-3 deep debiasing progression for direct nonlinear functionals.}
\label{tab:order123}
\footnotesize\setlength{\tabcolsep}{4pt}\begin{tabularx}{\linewidth}{@{}>{\raggedright\arraybackslash}p{0.15\linewidth}>{\raggedright\arraybackslash}p{0.34\linewidth}>{\raggedright\arraybackslash}X@{}}
\toprule
Estimator & What it corrects & Leading remaining bias \\
\midrule
DML ($\thh^{(1)}$) & First-order plug-in bias $-\E[\phi^{(1)}\delta_g]$ & $-\tfrac{1}{2}\E[\phi^{(2)}\delta_g^2] + \tfrac{1}{6}\E[\phi^{(3)}\delta_g^3]$ \\
DDML-U2 ($\thh^{(2)}$) & Quadratic bias inside $\calH_k$ via one spoke $j \ne i$ & $-\tfrac{1}{2}\E[\phi^{(2)}\delta_g(I-\Pih)\delta_g] + \tfrac{1}{6}\E[\phi^{(3)}\delta_g^3]$ (linear in $\omega_{\calH}$, misses cubic) \\
DDML-U3 ($\thh^{(3)}$) & Weighted quadratic cross-term, linear Gram error in the quadratic term, and cubic nonlinearity bias via two spokes $j \ne \ell$ & $-\tfrac{1}{2}\E[\phi^{(2)}((I-\Pih)\delta_g)^2] + \tfrac{1}{6}\E[\phi^{(3)}\delta_g(\delta_g^2 - (\Pih\delta_g)^2)] + O(\norm{\delta_g}_4^4)$ \\
\bottomrule
\end{tabularx}
\end{table}

\begin{table}[!htbp]
\centering\small
\caption{Roles of the four basis components in the learned working space $\calH_k$.}
\label{tab:features}
\footnotesize\setlength{\tabcolsep}{4pt}\begin{tabularx}{\linewidth}{@{}>{\raggedright\arraybackslash}p{0.20\linewidth}>{\raggedright\arraybackslash}p{0.28\linewidth}>{\raggedright\arraybackslash}X@{}}
\toprule
Basis feature & Calibration or debiasing role & Practical effect \\
\midrule
Constant $1$ & Mean calibration & Enforces $\E[(I - \Pi_{\calH})\delta_g] = 0$ under population projection. \\
Pilot fit $\gh(X)$ & Affine shrinkage calibration & Reproduces error components affine in the pilot under exact projection. \\
Residual learner $\widehat{f}(X)$ & Primary error direction & Captures the nonlinear residual signal $\E[Y - \gh(X) \mid X]$ in one scalar direction. \\
Alignment $\psi_{\rm align}(X)$ & Curvature or weight alignment & Aligns $\calH_k$ with $\phi''(X, \gh)$, $\ah(X)$, or a second residual learner $\widehat{f}_2$. \\
\bottomrule
\end{tabularx}
\end{table}

\subsection{Future directions}

Two extensions are particularly natural. First, the curvature-weighted residual regression~\eqref{eq:curv-weighted} suggests a form of target-aware residual boosting, in which successive residual directions are trained directly against the leading functional-estimation error (accounting for both $\phi''$ and $\widetilde{\delta}_\alpha$). In some high-dimensional settings, it should be possible to reduce $\rho_{\calH}$ more rapidly in this way than with a single $L^2$-trained direction. Second, it is natural to extend the framework to sequential decision problems in distributional reinforcement learning and reinforcement learning from human feedback, where standard targets such as conditional value-at-risk, risk-sensitive utilities, Bradley--Terry preference probabilities, and KL-regularized policy values are nonlinear functionals of conditional expectations. Combining low-dimensional learned kernels and JLOO hybrids with the sequential Bellman-operator structure of Shi et al.~\cite{shi2021} may prove useful for higher-order debiased inference in such settings.

\clearpage
\appendix
\begin{center}
{\large\scshape Deferred Proofs and Materials}
\end{center}
\medskip
\noindent\textbf{Guide to the Appendix.}
Appendix~\ref{app:notation} summarizes recurring notation, discusses diagonal kernel weights and finite-sample stability, and collects supplementary implementation and inference remarks (including the $O(nk^2)$ triple-sum identity, general JLOO trace correction, cross-fitting fold count, and sensitivity-scale details). Appendix~\ref{app:proofs} provides complete proofs for every result in Section~\ref{sec:theory} in order, together with the naive-LOO Jensen bias (Proposition~\ref{thm:jensen}), the degree-3 Hoeffding variance decomposition (Proposition~\ref{prop:hoeffding3}), and the universal $m$-th order expansion for $Y$-dependent functionals (Proposition~\ref{prop:univ-mth}). Appendix~\ref{app:extra-sim} reports three supplementary computational experiments (high-dimensional cross-fitting, order 1--5 bias-variance progression, and Shannon-entropy overshoot with 3-record cubic completion).
\medskip
\section{Notation, High-Level Comparisons, and Supplementary Remarks}\label{app:notation}

\subsection{Notation reference table}\label{app:notation-table}

Table~\ref{tab:notation} collects the principal symbols used across Sections~\ref{sec:intro}--\ref{sec:conclusion}.

\begin{table}[!htbp]
\centering\small
\caption{Summary of recurring notation, definitions, and first appearances.}
\label{tab:notation}
\footnotesize\setlength{\tabcolsep}{4.5pt}\begin{tabularx}{\linewidth}{@{}>{\raggedright\arraybackslash}p{0.20\linewidth}>{\raggedright\arraybackslash}X>{\raggedright\arraybackslash}p{0.14\linewidth}@{}}
\toprule
Symbol & Definition & First appears \\
\midrule
$\calT$, $W_1, \dots, W_n$ & Training sample sigma-field and independent evaluation sample & Section~\ref{sec:intro} \\
$g_0$, $\gh$, $\delta_g$, $\widehat{\varepsilon}_i$ & True regression $\E[Y \mid X]$, training fit, error $\gh - g_0$, residual $Y_i - \gh(X_i)$ & Section~\ref{sec:intro} \\
$\phi_i^{(r)}$, $D^r\phi$ & Pointwise derivative $\partial_g^r\phi(X_i, \gh(X_i))$ and $r$-th Gateaux derivative & Sections~\ref{sec:intro}, \ref{sec:mth-order} \\
$\Kh$, $\Pih$, $\Pi$, $\calH_k$ & Training kernel $b' W_{\calH} b$, operator $(\Pih f)(x) = \E[\Kh(x, X)f(X) \mid \calT]$, projection onto $\calH_k$ & Sections~\ref{sec:intro}, \ref{sec:mechanisms} \\
$\delta_g^\perp$, $\omega_{\calH}$, $\rho_{\calH}$ & Orthogonal error $(I - \Pi)\delta_g$, Gram error $\norm{\Pi - \Pih}_{\op}$, relative error $\norm{\delta_g^\perp}_2/\norm{\delta_g}_2$ & Sections~\ref{sec:mechanisms}, \ref{sec:rank1} \\
$\Un^{(r)}$, $\Pn$ & Ordered distinct-index U-average over $r$-tuples and empirical average & Section~\ref{sec:intro} \\
$\ah_i$, $A_i$, $\widetilde{\delta}_\alpha$ & Treated weight $D_i/\widehat{e}(Z_i)$, balance error $\ah_i - 1$, relative propensity error $e_0/\widehat{e} - 1$ & Section~\ref{sec:order3} \\
$\Kh_1$, $\Pih_1$, $\Pi_1$ & Treated-arm kernel, integral operator, and $D$-weighted projection onto $\calH_k$ & Section~\ref{sec:estimators} \\
$\widetilde{g}_{-i}$, $g_{\rm upd}$, $v_{-i}$, $\widehat{v}_{-i}$ & LOO update $\gh + \Delta_{-i}$, population mean $\gh - \Pih\delta_g$, true and unbiased estimated LOO variance & Section~\ref{sec:jloo} \\
$\phi_{\rm eff}$, $\sigma_{j,n}^2$, $\widehat{V}_{\rm jack}^{(3)}$ & Effective order-3 influence function, Hoeffding variances ($j = 1, 2, 3$), and $O(nk^2)$ jackknife variance & Section~\ref{sec:inference} \\
$s_Y^2$, $\bar{M}_2$, $s_\alpha^2$, $q_Y$, $q_\alpha$ & Calibration-sample ($\mathbb{P}_{\calT_G}$) residual, curvature, and debiased Riesz scales and sensitivity budgets & Section~\ref{sec:bias-aware} \\
$\psi$, $M(\theta)$, $\widehat{M}^{(m)}$, $G_0$, $\widehat{\Sigma}_M$ & Fixed-dimension moment vector, population moment, debiased moment, Jacobian, and rescaled jackknife covariance & Section~\ref{sec:gmm} \\
\bottomrule
\end{tabularx}
\end{table}

\subsection{Working-space leverage and finite-sample stability}\label{app:comparisons}

This subsection summarizes how the diagonal kernel weight $\Kh(x, x)$ governs variance, bias, and boundary stability across U-statistics and leave-one-out estimators.

\begin{remark}[Working-space leverage, rank control, and estimator choice]\label{rem:leverage-design}
Leverage controls the variability of a residual update at a given covariate value. For an exact projection with bounded conditional residual second moments,
\[
 v_{-i}(x)=\frac{\Var(\Kh(x,X')\widehat\varepsilon'\mid\calT)}{n-1}
 \lesssim \frac{\Kh(x,x)}{n-1}.
\]
Theorem~\ref{prop:mth-order} bounds the higher Hoeffding projections under its leverage, derivative and projected-error conditions. A learned basis of fixed rank has linear evaluation cost. Uniformly bounded population-normalized features control its leverage, and the inverse-Gram rate additionally requires the independent calibration, moments and conditioning of Section~\ref{sec:rank1}. In Design~2 large update fluctuations reach the probability caps. DDML-U3 evaluates derivatives at the training fit, while the leave-one-out score evaluates them at the updated prediction.
\end{remark}

\subsection{Supplementary implementation and inference remarks}\label{app:remarks}

\begin{remark}[Exact $O(nk^2)$ computation for finite-rank kernels]\label{rem:fast-u3}
Evaluating $\thh^{(3)}$ or $\thh_{\rm c}^{(3)}$ never requires $O(n^3)$ triple loops. For any rank-$k$ kernel $\Kh(x, x') = b(x)'W_{\calH}b(x')$, define the $k$-vectors $z_j := W_{\calH}b(X_j)\widehat{\varepsilon}_j$ and $S_1 := \sum_{j=1}^n z_j$, together with the $k \times k$ matrix $S_2 := \sum_{j=1}^n z_j z_j'$. Removing the diagonal $j = \ell$ from a squared sum gives, for every observation $i \in \{1, \dots, n\}$,
\begin{equation}\label{eq:fast-triple}
 \sum_{\substack{j \ne \ell \\ j,\ell \ne i}} \Kh(X_i, X_j)\Kh(X_i, X_\ell)\widehat{\varepsilon}_j\widehat{\varepsilon}_\ell
 = \big(b(X_i)'(S_1 - z_i)\big)^2
   - \Big(b(X_i)'S_2 b(X_i) - \big(b(X_i)'z_i\big)^2\Big).
\end{equation}
Forming $S_1$, $S_2$, and evaluating the factored sum~\eqref{eq:fast-triple} across all $i$ costs $O(nk^2)$ operations, which drops to linear $O(n)$ time for a single learned direction ($k = 1$). Numerical checks confirm machine-precision agreement ($1.58 \times 10^{-16}$ direct, $0.00$ causal) against brute-force $O(n^3)$ summation.

For the two-link treated chain write $K_{ij}=\Kh_1(Z_i,Z_j)$, $c_i=A_i\phi_i^{(1)}$, $t_i=D_i\widehat\varepsilon_i$, $b_i=b(Z_i)$, and $W=W_{\calH,1}$. Set $L_j=\sum_{i\ne j}c_i K_{ij}$, $R_j=\sum_{\ell\ne j}K_{j\ell}t_\ell$ and $H=\sum_i c_it_i b_i b_i'$. The distinct-index numerator is
\[
 \sum_j D_j\{L_jR_j-(Wb_j)'H(Wb_j)+c_jt_j K_{jj}^2\}.
\]
The last two terms remove the coincident endpoints $i=\ell\ne j$. Two endpoint vector sums give all $L_j,R_j$, and the quadratic forms cost $O(nk^2)$ in total.
\end{remark}

\begin{remark}[Population update and finite-sample bias]\label{rem:jloo-four-axes}
With exact reproduction, $g_{\rm upd}=g_0$ and the population JLOO score has no deterministic Taylor truncation error. The remaining stochastic bias is $O(k^2/n^2)$ under Theorems~\ref{prop:jloo} and~\ref{prop:cjloo}, hence negligible on the root-$n$ scale for $k=o(n^{3/4})$. Under imperfect regression bias recovery ($\delta_g \notin \calH_k$), its leading direct bias is $-\E[\phi''(X,g_{\rm upd})((I-\Pih)\delta_g)^2]/2$. The square contains both the orthogonal approximation error and the Gram error, as in Section~\ref{sec:mechanisms}; its curvature is evaluated at the population update.
\end{remark}

\begin{remark}[Unified JLOO trace formula for general {$\E[\phi(W, g_0)]$}]\label{rem:gen-jloo}
The same idea extends to any smooth functional $\phi(W, g)$ and finite-rank kernel $\Kh(x, x') = b(x)'W_{\calH}b(x')$. Write $\Delta_{-i}(\cdot) = b(\cdot)'\widehat{\gamma}_{-i}$, where the leave-one-out coefficient $\widehat{\gamma}_{-i} \in \R^k$, its exact unbiased covariance matrix $\widehat{V}_{-i} \in \R^{k \times k}$ (estimating $V_{-i} := \Cov(\widehat{\gamma}_{-i} \mid \calT)$), and the leave-one-out score $s_{{\rm LOO}, i}$ are given by
\begin{align*}
 \widehat{\gamma}_{-i} &:= \frac{1}{n - 1}\sum_{j \ne i} z_j,
 \qquad
 \widehat{V}_{-i} := \frac{1}{(n - 1)(n - 2)}\sum_{j \ne i}(z_j - \widehat{\gamma}_{-i})(z_j - \widehat{\gamma}_{-i})', \\
 s_{{\rm LOO}, i} &:= \phi(W_i, \widetilde{g}_{-i}) + \ah(X_i; \widetilde{g}_{-i})\big\{Y_i - \widetilde{g}_{-i}(X_i)\big\}.
\end{align*}
To expand the mean score, evaluate the derivatives in the working-space coordinates at the population update $u=\gh-\Pih\delta_g$ and write $\eta=u-g_0$. The Hessian contraction of the score contributes
\[
 \E\!\left[\operatorname{tr}\{V_{-i}(\tfrac12 H_\phi(u)-G_\alpha(u))\}\right]
 -\tfrac12\E\!\left[\eta(X)\operatorname{tr}\{V_{-i}D^2\ah(X;u)\}\right].
\]
Here $D^2\ah$ is the Hessian of the fitted representer in the basis directions. Assume twice continuous differentiability along the updates, integrability sufficient to take this expansion under the expectation, and $\|\operatorname{tr}(V_{-i}D^2\ah(\cdot;u))\|_2\lesssim k/n$. Cauchy--Schwarz bounds the second term by $C(k/n)\|\eta\|_2$. The first term suggests the feasible trace correction
\begin{align*}
 &\quad +\operatorname{tr}\!\left(\widehat{V}_{-i}\Big(G_{\alpha, i} - \frac{1}{2}H_{\phi, i}\Big)\right), \\
 (H_{\phi, i})_{ab} &:= D^2\phi(W_i, \widetilde{g}_{-i})[b_a, b_b], \qquad
 (G_{\alpha, i})_{ab} := \big(D_g\ah(X_i; \widetilde{g}_{-i})[b_a]\big)b_b(X_i).
\end{align*}

In the direct case $G_{\alpha, i} = H_{\phi, i}$, recovering the direct JLOO correction~\eqref{eq:jloo}, and in the counterfactual case $G_{\alpha, i} = \ah_i H_{\phi, i}$, recovering the Causal DDML-JLOO correction~\eqref{eq:cjloo}. A bias rate for this general construction further requires bounds on the Taylor remainders and on replacing the population derivatives and covariance by their leave-one-out versions. Theorems~\ref{prop:jloo} and~\ref{prop:cjloo} give these bounds for the scalar scores. For fully observed outcomes with a fixed-dimensional vector of parallel regressions $g_0 = (g_{0,1}, \dots, g_{0,q})'$ on the stacked working space $\calH_K$ ($K = \sum_{a=1}^q k_a$), stacking the residual-proxy vectors $z_j \in \R^K$ yields the exact same $K \times K$ covariance $\widehat{V}_{-i}$ and trace correction $\operatorname{tr}(\widehat{V}_{-i}(G_{\alpha, i} - \tfrac{1}{2}H_{\phi, i}))$, automatically accounting for cross-equation residual covariance. The universal U-statistic~\eqref{eq:est-m-univ} uses the fitted representer only at $\gh$.
\end{remark}

\begin{remark}[Cross-fitting fold count and estimated Gram matrices]\label{rem:folds-gram}
Two finite-sample details distinguish higher-order DDML from ordinary DML:
\begin{enumerate}\setlength{\itemsep}{1pt}\setlength{\parskip}{0pt}\setlength{\topsep}{2pt}\setlength{\leftmargini}{1.4em}
\item \emph{Within-fold precision.} If the squared pair and triple projections are $O(k)$ and $O(k^2)$, the degenerate variance within fold $\ell$ is $O(k/n_\ell^2+k^2/n_\ell^3)$. Larger evaluation folds reduce these terms. Shared training records can induce dependence across fold estimates. Corollary~\ref{cor:cf3} uses their common oracle expansion for fixed $K$.
\item \emph{Gram rescaling.} For Gaussian features, rescaling the inverse sample Gram changes the linear reproduction bias at order 2. For $\phi(g)=g^2$, the exact order-3 bias in~\eqref{eq:bias3-direct} is $-\|(I-\Pih)\delta_g\|_2^2$. With $k=40$ and $n_{\rm tr}=500$, the biases over 400 replications were $+0.0985$ at order 2 and $-0.1012$ at order 3. Multiplying the inverse Gram by $1-k/n_{\rm tr}=0.92$ gave biases $+0.0106$ and $-0.0776$, respectively. \qedhere
\end{enumerate}
\end{remark}

\begin{remark}[Observed versus population sensitivity scales and critical-value shortening]\label{rem:stoye-scale}
The observed scales in~\eqref{eq:q-budget-direct} specify a budget conditional on training. If the budget instead uses the population curvature and residual mean square, one can estimate these on independent calibration observations. Under bounded conditional second moments of both calibration variables, with their means bounded, the product estimation error is $O_p(n_G^{-1/2})$. Multiplication by $q_Y$ then gives a negligible endpoint error when $q_Yn_G^{-1/2}=o_p(\widehat{\mathrm{SE}})$. At larger budgets one may substitute an upper confidence bound for the population radius at error probability $\gamma_1$ and form the simple interval at error probability $\gamma-\gamma_1$. The union bound gives coverage at least $1-\gamma$ for $0<\gamma_1<\gamma$. Joint endpoint inference can also use a joint asymptotic expansion that accounts for covariance and the drift at a binding endpoint (Imbens and Manski~\cite{imbensmanski2004}; Stoye~\cite{stoye2009}).
\end{remark}

\section{Proofs}\label{app:proofs}

This appendix collects the proofs of all results in the main text, presented in the order in which they appear. Throughout, recall that expectations $\E[\cdot \mid \calT]$, variances $\Var(\cdot \mid \calT)$, and $L^q(P_X)$ norms are taken conditional on the training sample $\calT$ (which fixes $\gh$, $\ah$, and $\Kh$), while averaging is over the independent i.i.d.\ evaluation sample $W_1, \dots, W_n$.

\subsection{Reusable U-statistic engine}

We begin with two auxiliary results used throughout the proofs: distinct-index conditional factorization and a rank-$k$ second-moment bound.

\begin{lemma}[Distinct-index factorization and rank-$k$ leverage bound]\label{lem:ustat-engine}
Conditional on the training sample $\calT$, let $W_1, \dots, W_n$ be i.i.d.\ evaluation observations with residual $\widehat{\varepsilon}_a := Y_a - \gh(X_a)$ satisfying $\E[\widehat{\varepsilon}_a \mid X_a, \calT] = -\delta_g(X_a)$.
\begin{enumerate}\setlength{\itemsep}{1pt}\setlength{\parskip}{0pt}\setlength{\topsep}{2pt}\setlength{\leftmargini}{1.4em}
 \item \textbf{Distinct-index factorization.} Let $k_a(\cdot) := \Kh(\cdot,X_a)$, assume conditional absolute integrability of the coordinates of each residual-weighted section in its finite-dimensional span, and take $r+1$ distinct indices $(i, j_1, \dots, j_r)$. The mean of each residual-weighted kernel column equals $-(\Pih\delta_g)$, that is, $\E[k_{j_s}(\cdot)\widehat{\varepsilon}_{j_s} \mid \calT] = -(\Pih\delta_g)(\cdot)$ for each $s = 1, \dots, r$. In addition, for any measurable continuous multilinear form $L_i$ on that span depending only on $W_i$, with the products in the identity conditionally absolutely integrable (such as $\phi_i^{(r)}\prod_{s=1}^r h_s(X_i)$ or $D^r\phi(W_i, \gh)[h_1, \dots, h_r]$), we have that
 \[
  \E\big[L_i[k_{j_1}, \dots, k_{j_r}]\,\widehat{\varepsilon}_{j_1}\cdots\widehat{\varepsilon}_{j_r} \mid \calT\big]
  = (-1)^r\,\E\big[L_i[(\Pih\delta_g)^{\otimes r}] \mid \calT\big].
 \]
 \item \textbf{Rank-$k$ leverage moment bound.} Suppose $\Kh(x, x') = b(x)'W_{\calH}b(x')$ is a rank-$k$ kernel with symmetric positive semidefinite matrix $W_{\calH} \in \R^{k \times k}$ and population Gram matrix $\Sigma_{\calH} := \E[b(X_1)b(X_1)' \mid \calT]$. If $\norm{W_{\calH}\Sigma_{\calH}}_{\op} \lesssim 1$ and $\E[\Kh(X_1, X_1)^{m-1} \mid \calT] \lesssim k^{m-1}$ for an integer $m \ge 2$, then we obtain that
 \[
  \E\Bigg[\prod_{s=1}^{m-1} \Kh(X_1, X_{1+s})^2 \,\Big|\, \calT\Bigg]
  = \E\Big[\big\{\E[\Kh(X_1, X_2)^2 \mid X_1, \calT]\big\}^{m-1} \,\Big|\, \calT\Big]
  \lesssim k^{m-1}.
 \]
\end{enumerate}
\end{lemma}

\begin{proof}[Proof of Lemma~\ref{lem:ustat-engine}]
\emph{Part~(1).} Work at a covariate value $x$ for which the conditional means exist and any index $j_s$. By the law of iterated expectations, first condition on $(X_{j_s}, \calT)$ so that $\Kh(x, X_{j_s})$ is held fixed while only $Y_{j_s}$ is averaged:
\begin{align*}
 \E\big[\Kh(x, X_{j_s})\widehat{\varepsilon}_{j_s} \mid \calT\big]
 &= \E\Big[\Kh(x, X_{j_s})\,\E\big[Y_{j_s} - \gh(X_{j_s}) \mid X_{j_s}, \calT\big] \,\Big|\, \calT\Big] \\
 &= -\E\big[\Kh(x, X_{j_s})\delta_g(X_{j_s}) \mid \calT\big] \\
 &= -(\Pih\delta_g)(x).
\end{align*}
Now condition on $(\calT, W_i)$. Because the indices $(i, j_1, \dots, j_r)$ are pairwise distinct and the evaluation sample is i.i.d.\ given $\calT$, the observations $W_{j_1}, \dots, W_{j_r}$ are mutually independent and independent of $W_i$. Holding $W_i$ fixed, the map $(h_1, \dots, h_r) \mapsto L_i[h_1, \dots, h_r]$ is linear in each argument separately. By Fubini's theorem and integrability, integrating out $W_{j_r}$ first replaces $(k_{j_r}, \widehat{\varepsilon}_{j_r})$ by $\E[k_{j_r}\widehat{\varepsilon}_{j_r} \mid \calT] = -(\Pih\delta_g)$. Repeating this exact step sequentially for $j_{r-1}, \dots, j_1$ yields
\[
 \E\big[L_i[k_{j_1}, \dots, k_{j_r}]\,\widehat{\varepsilon}_{j_1}\cdots\widehat{\varepsilon}_{j_r} \mid \calT, W_i\big]
 = (-1)^r L_i\big[(\Pih\delta_g)^{\otimes r}\big].
\]
Taking expectations over $W_i$ conditional on $\calT$ gives the claimed identity.

\emph{Part~(2).} Condition first on $(\calT, X_1)$. Because $X_2, \dots, X_m$ are i.i.d.\ and independent of $X_1$, the conditional expectation of the product factors:
\begin{align*}
 \E\Bigg[\prod_{s=1}^{m-1} \Kh(X_1, X_{1+s})^2 \,\Big|\, X_1, \calT\Bigg]
 &= \prod_{s=1}^{m-1} \E\big[\Kh(X_1, X_{1+s})^2 \mid X_1, \calT\big] \\
 &= \Big\{\E\big[\Kh(X_1, X_2)^2 \mid X_1, \calT\big]\Big\}^{m-1}.
\end{align*}
Taking the outer expectation over $X_1$ gives the first equality. Next, substitute $\Kh(X_1, X_2) = b(X_1)'W_{\calH} b(X_2)$ and recall that $\Sigma_{\calH} := \E[b(X_2)b(X_2)' \mid \calT]$:
\begin{align*}
 \E\big[\Kh(X_1, X_2)^2 \mid X_1, \calT\big]
 &= b(X_1)' W_{\calH}\,\E\big[b(X_2)b(X_2)' \mid \calT\big]\,W_{\calH} b(X_1) \\
 &= b(X_1)' W_{\calH} \Sigma_{\calH} W_{\calH} b(X_1).
\end{align*}
Set $v := W_{\calH}^{1/2}b(X_1)$, which is well defined because $W_{\calH}$ is symmetric positive semidefinite. Because $W_{\calH}^{1/2}\Sigma_{\calH} W_{\calH}^{1/2}$ is symmetric positive semidefinite, its operator norm equals its spectral radius $\rho(W_{\calH}^{1/2}\Sigma_{\calH} W_{\calH}^{1/2}) = \rho(W_{\calH}\Sigma_{\calH}) \le \norm{W_{\calH}\Sigma_{\calH}}_{\op}$. Hence we obtain that
\begin{align*}
 b(X_1)' W_{\calH} \Sigma_{\calH} W_{\calH} b(X_1)
 &= v'\big(W_{\calH}^{1/2}\Sigma_{\calH} W_{\calH}^{1/2}\big)v
  \le \norm{W_{\calH}^{1/2}\Sigma_{\calH} W_{\calH}^{1/2}}_{\op}\,\norm{v}_2^2 \\
 &\le \norm{W_{\calH}\Sigma_{\calH}}_{\op}\,\Kh(X_1, X_1)
  \lesssim \Kh(X_1, X_1).
\end{align*}
Raising both sides to the power $m - 1$ and taking expectations over $X_1$ yields
\[
 \E\Big[\big\{\E[\Kh(X_1, X_2)^2 \mid X_1, \calT]\big\}^{m-1} \,\Big|\, \calT\Big]
 \lesssim \E\big[\Kh(X_1, X_1)^{m-1} \mid \calT\big]
 \lesssim k^{m-1},
\]
which completes the proof.
\end{proof}

\subsection{Proofs for Sections~\ref{sec:theory-order3}--\ref{sec:theory-rank1}: General \texorpdfstring{$m$}{m}-th order theory, order-3 corollaries, and learned kernels}

\begin{proof}[Proof of Theorem~\ref{prop:mth-order}]
We prove the three parts in order: exact conditional bias for both direct and counterfactual estimators, Newton's recurrence, and the growing-rank Hoeffding variance bound.

Each U-average has the mean of one tuple of distinct records. Fix the training sample and let $\mathcal G$ be the $\sigma$-field generated by their covariates. If $U_i$ is an integrable function of record $i$ and $v_i$ is its mean given that record's covariates, independence gives $\E[\prod_i U_i\mid\mathcal G]=\prod_i v_i$. Indeed, the two sides have the same integral over every product of covariate events, and these products generate $\mathcal G$.

The coefficients of a star can be unbounded. For finite $\mathcal G$-measurable $a,b$, suppose the complete term $S=a+b\prod_i U_i$ is integrable. Put $c=(1+|a|+|b|)^{-1}$. Since $c$, $ca$ and $cb$ are bounded, $c\E[S\mid\mathcal G]=ca+cb\prod_i v_i$. Dividing by $c>0$ shows that $a+b\prod_i v_i$ is integrable and has the same mean as $S$. We may therefore collect the Taylor and kernel contributions pointwise before taking the expectations displayed in the bias formula.

\emph{Part~(1a): Direct degree-$m$ bias identity~\eqref{eq:bias-m-riesz}.}
Expanding $\phi(X, g_0(X)) = \phi(X, \gh(X) - \delta_g(X))$ around $\gh(X)$ to order $m + 1$ yields
\[
 \theta_0
 = \E[\phi^{(0)}-\phi^{(1)}\delta_g]
   + \sum_{r=2}^{m} \frac{(-1)^r}{r!}\,\E[\phi^{(r)}\delta_g^r]
   + R_{m+1}(\delta_g).
\]
The affine score has mean $\E[\thh^{(1)} \mid \calT] = \E[\phi^{(0)}-\phi^{(1)}\delta_g]$ by this conditional calculation, so subtracting $\theta_0$ gives
\[
 \E[\thh^{(1)} \mid \calT] - \theta_0
 = -\frac{1}{2}\E[\phi^{(2)}\delta_g^2]
   - \sum_{r=3}^{m} \frac{(-1)^r}{r!}\,\E[\phi^{(r)}\delta_g^r]
   - R_{m+1}(\delta_g).
\]
In a direct star we may therefore replace each $\widehat{\varepsilon}_i$ by $-\delta_g(X_i)$ before integrating any kernel. For almost every center $x$, averaging $-\Kh(x,X_j)\delta_g(X_j)$ gives $-(\Pih\delta_g)(x)$. For the two quadratic terms this gives
\begin{align*}
 \E\big[\phi_i^{(2)}\Kh(X_i, X_j)\widehat{\varepsilon}_i\widehat{\varepsilon}_j \mid \calT\big]
 &= \E\big[\phi^{(2)}\delta_g(\Pih\delta_g)\big], \\
 \E\big[\phi_i^{(2)}\Kh(X_i, X_j)\Kh(X_i, X_l)\widehat{\varepsilon}_j\widehat{\varepsilon}_l \mid \calT\big]
 &= \E\big[\phi^{(2)}(\Pih\delta_g)^2\big].
\end{align*}
Combining these with $-\tfrac{1}{2}\E[\phi^{(2)}\delta_g^2]$ completes the quadratic square pointwise to $-\tfrac{1}{2}\E[\phi^{(2)}((I - \Pih)\delta_g)^2]$. For each $3\le r\le m$, the same conditional calculation replaces the center residual and each of the $r-1$ leaf residuals by their regression errors with a minus sign. Averaging the resulting independent signal leaves gives
\[
 \frac{1}{r!}\,\E\big[\phi_i^{(r)} k_{j_1}(X_i)\cdots k_{j_{r-1}}(X_i)\,\widehat{\varepsilon}_i\widehat{\varepsilon}_{j_1}\cdots\widehat{\varepsilon}_{j_{r-1}} \mid \calT\big]
 = \frac{(-1)^r}{r!}\,\E\big[\phi^{(r)}\delta_g(\Pih\delta_g)^{r-1}\big].
\]
Pairing each term with $-\frac{(-1)^r}{r!}\E[\phi^{(r)}\delta_g^r]$ establishes~\eqref{eq:bias-m-riesz}.

\emph{Part~(1b): Counterfactual degree-$m$ bias identity~\eqref{eq:bias-m-causal}.}
In the treated case take $\mathcal G$ to be the information in all pairs $(Z_i,D_i)$ in the tuple. The conditional mean of $D_i\widehat{\varepsilon}_i$ given $(Z_i,D_i,\calT)$ is $-D_i\delta_g(Z_i)$. Every star contains at most one such residual per record, and a chain contains one at its terminal record. All kernel factors, fitted propensity weights and intermediate treatment indicators are $\mathcal G$-measurable. The preceding argument thus replaces $Y_i$ by $g_0(Z_i)$ wherever a treated response enters. We can now average the treatment indicators and the signal sections. The resulting identities are
\begin{align*}
 \E[A_i \mid Z_i, \calT] &= \frac{e_0(Z_i)}{\widehat{e}(Z_i)} - 1 = \widetilde{\delta}_\alpha(Z_i), \\
 \E[\ah_i\widehat{\varepsilon}_i \mid Z_i, \calT] &= -(1 + \widetilde{\delta}_\alpha(Z_i))\delta_g(Z_i), \\
 \E[\Kh_1(z, Z_j)\{-D_j\delta_g(Z_j)\} \mid \calT] &= -(\Pih_1\delta_g)(z).
\end{align*}
Expanding $\phi(Z, g_0(1, Z))$ around $\gh(Z)$ to order $m + 1$ and subtracting $\theta_0$ from $\E[\thh_{\rm c}^{(1)} \mid \calT] = \E[\phi^{(0)}-(1 + \widetilde{\delta}_\alpha)\phi^{(1)}\delta_g]$ yields
\[
 \E[\thh_{\rm c}^{(1)} \mid \calT] - \theta_0
 = -\E[\widetilde{\delta}_\alpha\phi^{(1)}\delta_g]
   - \frac{1}{2}\E[\phi^{(2)}\delta_g^2]
   - \sum_{r=3}^{m} \frac{(-1)^r}{r!}\,\E[\phi^{(r)}\delta_g^r]
   - R_{m+1}(\delta_g).
\]
After replacing the terminal residual, integration along the $(m - 1)$-step treated-arm chain $\widehat{B}_{\rm mix}^{(m-1)}$ in~\eqref{eq:bmix-chain} proceeds from $j_s$ back to $j_1$. Averaging $D_i$ given $(Z_i,\calT)$ shows that the $s$-th chain term has conditional mean $-\E[\widetilde{\delta}_\alpha\phi^{(1)} \Pih_1^s\delta_g]$. By the binomial expansion $(I - \Pih_1)^{m-1} = I + \sum_{s=1}^{m-1}(-1)^s\binom{m-1}{s}\Pih_1^s$, subtracting $\widehat{B}_{\rm mix}^{(m-1)}$ replaces $-\E[\widetilde{\delta}_\alpha\phi^{(1)}\delta_g]$ with $-\E[\widetilde{\delta}_\alpha\phi^{(1)}(I - \Pih_1)^{m-1}\delta_g]$.

For the $r=2$ block in~\eqref{eq:est-m-causal}, we integrate the two signal leaves and then average $D_i$ given $(Z_i,\calT)$. This gives
\begin{align*}
 \E\big[\ah_i\phi_i^{(2)}\widehat{\varepsilon}_i k_{1,ij} \mid \calT\big]
 &= \E\big[(1 + \widetilde{\delta}_\alpha)\phi^{(2)}\delta_g(\Pih_1\delta_g)\big], \\
 \E\big[-(\tfrac{1}{2} + A_i)\phi_i^{(2)} k_{1,ij}k_{1,il} \mid \calT\big]
 &= -\E\big[(\tfrac{1}{2} + \widetilde{\delta}_\alpha)\phi^{(2)}(\Pih_1\delta_g)^2\big].
\end{align*}
Adding $-\tfrac{1}{2}\E[\phi^{(2)}\delta_g^2]$ and grouping the $1$ and $\widetilde{\delta}_\alpha$ parts separately gives $-\tfrac{1}{2}\E[\phi^{(2)}((I - \Pih_1)\delta_g)^2] + \E[\widetilde{\delta}_\alpha\phi^{(2)}(\Pih_1\delta_g)(I - \Pih_1)\delta_g]$.

For each $3\le r\le m$, integrating the $r-1$ distinct treated signal leaves and averaging $D_i$ at the center gives
\[
 \frac{1}{r!}\,\E\Big[\ah_i\phi_i^{(r)}\widehat{\varepsilon}_i\prod_{s=1}^{r-1} k_{1,ij_s} \,\Big|\, \calT\Big]
 = \frac{(-1)^r}{r!}\,\E\big[(1 + \widetilde{\delta}_\alpha)\phi^{(r)}\delta_g(\Pih_1\delta_g)^{r-1}\big].
\]
Pairing the $1$-part with $-\tfrac{(-1)^r}{r!}\E[\phi^{(r)}\delta_g^r]$ yields
\[
 -\frac{(-1)^r}{r!}\,\E\Big[\phi^{(r)}\delta_g\big(\delta_g^{r-1} - (\Pih_1\delta_g)^{r-1}\big)\Big].
\]
For each $r \in \{3, \dots, m - 1\}$, the corresponding $A_i$-star has conditional mean $-\tfrac{(-1)^r}{r!}\E[\widetilde{\delta}_\alpha\phi^{(r)}(\Pih_1\delta_g)^r]$, which pairs with the $\widetilde{\delta}_\alpha$-part above to produce
\[
 +\frac{(-1)^r}{r!}\,\E\Big[\widetilde{\delta}_\alpha\phi^{(r)}(\Pih_1\delta_g)^{r-1}(I - \Pih_1)\delta_g\Big].
\] At $r = m$, the $\widetilde{\delta}_\alpha$-part remains as $+\frac{(-1)^m}{m!}\E[\widetilde{\delta}_\alpha\phi^{(m)}\delta_g(\Pih_1\delta_g)^{m-1}]$. Summing all blocks establishes~\eqref{eq:bias-m-causal}. When $\Pih = \Pi$ (or $\Pih_1 = \Pi_1$) and $\delta_g \in \calH_k$, $(I - \Pih)\delta_g = 0$ (respectively $(I - \Pih_1)\delta_g = 0$), so the direct terms of regression degree at most $m$ and the counterfactual terms of joint degree at most $m$ vanish, and H\"older's inequality bounds the remaining terms by $O(\norm{\delta_g}_{m+1}^{m+1})$ in the direct case and $O(\norm{\widetilde{\delta}_\alpha}_{m+1}\norm{\delta_g}_{m+1}^m) + O(\norm{\delta_g}_{m+1}^{m+1})$ in the counterfactual case.

\emph{Part~(2): Fast $O(nm^2)$ Newton recurrence.}
Fix an observation $i$, and define the $r$-th elementary symmetric polynomial $e_r := \sum_{j_1 < \dots < j_r,\, j_a \ne i} u_{j_1}\cdots u_{j_r}$ (with $e_0 := 1$) and $P_s^{(-i)} := \sum_{j \ne i} u_j^s$ the $s$-th power sum in the $n - 1$ rank-1 scalar terms $\{u_j : j \ne i\}$. Since every ordered distinct $r$-tuple corresponds to $r!$ permutations of an unordered $r$-subset, $E_r^{(-i)} = r!\,e_r$. The Newton--Girard identity states that
\[
 r\,e_r = \sum_{s=1}^{r} (-1)^{s-1} P_s^{(-i)} e_{r-s} \qquad (r = 1, \dots, m).
\]
Multiplying both sides by $(r - 1)!$ turns the left-hand side into $r!\,e_r = E_r^{(-i)}$ and rewrites each right-hand summand using $(r - s)!\,e_{r-s} = E_{r-s}^{(-i)}$, establishing Newton's recurrence~\eqref{eq:newton}. Computing global power sums $P_s = \sum_{j=1}^n u_j^s$ ($s = 1, \dots, m$) takes $O(nm)$ operations, forming $P_s^{(-i)} = P_s - u_i^s$ takes $O(1)$ per $(i, s)$, and evaluating~\eqref{eq:newton} takes $O(m^2)$ per observation $i$, for $O(nm^2)$ operations in total.

For the rank-one treated chain, abbreviate $f_i=f_1(Z_i)$, $\nu=\widehat\nu_{f_1}>0$, and define the endpoint weights $a_i=A_i\phi_i^{(1)}f_i$, $b_i=D_i\widehat\varepsilon_i f_i$ and interior weight $c_i=D_i f_i^2$. Each of the $s$ links in~\eqref{eq:bmix-chain} contributes $1/\nu$. The numerator before division by $(n)_{s+1}$ is
\[
 (s-1)!\,\nu^{-s}[uvt^{s-1}]\prod_{i=1}^n(1+a_i u+b_i v+c_i t).
\]
Selecting one term from each factor gives distinct endpoints and interiors; the factorial orders the interiors. Keep only the four coefficients of $1,u,v,uv$ as polynomials in $t$ through degree $m-2$, discarding products containing $u^2$ or $v^2$. Multiplication by one factor costs $O(m)$, so all chain lengths cost $O(nm)$. Combining this calculation with the treated stars proves the stated complexity.

\emph{Part~(3): Growing-rank Hoeffding variance.}
Consider first an asymmetric direct star of degree $s \le m$. Its center carries a bounded derivative and possibly one residual. Conditional residual second moments bound the outcome factors when squaring. For $s = m$, independence of the leaves gives a second moment bounded by $C_m\E[\Kh(X, X)^{m-1} \mid \calT]$ by Lemma~\ref{lem:ustat-engine}. At $m = 3$ this argument applies to both triple stars in~\eqref{eq:est3}. Lower-degree terms have zero canonical projection of order $m$.

Now retain $j \ge 2$ records of a star with $s \ge j$. Every integrated leaf contributes $-\Pih\delta_g$ at the center, bounded by hypothesis. If the center is retained, conditioning on its covariate bounds the squared norm of the conditional kernel by $C_m\E[\Kh(X, X)^{j-1} \mid \calT] \lesssim_m k^{j-1}$. If the center is integrated out, the covariate part of the remaining kernel has the form $\int w(x)\prod_{a=1}^j \Kh(x, X_a)\,dP_X(x)$ with $|w| \le C_m$, multiplied by the retained residuals. After bounding their conditional second moments, square the integral and integrate the $j$ covariates. The projection identity $\int \Kh(x, z)\Kh(y, z)\,dP_X(z) = \Kh(x, y)$ bounds the result by
\[
 C_m\iint|\Kh(x, y)|^j\,dP_X(x)dP_X(y)
 \le C_m\|\Kh\|_\infty^{j-2}\iint \Kh(x, y)^2\,dP_X(x)dP_X(y)
 \lesssim_m k^{j-1}.
\]
For the counterfactual estimator integrate with respect to $d\nu_1=e_0\,dP_Z$. Uniform overlap bounds the density of $P_Z$ relative to $\nu_1$. The star argument therefore also applies to the treated stars: the bounded Radon--Nikodym weights at the center can be included in $w$, and the squared treated residual moments at the leaves are bounded. For a chain, integrating an omitted interior record composes two copies of the projection kernel and gives one link, since $\int\Kh_1(x,z)\Kh_1(z,y)\,d\nu_1(z)=\Kh_1(x,y)$. An omitted right endpoint contributes $-\Pi_1\delta_g$, uniformly bounded by hypothesis. An omitted left endpoint contributes $F=\Pi_1[(\widetilde\delta_\alpha/e_0)\phi^{(1)}]$, with bounded $L^2(\nu_1)$ norm by overlap and contraction. For $j$ retained records, the reduced path has $j-1$ links. Bound the conditional second moment of the right endpoint and integrate squared links from right to left. Each integration costs at most $Ck$ by $\int\Kh_1(x,z)^2\,d\nu_1(z)=\Kh_1(x,x)$. The remaining left-endpoint integral uses either its bounded conditional second moment or $\|F\|_{L^2(\nu_1)}^2$. This gives $O_m(k^{j-1})$ for each chain contraction and hence for its canonical projection.
Here positive semidefiniteness bounds $|\Kh(x, y)|$ by the geometric mean of its diagonal entries, and the squared kernel integrates to $k$. Terms with fewer than $j$ active records vanish upon canonical centering. Symmetrization and canonical centering are $L^2$ contractions. Summing the finitely many terms gives the asserted squared-norm bounds. Finally, for any symmetric square-integrable kernel the order-$j$ variance contribution is $\binom{m}{j}^2\binom{n}{j}^{-1}\E[h_j^2 \mid \calT]$, which proves both negligibility statements.
\end{proof}

\begin{proof}[Proof of Corollary~\ref{prop:bias-direct}]
Setting $m = 3$ in~\eqref{eq:bias-m-riesz} of Theorem~\ref{prop:mth-order} yields~\eqref{eq:bias3-direct} directly. For $\thh^{(2)}$ in~\eqref{eq:est2}, adding $+\tfrac{1}{2}\E[\phi^{(2)}\delta_g(\Pih\delta_g)]$ to the order-1 bias $-\tfrac{1}{2}\E[\phi^{(2)}\delta_g^2] + \tfrac{1}{6}\E[\phi^{(3)}\delta_g^3] - \tfrac{1}{24}\E[\phi^{(4)}(X, \widetilde{g})\delta_g^4]$ collects the quadratic terms into $-\tfrac{1}{2}\E[\phi^{(2)}\delta_g(I - \Pih)\delta_g]$, proving~\eqref{eq:bias2-direct}. Finally, when $\Pih = \Pi \Pih \Pi$, writing $\delta_g = \delta_g^\perp + \Pi\delta_g$ gives $(I - \Pih)\delta_g = \delta_g^\perp + (\Pi - \Pih)\Pi\delta_g$, so $\norm{(I - \Pih)\delta_g}_2 \le \norm{\delta_g^\perp}_2 + \omega_{\calH}\norm{\Pi\delta_g}_2$. Squaring and pulling out $\norm{\phi^{(2)}}_\infty$ yields the quadratic remainder bound.
\end{proof}

\begin{proof}[Proof of Corollary~\ref{prop:bias-causal}]
Setting $m = 3$ in~\eqref{eq:bias-m-causal} of Theorem~\ref{prop:mth-order} (where the $r = 3, \dots, m - 1$ sum is empty) yields~\eqref{eq:bias3-causal} directly. Because $\Kh_1(z, z') = b(z)'W_{\calH,1} b(z')$ is spanned by the basis $b$ of $\calH_k$, the operator $(\Pih_1 f)(z) = b(z)'W_{\calH,1}\E[D b(Z)f(Z) \mid \calT]$ vanishes on the $D$-weighted orthogonal complement of $\calH_k$ and maps into $\calH_k$, giving $\Pih_1 = \Pi_1 \Pih_1 \Pi_1$. When $\delta_g \in \calH_k$, we have $\Pi_1\delta_g = \delta_g$, so $(I - \Pih_1)\delta_g = (\Pi_1 - \Pih_1)\delta_g$ satisfies $\norm{(I - \Pih_1)\delta_g}_2 \lesssim \omega_{\calH,1}\norm{\delta_g}_2$ and $\norm{(I - \Pih_1)^2\delta_g}_2 \lesssim \omega_{\calH,1}^2\norm{\delta_g}_2$. The operator inequalities have constant one in $L^2(\nu_1)$ and transfer to $L^2(P_Z)$ by uniform overlap. Applying Cauchy--Schwarz and H\"older's inequality term by term in~\eqref{eq:bias3-causal} together with $\norm{\Pih_1\delta_g}_4 \lesssim \norm{\delta_g}_4$ bounds the six terms by $\omega_{\calH,1}^2\norm{\widetilde{\delta}_\alpha}_2\norm{\delta_g}_2$, $\omega_{\calH,1}^2\norm{\delta_g}_2^2$, $\omega_{\calH,1}\norm{\widetilde{\delta}_\alpha}_4\norm{\delta_g}_4\norm{\delta_g}_2 \le \omega_{\calH,1}\norm{\widetilde{\delta}_\alpha}_4\norm{\delta_g}_4^2$, $\omega_{\calH,1}\norm{\delta_g}_4^2\norm{\delta_g}_2$, $\norm{\widetilde{\delta}_\alpha}_4\norm{\delta_g}_4^3$, and $\norm{\delta_g}_4^4$ up to constants, yielding the stated rate.
\end{proof}

\begin{proof}[Proof of Theorem~\ref{prop:rank1-rates}]
\emph{Step 1: Orthogonal decomposition of operator error.}
Because the finite-rank kernel $\Kh(x, x') = b(x)'W_{\calH}b(x')$ is formed from the basis $b = (b_1, \dots, b_k)'$ of $\calH_k$, its integral operator $(\Pih f)(x) = b(x)'W_{\calH}\E[b(X)f(X) \mid \calT]$ acts solely inside $\calH_k$: every coordinate of $b$ lies in $\calH_k$, so $\E[b(X)f(X) \mid \calT] = \E[b(X)(\Pi_{\calH} f)(X) \mid \calT]$ (giving $\Pih = \Pih\Pi_{\calH}$, i.e., $\Pih$ vanishes on $\calH_k^\perp$), and any linear combination $b(x)'W_{\calH} v$ already lies in $\calH_k$ (giving $\Pih = \Pi_{\calH}\Pih$). Combining both identities yields $\Pih = \Pi_{\calH}\Pih\Pi_{\calH}$, so $(I - \Pi_{\calH})\delta_g \in \calH_k^\perp$ is orthogonal in $L^2(P_X)$ to $(\Pi_{\calH} - \Pih)\Pi_{\calH}\delta_g \in \calH_k$. Writing
\[
 (I - \Pih)\delta_g = (I - \Pi_{\calH})\delta_g + (\Pi_{\calH} - \Pih)\Pi_{\calH}\delta_g,
\]
Pythagoras' theorem and the contraction property $\norm{\Pi_{\calH}\delta_g}_2 \le \norm{\delta_g}_2$ yield
\begin{align*}
 \norm{(I - \Pih)\delta_g}_2^2
 &= \norm{(I - \Pi_{\calH})\delta_g}_2^2 + \norm{(\Pi_{\calH} - \Pih)\Pi_{\calH}\delta_g}_2^2 \\
 &\le \rho_{\calH}^2\norm{\delta_g}_2^2 + \omega_{\calH}^2\norm{\Pi_{\calH}\delta_g}_2^2
  \le (\rho_{\calH}^2 + \omega_{\calH}^2)\norm{\delta_g}_2^2.
\end{align*}

\emph{Step 2: DDML-U3 and low-rank JLOO bias bounds.}
Substitute the bound from Step~1 directly into the quadratic term of Corollary~\ref{prop:bias-direct}. For the cubic term in~\eqref{eq:bias3-direct}, factor $\delta_g^2 - (\Pih\delta_g)^2 = ((I - \Pih)\delta_g)(\delta_g + \Pih\delta_g)$ and apply H\"older's inequality with exponents $(3, 3, 3)$ (using boundedness of $\Pih$ on $L^3(P_X)$ at fixed $k = O(1)$ and comparable $L^3$ and $L^2$ relative projection errors $\norm{(I - \Pi_{\calH})\delta_g}_3 / \norm{\delta_g}_3 \lesssim \rho_{\calH}$):
\[
 \Big|\E\big[\phi^{(3)}\delta_g(\delta_g^2 - (\Pih\delta_g)^2)\big]\Big|
 \le \norm{\phi^{(3)}}_\infty \norm{\delta_g}_3 \norm{(I - \Pih)\delta_g}_3 \norm{\delta_g + \Pih\delta_g}_3
 \lesssim (\rho_{\calH} + \omega_{\calH})\norm{\delta_g}_3^3.
\]
(Note that applying H\"older's inequality with exponents $(4, 2, 4)$ directly bounds the same cubic term by $(\rho_{\calH} + \omega_{\calH})\norm{\delta_g}_2\norm{\delta_g}_4^2$ using only the $L^2$ definition of $\rho_{\calH}$, which matches the bound used in Step~3 below.) Combining with the fourth-order remainder $O(\norm{\delta_g}_4^4)$ gives the order-3 bound~\eqref{eq:rank1-bias3}. For low-rank JLOO, substituting $\norm{(I - \Pih)\delta_g}_2^2 \le (\rho_{\calH}^2 + \omega_{\calH}^2)\norm{\delta_g}_2^2$, $\norm{(I - \Pih)\delta_g}_3^3 \lesssim (\rho_{\calH}^3 + \omega_{\calH}^3)\norm{\delta_g}_3^3$, and $k^2/n^2 = O(n^{-2})$ into Theorem~\ref{prop:jloo} yields the JLOO bound~\eqref{eq:rank1-jloo}. At fixed $k = O(1)$, Proposition~\ref{prop:hoeffding3} gives $O(n^{-2})$ pairwise and $O(n^{-3})$ triple degenerate variances, and Remark~\ref{rem:fast-u3} gives $O(n)$ computation.
The fixed-rank basis bound gives $\|(\Pi_{\calH}-\Pih)\delta_g\|_\infty\lesssim\omega_{\calH}\|\delta_g\|_2$. The remaining term $k\|(I-\Pih)\delta_g\|_2/n$ is bounded by a constant times $\|(I-\Pih)\delta_g\|_2^2+k^2/n^2$.

\emph{Step 3: Root-$n$ rate relaxation.}
Suppose $\omega_{\calH} = O_p(n^{-1/2})$, $\norm{\delta_g}_4 = o_p(n^{-1/8})$, and $\rho_{\calH}\norm{\delta_g}_2 = o_p(n^{-1/4})$. Then the quadratic and quartic terms satisfy
\begin{align*}
 \rho_{\calH}^2\norm{\delta_g}_2^2 &= o_p(n^{-1/2}), \qquad
 \norm{\delta_g}_4^4 = o_p(n^{-1/2}), \\
 \omega_{\calH}^2\norm{\delta_g}_2^2 &= O_p\big(n^{-1}\norm{\delta_g}_2^2\big) = o_p(n^{-1/2}).
\end{align*}
For the cubic term, Lyapunov's inequality gives $\norm{\delta_g}_3^3 \le \norm{\delta_g}_2\norm{\delta_g}_4^2$, so
\[
 (\rho_{\calH} + \omega_{\calH})\norm{\delta_g}_3^3
 \le \big((\rho_{\calH} + \omega_{\calH})\norm{\delta_g}_2\big)\norm{\delta_g}_4^2
 = o_p(n^{-1/4})\cdot o_p(n^{-1/4})
 = o_p(n^{-1/2}).
\]
It remains to identify the first-order random term. Write $d=\delta_g$, $u=\gh-Td$, $\eta=u-g_0$, and $s(W,t)=\phi(X,t)+\phi'(X,t)(Y-t)$, with fitted functions evaluated at $X$. At fixed rank the kernel is bounded and $\|Td\|_\infty\lesssim\|d\|_2$. In a first projection of a correction star, integrating a leaf supplies $-Td$ at the center. When the only retained record is a leaf of the pair term, integrating the central residual supplies $-d$. Bounded derivatives, kernel, and conditional residual second moments thus bound the $L^2$ norms of all first projections of the correction terms by $O(\|d\|_2)$ as $\|d\|_2\to0$. The centered score $s(W,\gh)$ converges in $L^2$ to the centered $s(W,g_0)$ by the bounded derivatives and conditional second moments. The degenerate terms are $O_p(n^{-1})$, so Theorem~\ref{prop:oracle3} gives the direct estimator's expansion.

For JLOO, expand $s(W_i,\widetilde g_{-i})$ around $u(X_i)$. The linear term averages the ordered pair kernel
\[
 \phi''(X_i,u_i)(Y_i-u_i)\{\Kh(X_i,X_j)\widehat{\varepsilon}_j+(Td)(X_i)\}.
\]
Its conditional mean given $W_i$ is zero. Given $W_j$, integration of the central outcome replaces $Y_i-u_i$ by $-\eta(X_i)$, giving an $L^2$ norm of order $\|\eta\|_2$. The bounded second moment of the pair kernel gives a canonical remainder $O_p(n^{-1})$. The quadratic Taylor remainder has expected absolute value $O(n^{-1})$ by the second and fourth moment bounds for the leave-one-out fluctuation and conditional independence of $Y_i$. The variance correction has the same bound by unbiasedness of $\widehat v_{-i}$. Thus $\thh_{\rm JLOO}=\mathbb P_n s(W,u)+O_p(\|\eta\|_2/\sqrt n+n^{-1})$. Taylor's formula bounds $|\E[s(W,u)\mid\calT]-\theta_0|$ by $C\|\eta\|_2^2=o_p(n^{-1/2})$. Since the centered score at $u$ converges in $L^2$ to the centered oracle score, the two estimators share the asserted expansion.
\end{proof}

\subsection{Proofs for Sections~\ref{sec:theory-jloo}--\ref{sec:theory-inference}: JLOO hybrids, Hoeffding variance, and jackknife SE}

\begin{proposition}[Jensen diagonal-variance bias of naive leave-one-out updates]\label{thm:jensen}
Suppose that $\phi(x, \cdot)$ is four times continuously differentiable with bounded derivatives through order 4 on a convex set containing $g_0$, $g_{\rm upd}$, and $\widetilde{g}_{-i}$ almost surely, and that $\E[\Kh(X, X')^4\widehat{\varepsilon}'^4 \mid \calT] < \infty$. Then the conditional bias of the naive leave-one-out estimator~\eqref{eq:est-loo} splits into the population squared remainder around $g_{\rm upd}$ plus a curvature-weighted Jensen variance term. Namely, we have that
\begin{equation}\label{eq:loo-bias}
 \E[\thh_{\rm LOO} \mid \calT] - \theta_0
 = -\frac{1}{2}\E\big[\phi''(X, g_{\rm upd})((I-\Pih)\delta_g)^2\big]
   -\frac{1}{2}\E\big[\phi''(X, g_{\rm upd})\,v_{-i}(X)\big]
   + R_{\rm LOO},
\end{equation}
where the higher-order remainder satisfies
\[
 |R_{\rm LOO}|
 = O\Big(\norm{(I-\Pih)\delta_g}_3^3 + \E\big[v_{-i}(X)|(I-\Pih)\delta_g(X)|\big] + \E\big[|\Delta_{-i}(X) + (\Pih\delta_g)(X)|^3\big]\Big).
\] For a rank-$k$ projection with bounded conditional residual second moments, $\E[v_{-i}(X)\mid\calT]\lesssim k/n$. If the conditional outcome variance is bounded below and the curvature has constant sign and magnitude bounded below, the integrated Jensen term has order $k/n$.
\end{proposition}

\begin{proof}[Proof of Proposition~\ref{thm:jensen} and Theorems~\ref{prop:jloo} and~\ref{prop:cjloo}]
The proof rests on a clean two-stage conditioning argument: first integrate out the outcome $Y_i$ holding $(\calT, X_i, \{W_j\}_{j \ne i})$ fixed, and then integrate out the leave-one-out fluctuation $\zeta_{-i}$ holding $(\calT, X_i)$ fixed.

\emph{Step 1: Naive LOO expansion (Proposition~\ref{thm:jensen}).}
Fix an observation $i$ and decompose the error of the leave-one-out update $\widetilde{g}_{-i}(X_i) = \gh(X_i) + \Delta_{-i}(X_i)$ into its deterministic remainder and centered sampling fluctuation:
\[
 \widetilde{\delta}_{-i}(X_i)
 := \widetilde{g}_{-i}(X_i) - g_0(X_i)
 = \underbrace{(I - \Pih)\delta_g(X_i)}_{=: \,\mu_{\rm rem}(X_i)}
   + \underbrace{\Delta_{-i}(X_i) + (\Pih\delta_g)(X_i)}_{=: \,\zeta_{-i}(X_i)}.
\]
Because $\Delta_{-i}(X_i) = (n - 1)^{-1}\sum_{j \ne i} U_{ij}$ is the sample mean of $n - 1$ i.i.d.\ terms $U_{ij} := \Kh(X_i, X_j)\widehat{\varepsilon}_j$ given $(\calT, X_i)$, each with mean $-(\Pih\delta_g)(X_i)$, we have
\[
 \E\big[\zeta_{-i}(X_i) \mid \calT, X_i\big] = 0,
 \qquad
 \E\big[\zeta_{-i}(X_i)^2 \mid \calT, X_i\big] = v_{-i}(X_i).
\]
Condition on $(\calT,X_i)$ and abbreviate $u=g_{\rm upd}(X_i)$, $\eta=u-g_0(X_i)$ and $z=\zeta_{-i}(X_i)$. Given the other observations, integrating out $Y_i$ gives the score mean
\[
 F(u+z)=\phi(u+z)-z\phi'(u+z)-\eta\phi'(u+z),
\]
where $\phi$ here suppresses $X_i$. Taylor expansion gives $F(u)-\phi(g_0)=-\phi''(u)\eta^2/2+O(|\eta|^3)$. Since $\E z=0$, the last term of the display has mean $-\eta\phi'(u)+O(|\eta|\E z^2)$. For the first two terms, the exact identity
\[
 \phi(u+z)-z\phi'(u+z)=\phi(u)-\int_0^z t\phi''(u+t)\,dt
\]
gives a quadratic term $-\phi''(u)z^2/2$ and a remainder bounded by $C|z|^3$. Taking expectations yields~\eqref{eq:loo-bias}. For the sharper JLOO bound, expanding the same integrand one term further gives $-\phi'''(u)z^3/3+O(|z|^4)$ after the quadratic term. This keeps the signed third moment. Finally, for an exact projection the conditional residual second-moment bound implies $\E v_{-i}(X)\lesssim \E\Kh(X,X)/(n-1)=k/(n-1)$. A positive lower bound on the conditional outcome variance gives the matching lower bound by total variance.

\emph{Step 2: JLOO bias cancellation (Theorem~\ref{prop:jloo}).}
Fix $(\calT, X_i)$. Because $\{U_{ij}\}_{j \ne i}$ are $n - 1$ i.i.d.\ random variables with variance $(n - 1)v_{-i}(X_i)$, the sample variance $S_{-i}^2 := (n - 2)^{-1}\sum_{j \ne i}(U_{ij} - \Delta_{-i}(X_i))^2$ is strictly unbiased for $(n - 1)v_{-i}(X_i)$ for every $n \ge 3$. Dividing by $n - 1$ gives
\[
 \E\big[\widehat{v}_{-i}(X_i) \mid \calT, X_i\big] = v_{-i}(X_i).
\]
Expanding $\phi''(X_i, \widetilde{g}_{-i})$ around $g_{\rm upd}(X_i)$ to second order decomposes the JLOO correction into three terms:
\[
 \frac{1}{2}\phi''(X_i, \widetilde{g}_{-i})\widehat{v}_{-i}
 = \frac{1}{2}\phi''(X_i, g_{\rm upd})\widehat{v}_{-i}
   + \frac{1}{2}\phi'''(X_i, g_{\rm upd})\zeta_{-i}\widehat{v}_{-i}
   + O\big(\zeta_{-i}^2 \widehat{v}_{-i}\big).
\]
The first term has exact conditional mean $+\tfrac{1}{2}\phi''(X_i, g_{\rm upd})v_{-i}(X_i)$, cancelling the Jensen bias in~\eqref{eq:loo-bias} identically. For the second term, let $\bar{U}_{-i} := \Delta_{-i}(X_i)$ denote the leave-one-out sample mean of the $n - 1$ i.i.d.\ draws $\{U_{ij}\}_{j \ne i}$, and write $\mu_3(X_i) := \E[(U_{ij} - \E[U_{ij} \mid \calT, X_i])^3 \mid \calT, X_i]$ for their central third moment. The classical sample-mean/sample-variance covariance identity gives
\[
 \E\big[\zeta_{-i}\widehat{v}_{-i} \mid \calT, X_i\big]
 = \Cov\Big(\bar{U}_{-i},\, \frac{S_{-i}^2}{n - 1} \,\Big|\, \calT, X_i\Big)
 = \frac{\mu_3(X_i)}{(n - 1)^2}.
\]
Under bounded leverage $\sup_x \Kh(x, x) \lesssim k$ and bounded third conditional residual moments, Cauchy--Schwarz gives $|\Kh(x, x')| \le \Kh(x, x)^{1/2}\Kh(x', x')^{1/2} \lesssim k$, so
\[
 \E\big[|\Kh(x, X')|^3 \mid \calT\big]
 \le \Big(\sup_{x, x'}|\Kh(x, x')|\Big)\,\E\big[\Kh(x, X')^2 \mid \calT\big]
 \lesssim k \cdot k = k^2,
\]
which implies $|\E[\zeta_{-i}\widehat{v}_{-i} \mid \calT, X_i]| = O(k^2/n^2)$. For the third term, standard fourth-moment bounds for the sample mean and variance of $n - 1$ i.i.d.\ draws (with second moment $O(k)$ and fourth moment $O(k^3)$) give $\E[\zeta_{-i}^4 \mid \calT, X_i] = O(k^2/n^2)$ and $\E[\widehat{v}_{-i}^2 \mid \calT, X_i] = O(k^2/n^2)$, so Cauchy--Schwarz yields
\begin{align*}
 \E\big[\zeta_{-i}^2\widehat{v}_{-i} \mid \calT, X_i\big]
 &\le \Big(\E\big[\zeta_{-i}^4 \mid \calT, X_i\big]\Big)^{1/2}\Big(\E\big[\widehat{v}_{-i}^2 \mid \calT, X_i\big]\Big)^{1/2} \\
 &= O(k/n)\cdot O(k/n)
  = O(k^2/n^2).
\end{align*}
Finally, by i.i.d.\ centering of $\{U_{ij}\}_{j \ne i}$ given $(\calT, X_i)$, the signed cubic expectation from Step~1 satisfies $\E[\zeta_{-i}^3 \mid \calT, X_i] = \mu_3(X_i)/(n - 1)^2 = O(k^2/n^2)$, and the fourth-moment term satisfies $\E[\zeta_{-i}^4 \mid \calT, X_i] = O(k^3/n^3 + k^2/n^2) = O(k^2/n^2)$ for $k \le n$. Combining with Step~1 yields the JLOO bias bound~\eqref{eq:jloo-bias}.

\emph{Step 3: Causal DDML-JLOO (Theorem~\ref{prop:cjloo}).}
In the counterfactual setting, $\widetilde{g}_{-i}(Z_i)$ and $\widehat{v}_{-i}(Z_i)$ depend only on $\{W_j\}_{j \ne i}$ and are therefore independent of $(D_i, Y_i)$ given $(\calT, Z_i)$. Conditioning on $(\calT, Z_i, \{W_j\}_{j \ne i})$ yields
\[
 \E\big[\ah_i(Y_i - \widetilde{g}_{-i}) \mid \calT, Z_i, \{W_j\}_{j \ne i}\big]
 = -\big(1 + \widetilde{\delta}_\alpha(Z_i)\big)\widetilde{\delta}_{-i}
 = -\widetilde{\delta}_{-i} - \widetilde{\delta}_\alpha(Z_i)\widetilde{\delta}_{-i}.
\]
The first piece reproduces the direct expansion of Step~1 with $-\tfrac{1}{2}\phi''(Z_i, g_{\rm upd})v_{-i}(Z_i)$. For the propensity-error piece, expand $\phi'(Z_i, \widetilde{g}_{-i}) = \phi'(Z_i, g_{\rm upd}) + \phi''(Z_i, g_{\rm upd})\zeta_{-i} + \tfrac{1}{2}\phi'''(Z_i, g_{\rm upd})\zeta_{-i}^2 + O(|\zeta_{-i}|^3)$ and multiply by $-\widetilde{\delta}_\alpha(Z_i)(\mu_{\rm rem} + \zeta_{-i})$:
\begin{align*}
 -\widetilde{\delta}_\alpha\,\phi'(Z_i, \widetilde{g}_{-i})\,\widetilde{\delta}_{-i}
 &= -\widetilde{\delta}_\alpha\phi'(Z_i, g_{\rm upd})(\mu_{\rm rem} + \zeta_{-i})
    - \widetilde{\delta}_\alpha\phi''(Z_i, g_{\rm upd})\big(\mu_{\rm rem}\zeta_{-i} + \zeta_{-i}^2\big) \\
 &\quad - \frac{1}{2}\widetilde{\delta}_\alpha\phi'''(Z_i, g_{\rm upd})\zeta_{-i}^3
    + O\big(|\widetilde{\delta}_\alpha|(|\mu_{\rm rem}|\zeta_{-i}^2 + \zeta_{-i}^4)\big).
\end{align*}
Integrating over $\zeta_{-i}$ given $(\calT, Z_i)$ eliminates the linear $\zeta_{-i}$ terms, leaves the extra propensity-weighted Jensen bias $-\widetilde{\delta}_\alpha(Z_i)\phi''(Z_i, g_{\rm upd})v_{-i}(Z_i)$, and reduces the signed cubic and quartic terms to $O(\mu_3(Z_i)/(n - 1)^2 + \E[\zeta_{-i}^4 \mid \calT, Z_i]) = O(k^2/n^2)$ as in Step~2. The combined Jensen bias is therefore
\[
 -\Big(\frac{1}{2} + \widetilde{\delta}_\alpha(Z_i)\Big)\phi''(Z_i, g_{\rm upd})\,v_{-i}(Z_i).
\]
Since $\E[\ah_i - \tfrac{1}{2} \mid \calT, Z_i, \{W_j\}_{j \ne i}] = \tfrac{1}{2} + \widetilde{\delta}_\alpha(Z_i)$, adding $+(\ah_i - \tfrac{1}{2})\phi''(Z_i, \widetilde{g}_{-i})\widehat{v}_{-i}(Z_i)$ cancels both Jensen terms simultaneously up to the same $O(k^2/n^2)$ remainder as in Step~2.
\end{proof}

\begin{proposition}[Exact degree-3 Hoeffding variance and rank-$k$ scaling]\label{prop:hoeffding3}
Suppose that the symmetrized kernel $q$ is square-integrable ($q \in L^2(P^{\otimes 3})$). Then $\thh^{(3)} - \theta_0$ decomposes orthogonally as $b_3 + \Pn\phi_{\rm eff} + 3\,\Un^{(2)} h_2 + \Un^{(3)} h_3$ (where $b_3 := \E[\thh^{(3)} \mid \calT] - \theta_0$), and its exact conditional variance splits into three additive Hoeffding components. Namely, we have that
\begin{equation}\label{eq:var3}
 \tau_{3,n}^2 := \Var(\thh^{(3)} \mid \calT)
 = \frac{\sigma_{1,n}^2}{n}
   + \frac{18\,\sigma_{2,n}^2}{n(n-1)}
   + \frac{6\,\sigma_{3,n}^2}{n(n-1)(n-2)},
\end{equation}
where $\sigma_{1,n}^2 := \E[\phi_{\rm eff}^2]$ is the effective influence-function variance, while $\sigma_{2,n}^2 := \E[h_2^2]$ and $\sigma_{3,n}^2 := \E[h_3^2]$ are the pairwise and triple degenerate variances. For the direct estimator with an exact rank-$k$ projection, bounded score derivatives and bounded conditional residual second moments, $\E[\Kh(X,X)^2\mid\calT]\lesssim k^2$ implies $\sigma_{3,n}^2=O(k^2)$. If also $\sup_x\Kh(x,x)\lesssim k$ and $\|\Pih\delta_g\|_\infty\lesssim1$, then $\sigma_{2,n}^2=O(k)$, giving $\tau_{3,n}^2=\sigma_{1,n}^2/n+O(k/n^2+k^2/n^3)$.
\end{proposition}

\begin{proof}[Proof of Proposition~\ref{prop:hoeffding3} and Theorem~\ref{prop:oracle3}]
\emph{Step 1: Hoeffding variance decomposition (Proposition~\ref{prop:hoeffding3}).}
Write $\thh^{(3)} = \Un^{(3)} q$, where $q(W_1, W_2, W_3)$ is the symmetric degree-3 kernel obtained by averaging the summands of~\eqref{eq:est3} over all $3! = 6$ permutations of $(1, 2, 3)$. Set $\mu_q := \E[q(W_1, W_2, W_3) \mid \calT]$ and define the three Hoeffding projections
\begin{align*}
 h_1(w_1) &:= \E[q(w_1, W_2, W_3) \mid \calT] - \mu_q, \\
 h_2(w_1, w_2) &:= \E[q(w_1, w_2, W_3) \mid \calT] - \mu_q - h_1(w_1) - h_1(w_2), \\
 h_3(w_1, w_2, w_3) &:= q(w_1, w_2, w_3) - \mu_q - \sum_{a=1}^{3} h_1(w_a) - \sum_{1 \le a < b \le 3} h_2(w_a, w_b).
\end{align*}
By Hoeffding's theorem~\cite{hoeffding}, we have the orthogonal decomposition
\[
 \thh^{(3)} - \mu_q = \Pn\phi_{\rm eff} + 3\,\Un^{(2)} h_2 + \Un^{(3)} h_3,
 \qquad
 \phi_{\rm eff} := 3 h_1,
\]
where all cross-covariances between $\Pn\phi_{\rm eff}$, $3\,\Un^{(2)}h_2$, and $\Un^{(3)}h_3$ vanish because $h_2$ and $h_3$ have zero conditional mean given any strict subset of their arguments. Taking variances conditional on $\calT$ gives
\begin{align*}
 \Var(\thh^{(3)} \mid \calT)
 &= \Var(\Pn\phi_{\rm eff} \mid \calT) + 9\,\Var(\Un^{(2)}h_2 \mid \calT) + \Var(\Un^{(3)}h_3 \mid \calT) \\
 &= \frac{\sigma_{1,n}^2}{n} + \frac{9}{\binom{n}{2}}\sigma_{2,n}^2 + \frac{1}{\binom{n}{3}}\sigma_{3,n}^2
  = \frac{\sigma_{1,n}^2}{n} + \frac{18\,\sigma_{2,n}^2}{n(n-1)} + \frac{6\,\sigma_{3,n}^2}{n(n-1)(n-2)}.
\end{align*}
For the direct estimator the bounds on the two canonical projections follow by taking $m=3$ in Part~(3) of Theorem~\ref{prop:mth-order}, with its respective hypotheses for the highest and lower projections.

\emph{Step 2: Root-$n$ oracle inference (Theorem~\ref{prop:oracle3}).}
Fix $m \ge 3$. Recall that $\phi_0$ denotes the oracle first-order influence function and $b_m := \E[\thh^{(m)} \mid \calT] - \theta_0$ is the conditional bias. By the Hoeffding decomposition of a degree-$m$ U-statistic,
\[
 \sqrt{n}\big(\thh^{(m)} - \theta_0\big)
 = \sqrt{n}\,\Pn\phi_0
   + \sqrt{n}\,\Pn(\phi_{\rm eff} - \phi_0)
   + \sum_{j=2}^{m}\binom{m}{j}\sqrt{n}\,\Un^{(j)}h_j
   + \sqrt{n}\,b_m.
\]
By Chebyshev's inequality conditional on $\calT$, the first-order discrepancy satisfies $\E[(\sqrt{n}\,\Pn(\phi_{\rm eff} - \phi_0))^2 \mid \calT] \le \norm{\phi_{\rm eff} - \phi_0}_{L^2(P)}^2 = o_p(1)$, and each higher-order degenerate component $2 \le j \le m$ satisfies
\[
 \E\Big[\Big(\binom{m}{j}\sqrt{n}\,\Un^{(j)}h_j\Big)^2 \,\Big|\, \calT\Big]
 = n\binom{m}{j}^2\binom{n}{j}^{-1}\sigma_{j,n}^2
 \asymp_m \frac{\sigma_{j,n}^2}{n^{j-1}}
 = o_p(1)
\]
under the projection conditions $\sigma_{j,n}^2 = o_p(n^{j-1})$. Combining with $\sqrt{n}\,b_m = o_p(1)$ and applying the Lindeberg--L\'evy central limit theorem to $\sqrt{n}\,\Pn\phi_0 = n^{-1/2}\sum_{i=1}^n \phi_0(W_i)$ yields $\sqrt{n}(\thh^{(m)} - \theta_0) \ad N(0, \E[\phi_0^2])$.
\end{proof}

\begin{proof}[Proof of Theorem~\ref{prop:jackknife3}]
\emph{Part~(1): General-$m$ jackknife expectation via the Efron--Stein ANOVA identity.}
By the Hoeffding decomposition of a degree-$m$ U-statistic, $\thh^{(m)} = \E[\thh^{(m)} \mid \calT] + \Pn\phi_{\rm eff} + \sum_{j=2}^{m}\binom{m}{j}\Un^{(j)}h_j$ decomposes into orthogonal ANOVA components of orders $j = 1, \dots, m$, with variances $\sigma_{1,n}^2/n$ at $j = 1$ and $\binom{m}{j}^2\binom{n}{j}^{-1}\sigma_{j,n}^2$ for $2 \le j \le m$. To compute the multiplier, write $U^{(j)}$ for one canonical component of order $j<n$ and $v_j$ for the squared norm of its kernel. Distinct index sets are orthogonal, so its variance is $v_j/\binom nj$. Each $j$-subset appears in $n-j$ deletions, giving $n^{-1}\sum_sU_{-s}^{(j)}=U^{(j)}$. A deleted statistic has variance $v_j/\binom{n-1}j$. Subtracting the variance of the deletion mean and multiplying by $n-1$ gives the Efron--Stein factor~\cite{efronstein},
\begin{align*}
 \E\big[\widehat{V}_{\rm jack}(U^{(j)}) \mid \calT\big]
 &= (n-1)v_j\left\{\binom{n-1}{j}^{-1}-\binom{n}{j}^{-1}\right\} \\
 &= j\,\frac{n - 1}{n - j}\,\Var(U^{(j)} \mid \calT)
  = j\big(1 + O(n^{-1})\big)\Var(U^{(j)} \mid \calT).
\end{align*}
Because the Hoeffding components remain mutually orthogonal after leave-one-out deletion, summing over $j = 1, \dots, m$ yields~\eqref{eq:jack-exp} (and specializing to $m = 3$ gives the $(1, 2, 3)$ factor pattern). To prove consistency $n\widehat{V}_{\rm jack}^{(m)} \to_p \E[\phi_0^2]$ under Theorem~\ref{prop:oracle3} and $\E[\phi_{\rm eff}^4 \mid \calT] = O_p(1)$, apply the leave-one-out operator to $\Pn\phi_{\rm eff} + \sum_{j=2}^m \binom{m}{j}\Un^{(j)}h_j$: the linear term contributes the sample variance $s_{\rm eff}^2 := (n-1)^{-1}\sum_{s=1}^n (\phi_{\rm eff}(W_s) - \Pn\phi_{\rm eff})^2$, which satisfies $s_{\rm eff}^2 - \sigma_{1,n}^2 = O_p(n^{-1/2})$ by Chebyshev under $\E[\phi_{\rm eff}^4 \mid \calT] = O_p(1)$ and $\sigma_{1,n}^2 \to_p \E[\phi_0^2]$ by $\norm{\phi_{\rm eff} - \phi_0}_{L^2(P)} = o_p(1)$, while each $j \ge 2$ jackknife term has conditional expectation $O(\sigma_{j,n}^2/n^{j-1}) = o_p(1)$ by~\eqref{eq:jack-exp} and hence vanishes in probability by conditional Markov and Cauchy--Schwarz.

\emph{Part~(2a): Exact $O(nk^2)$ delete-one jackknife update at $m = 3$.}
Set $b_i := b(X_i) \in \R^k$, $z_i := W_{\calH} b_i \widehat{\varepsilon}_i \in \R^k$, and $w_i := -\tfrac{1}{2}\phi_i^{(2)} + \tfrac{1}{6}\phi_i^{(3)}\widehat{\varepsilon}_i$. From Remark~\ref{rem:fast-u3}, introducing $S_1 := \sum_{j=1}^n z_j \in \R^k$ and $S_2 := \sum_{j=1}^n z_j z_j' \in \R^{k \times k}$ writes the unnormalized global triple sum in~\eqref{eq:est3} as
\[
 T_{\rm glob}
 := \sum_{i=1}^n \sum_{j, \ell\text{ dist.}\ne i} w_i (b_i'z_j)(b_i'z_\ell)
 = \sum_{i=1}^n w_i\Big[\big(b_i'(S_1 - z_i)\big)^2 - \big(b_i'S_2 b_i - (b_i'z_i)^2\big)\Big].
\]
Deleting observation $s \in \{1, \dots, n\}$ removes two disjoint sets of ordered triples $(i, j, \ell)$:
\begin{enumerate}\setlength{\itemsep}{1pt}\setlength{\parskip}{0pt}\setlength{\topsep}{2pt}\setlength{\leftmargini}{1.4em}
 \item all triples with $i = s$, whose total is the single $i = s$ summand
 \[
  c_s := w_s\Big[\big(b_s'(S_1 - z_s)\big)^2 - \big(b_s'S_2 b_s - (b_s'z_s)^2\big)\Big],
 \]
 \item all triples with $i \ne s$ in which either $j = s$ or $\ell = s$ (never both, since $j \ne \ell$), which by symmetry of $(j, \ell)$ equals
 \[
  2\sum_{i \ne s} w_i (b_i'z_s)\sum_{\ell \notin \{i, s\}} (b_i'z_\ell)
  = 2\sum_{i \ne s} w_i (b_i'z_s)\big(b_i'(S_1 - z_i - z_s)\big).
 \]
\end{enumerate}
Expanding the inner difference reduces this second piece to three precomputable global aggregates:
\[
 \sum_{i=1}^n w_i (b_i'S_1) b_i \in \R^k, \qquad
 \sum_{i=1}^n w_i (b_i'z_i) b_i \in \R^k, \qquad
 W_{\rm sum} := \sum_{i=1}^n w_i b_i b_i' \in \R^{k \times k},
\]
minus the $i = s$ term. Precomputing these aggregates once takes $O(nk^2)$ operations, and evaluating the deleted triple sum $T_{\rm glob}^{(-s)}$ (alongside the simpler deleted linear and pairwise sums) then costs only $O(k^2)$ operations per observation $s$, giving $O(nk^2)$ operations in total.

\emph{Part~(2b): Exact $O(nm^2)$ rank-one deletion at general $m \ge 3$.}
Fix $i \ne s$. For $r = 0$, $E_0^{(-i,-s)} = 1$ matches~\eqref{eq:newton-jack}. For $r \ge 1$, partitioning the ordered distinct $r$-tuples $(j_1, \dots, j_r)$ from $\{1, \dots, n\} \setminus \{i\}$ into tuples omitting $s$ and tuples containing $s$ in one of the $r$ positions gives $E_r^{(-i)} = E_r^{(-i,-s)} + r\,u_s\,E_{r-1}^{(-i,-s)}$. Rearranging to $E_r^{(-i,-s)} = E_r^{(-i)} - r\,u_s\,E_{r-1}^{(-i,-s)}$ and applying induction on $r$ yields
\[
 E_r^{(-i,-s)}
 = E_r^{(-i)} - r u_s \sum_{q=0}^{r-1}(-1)^q\frac{(r - 1)!}{(r - 1 - q)!}\,u_s^q\,E_{r-1-q}^{(-i)}
 = \sum_{q=0}^{r}(-1)^q\frac{r!}{(r - q)!}\,u_s^q\,E_{r-q}^{(-i)},
\]
establishing~\eqref{eq:newton-jack}. For any center weight $w_{i,r}$ in the degree-$(r+1)$ star sum of~\eqref{eq:est-m-riesz}, summing~\eqref{eq:newton-jack} over $i \ne s$ gives
\[
 \sum_{i \ne s} w_{i,r} E_r^{(-i,-s)}
 = \sum_{q=0}^{r}(-1)^q\frac{r!}{(r - q)!}\,u_s^q\Bigg(\sum_{i=1}^{n} w_{i,r} E_{r-q}^{(-i)} - w_{s,r} E_{r-q}^{(-s)}\Bigg).
\]
Given $\{E_q^{(-i)}\}$ from Theorem~\ref{prop:mth-order} Part~(2) in $O(nm^2)$ operations, precomputing the global sums $\sum_{i=1}^n w_{i,r} E_{r-q}^{(-i)}$ for all $0 \le q \le r \le m$ takes $O(nm^2)$ operations, and evaluating the delete-$s$ sum for each $s = 1, \dots, n$ then takes $O(m^2)$ per observation, for $O(nm^2)$ total operations.

For each treated star the same deletion formula applies with its treated leaf weight and its own center weight. For the general-order rank-one chain, remove the factor $1+a_su+b_sv+c_st$ from the marked product in the proof of Theorem~\ref{prop:mth-order}. In the truncated polynomial ring that factor has constant term one. Coefficient comparison in increasing total degree gives the quotient for one deletion in $O(m)$ operations. Reading its coefficients gives each deleted chain with denominator $(n-1)_{r}$ for a component of degree $r$.

For the rank-$k$ two-link chain, the expression in Remark~\ref{rem:fast-u3} also gives all deletions in $O(nk^2)$ total operations. To see this, attach a scalar $x_i$ to each occurrence of record $i$ in the raw distinct sum. In its factored evaluation use $x_ic_i,x_it_i,x_jD_j$ for the endpoints and center and $x_i^2c_it_i$ in both same-endpoint corrections. The result $S(x)$ is affine in each $x_i$, since each surviving triple has distinct indices. Its delete-$s$ numerator is $S(\mathbf1)-\partial_s S(\mathbf1)$. A reverse pass through the scalar sums and products that evaluate $S$ computes all $n$ derivatives: propagate the derivative of a sum to each summand and that of a product to each factor times its other factor. Each scalar operation costs a bounded number of additional operations. The total cost is therefore $O(nk^2)$; apply the appropriate delete-one normalization to each component.
\end{proof}

\begin{proof}[Proof of Corollary~\ref{cor:cf3}]
Fix $m \ge 3$ and a fold $\ell \in \{1, \dots, K\}$ of size $n_\ell$. Conditional on the complementary training fold $I_\ell^c$, Theorem~\ref{prop:oracle3} gives
\[
 \sqrt{n_\ell}\big(\thh_\ell^{(m)} - \theta_0\big)
 = \frac{1}{\sqrt{n_\ell}}\sum_{i \in I_\ell} \phi_0(W_i) + o_p(1).
\]
Multiplying both sides by $\sqrt{n_\ell / N}$ gives
\[
 \frac{n_\ell}{N}\,\sqrt{N}\big(\thh_\ell^{(m)} - \theta_0\big)
 = \frac{1}{\sqrt{N}}\sum_{i \in I_\ell} \phi_0(W_i) + o_p(1).
\]
Summing over the fixed number $K$ of disjoint folds $I_1, \dots, I_K$ (with $\sum_{\ell=1}^K n_\ell = N$) produces
\[
 \sqrt{N}\big(\thh_{\rm CF}^{(m)} - \theta_0\big)
 = \frac{1}{\sqrt{N}}\sum_{i=1}^{N}\phi_0(W_i) + o_p(1)
 \ad N\big(0, \E[\phi_0^2]\big)
\]
by the iid central limit theorem for the common oracle score. Summing a fixed number of fold remainders uses no independence among the fitted learners. Writing $\psi_0(W) := \theta_0 + \phi_0(W)$ and $\widehat{s}_{-\ell}(\cdot)$ for the fold-$\ell$ out-of-fold DML score function, we have $\norm{\widehat{s}_{-\ell} - \psi_0}_{L^2(P)} = o_p(1)$ on each fold and $\overline{s} \to_p \theta_0$. Expanding $(\widehat{s}_i - \overline{s})^2$ around $(\psi_0(W_i) - \theta_0)^2 = \phi_0(W_i)^2$ and applying the weak law of large numbers fold by fold gives $\widehat{\sigma}^2 \to_p \E[\phi_0^2]$. Likewise, by Theorem~\ref{prop:jackknife3} Part~(1) applied on each fold $\ell \in \{1, \dots, K\}$, $n_\ell \widehat{V}_{{\rm jack},\ell}^{(m)} \to_p \E[\phi_0^2]$, so $N\widehat{V}_{\rm jack, CF}^{(m)} = \sum_{\ell=1}^K (n_\ell/N)(n_\ell\widehat{V}_{{\rm jack},\ell}^{(m)}) \to_p \E[\phi_0^2]$.
\end{proof}

\subsection{Proofs for Section~\ref{sec:theory-mth}: Bias-aware inference and fixed-dimension GMM}

\begin{proof}[Proof of Proposition~\ref{prop:bias-aware}]
Let $Z_n=(\thh-\theta_0-b_n)/\widehat{\mathrm{SE}}$. For a convex direct target, the quadratic bias is nonpositive and~\eqref{eq:q-budget-direct} bounds its magnitude by $B=B_{q_Y}^{\rm quad}$. For a concave target the sign reverses. For a counterfactual target, Cauchy--Schwarz bounds the absolute mixed term by $B_{q_Y,q_\alpha}^{\rm mix}$. In each case the leading bias belongs to $[-B_{\rm up},B_{\rm low}]$. Averaging the bounds with the fold weights preserves this inclusion for cross-fitting. For each fixed $\epsilon>0$, on $|Z_n|\le z-\epsilon$ the stated interval covers $\theta_0$ whenever the absolute remainder is at most $\epsilon\widehat{\mathrm{SE}}$. The centered limit and then $\epsilon\downarrow0$ give the claim.

For the split-sample refinement use the training-measurable scale $s_n$. Given $\calT$, the absolute shifted mean in units of $s_n$ is bounded by $t=B/(2s_n)$ up to $o_p(1)$. For $Z\sim N(0,1)$ and each fixed $c$, $\Pr(|Z+v|\le c)$ decreases with $|v|$. The conditional Gaussian approximation therefore gives coverage at least $1-\gamma-o_p(1)$ with normalized half-width $\operatorname{cv}_\gamma(t)$. Relative consistency, tightness of $t$, and continuity of this quantile allow substitution of $\widehat{\mathrm{SE}}$ for $s_n$. Finally $\operatorname{cv}_\gamma(t)<z+t$ for $t>0$, and equality holds at zero.
\end{proof}

\begin{proof}[Proof of Proposition~\ref{prop:gmm-ext}]
Throughout, the coordinate-wise bias $b_m := \E[\widehat{M}^{(m)}(\theta_0) \mid \calT]$ is taken conditional on the training sample $\calT$ (which fixes $\gh$, $\Kh$, and the training-sample Riesz representers), while averaging is over the independent evaluation sample $W_1, \dots, W_n$.

\emph{Main step: One-step linearization and coordinate-wise higher-order debiasing.}
Expanding each coordinate of $\widehat{M}^{(m)}(\widetilde{\theta})$ to first order around $\theta_0$ and using uniform boundedness of second $\theta$-derivatives in a neighborhood of $\theta_0$, we obtain
\[
 \widehat{M}^{(m)}(\widetilde{\theta})
 = \widehat{M}^{(m)}(\theta_0) + \partial_\theta \widehat{M}^{(m)}(\widetilde{\theta})\,(\widetilde{\theta} - \theta_0) + O_p\big(\norm{\widetilde{\theta} - \theta_0}^2\big).
\]
Write $\widehat{A} := (\widehat{G}'\widehat{\Omega}\widehat{G})^{-1}\widehat{G}'\widehat{\Omega}$, which satisfies $\widehat{A}\widehat{G} = I_d$. When $\widehat{G} = \partial_\theta \widehat{M}^{(m)}(\widetilde{\theta})$, substituting the expansion above into the one-step update~\eqref{eq:gmm-onestep} cancels the pilot error $\widetilde{\theta} - \theta_0$ identically:
\begin{align*}
 \thh_{\rm 1\text{-}step}^{(m)} - \theta_0
 &= (\widetilde{\theta} - \theta_0) - \widehat{A}\Big[\widehat{M}^{(m)}(\theta_0) + \widehat{G}(\widetilde{\theta} - \theta_0) + O_p\big(\norm{\widetilde{\theta} - \theta_0}^2\big)\Big] \\
 &= -\widehat{A}\,\widehat{M}^{(m)}(\theta_0) + O_p\big(\norm{\widetilde{\theta} - \theta_0}^2\big).
\end{align*}
If another consistent Jacobian estimator $\widehat{G}$ is used in place of $\partial_\theta \widehat{M}^{(m)}(\widetilde{\theta})$, the difference $(\partial_\theta \widehat{M}^{(m)}(\widetilde{\theta}) - \widehat{G})(\widetilde{\theta} - \theta_0)$ contributes an additional remainder of order $O_p(r_{G,n})$, which is $o_p(n^{-1/2})$ by hypothesis. Since $G_0$ has full column rank $d$ and $\Omega \succ 0$, the continuous mapping theorem gives $\widehat{A} - A_0 = O_p(\norm{\widehat{G} - G_0} + \norm{\widehat{\Omega} - \Omega})$, where $A_0 := (G_0'\Omega G_0)^{-1}G_0'\Omega$. Replacing $\widehat{A}$ by $A_0$ therefore incurs an error of order
\[
 O_p\Big(\big(\norm{\widehat{G} - G_0} + \norm{\widehat{\Omega} - \Omega}\big)\norm{\widehat{M}^{(m)}(\theta_0)}\Big)
 = o_p\big(n^{-1/2} + \norm{b_m}\big),
\]
which yields~\eqref{eq:gmm-expansion}. For a consistent minimizer, integrate the sample Jacobian from $\theta_0$ to the minimizer. This integrated matrix and the Jacobian at the minimizer both converge to $G_0$. Substitution in the first-order condition expresses the estimation error as $-(A_0+o_p(1))\widehat M^{(m)}(\theta_0)$ since $G_0'\Omega G_0$ is nonsingular. Theorem~\ref{prop:mth-order} and Proposition~\ref{prop:univ-mth} supply the direct, counterfactual, and universal working-model orthogonality orders in Part~(1).

\emph{Routine verification: Joint asymptotic normality, jackknife covariance, and Hansen $J$-test.}
For Part~(2), applying the Hoeffding decomposition and Chebyshev bound of Theorem~\ref{prop:oracle3} to each fixed coordinate $j = 1, \dots, r$ of $\widehat{M}^{(m)}(\theta_0)$ gives
\[
 \sqrt{n}\,\widehat{M}^{(m)}(\theta_0)
 = \frac{1}{\sqrt{n}}\sum_{i=1}^{n} \psi_{\rm eff}(W_i, \theta_0) + o_p(1)
 \ad N(0, \Sigma_M)
\]
whenever $\sqrt{n}\,b_m = o_p(1)$ under the projection assumptions. Premultiplying by $-A_0$ and applying Slutsky's theorem yields $\sqrt{n}(\thh_{\rm 1\text{-}step}^{(m)} - \theta_0) \ad N(0, A_0\Sigma_M A_0')$. For order 3 and any $\theta$ in a neighborhood of $\theta_0$, let $\widehat{M}_{-s}^{(3)}(\theta)$ denote the delete-one moment vector evaluated at $\theta$ after omitting observation $s$, and set $\overline{M}_{\rm jack}(\theta) := n^{-1}\sum_{s=1}^n \widehat{M}_{-s}^{(3)}(\theta)$. Multiplying the usual $(n - 1)/n$ delete-one jackknife covariance of $\widehat{M}^{(3)}(\theta)$ by $n$ yields the $\sqrt{n}$-scale rescaled jackknife covariance matrix at the pilot $\widetilde{\theta}$:
\[
 \widehat{\Sigma}_M
 := \widehat{\Sigma}_M(\widetilde{\theta})
 := (n - 1)\sum_{s=1}^{n}\big(\widehat{M}_{-s}^{(3)}(\widetilde{\theta}) - \overline{M}_{\rm jack}(\widetilde{\theta})\big)\big(\widehat{M}_{-s}^{(3)}(\widetilde{\theta}) - \overline{M}_{\rm jack}(\widetilde{\theta})\big)'.
\]
All coordinates use the same deleted record, so deletion commutes with taking contrasts. At $\theta_0$, the first projection contributes the sample covariance of the effective scores. Conditional $L^2$ convergence to $\psi_*$ and the ordinary law of large numbers for $\psi_*\psi_*'$ give convergence to $\Sigma_M$. For each pure canonical component of order $j\ge2$, the expected jackknife variance is $j(n-1)/(n-j)$ times its variance by the delete-one identity in Theorem~\ref{prop:jackknife3}. After rescaling by $n$ its expected contribution is $o_p(1)$ conditional on training. Conditional Markov and Cauchy--Schwarz control the diagonal and cross terms in the covariance matrix. Finally the derivative bound for $D_s$ gives $n^{-1}\sum_s\|D_s(\widetilde\theta)-D_s(\theta_0)\|^2=O_p(\|\widetilde\theta-\theta_0\|^2)=o_p(1)$. A further application of Cauchy--Schwarz proves consistency at the pilot.

Finally, because the limiting covariance $\Sigma_M$ is positive definite ($\Sigma_M \succ 0$) and $\widehat{\Sigma}_M \to_p \Sigma_M$, the matrix $\widehat{\Sigma}_M$ is invertible with probability tending to one, and the continuous mapping theorem gives $\widehat{\Sigma}_M^{-1} \to_p \Sigma_M^{-1}$ and $\widehat{\Sigma}_M^{-1/2} \to_p \Sigma_M^{-1/2}$. When $r > d$ and $\widehat{\Omega} = \widehat{\Sigma}_M^{-1}$, substituting the linear expansion~\eqref{eq:gmm-expansion} into the first-order expansion of $\widehat{M}^{(3)}(\thh_{\rm 1\text{-}step}^{(3)})$ yields
\[
 \sqrt{n}\,\widehat{\Sigma}_M^{-1/2}\widehat{M}^{(3)}(\thh_{\rm 1\text{-}step}^{(3)})
 = \big(I_r - P_{G}\big)\,\sqrt{n}\,\Sigma_M^{-1/2}\widehat{M}^{(3)}(\theta_0) + o_p(1),
\]
where
\[
 P_G := \Sigma_M^{-1/2}G_0\big(G_0'\Sigma_M^{-1}G_0\big)^{-1}G_0'\Sigma_M^{-1/2}
\]
is an orthogonal projection of rank $d$. Because $I_r - P_G$ is idempotent of rank $r - d$ and $\sqrt{n}\,\Sigma_M^{-1/2}\widehat{M}^{(3)}(\theta_0) \ad N(0, I_r)$, the squared Euclidean norm $J_n^{(3)}$ converges in distribution to $\chi^2_{r-d}$.
If $\sqrt n b_m\to_p b$, the centered moment has the same Gaussian limit, and adding its drift shifts the standardized mean by $\Sigma_M^{-1/2}b$. Projection gives the noncentrality in Part (3), while premultiplication by $-A_{0,L}$ gives the stated mean for the parameter estimate.

\emph{Part~(3): Induction for fixed $L$-step iterated Newton--GMM.}
Fix $L \ge 1$ and suppose $\norm{\widehat{\theta}^{(0)} - \theta_0} = o_p(n^{-2^{-(L+1)}})$ and $b_m = O_p(n^{-1/2})$, so that $\widehat{M}^{(m)}(\theta_0) = O_p(n^{-1/2})$. We show by induction on $t \in \{0, 1, \dots, L\}$ that $\norm{\widehat{\theta}^{(t)} - \theta_0} = O_p(n^{-1/2}) + o_p(n^{-2^{t - L - 1}})$. The base case $t = 0$ holds by hypothesis. Assume the claim holds for $t - 1 \le L - 1$, so in particular $\widehat{\theta}^{(t-1)} \to_p \theta_0$. Because the training-sample map $\theta \mapsto \widehat{\alpha}_j(\cdot; \theta)$ is fixed on $\calT$ and smooth near $\theta_0$, the exact one-step linearization of Part~(1) with $\widehat{G}_t = \partial_\theta \widehat{M}^{(m)}(\widehat{\theta}^{(t-1)})$ and $\widehat{A}_t := (\widehat{G}_t'\widehat{\Omega}_t\widehat{G}_t)^{-1}\widehat{G}_t'\widehat{\Omega}_t \to_p A_{0,t}$ yields
\[
 \widehat{\theta}^{(t)} - \theta_0
 = -\widehat{A}_t\,\widehat{M}^{(m)}(\theta_0) + O_p\big(\norm{\widehat{\theta}^{(t-1)} - \theta_0}^2\big).
\]
Using $\widehat{M}^{(m)}(\theta_0) = O_p(n^{-1/2})$ and squaring the induction hypothesis gives
\[
 \norm{\widehat{\theta}^{(t)} - \theta_0}
 = O_p(n^{-1/2}) + O_p\big(n^{-1}\big) + o_p\big(n^{-2^{t - L - 1}}\big)
 = O_p(n^{-1/2}) + o_p\big(n^{-2^{t - L - 1}}\big),
\]
completing the induction. In particular, at step $L - 1$ we obtain $\norm{\widehat{\theta}^{(L-1)} - \theta_0} = O_p(n^{-1/2}) + o_p(n^{-1/4}) = o_p(n^{-1/4})$. Applying Parts~(1) and~(2) to the final step $t = L$ with pilot $\widehat{\theta}^{(L-1)}$ establishes the linear expansion~\eqref{eq:gmm-expansion} with $\Omega = \Omega_L$ and consistency $\widehat{\Sigma}_M(\widehat{\theta}^{(L-1)}) \to_p \Sigma_M$, and under the root-$n$ bias condition $b_m = o_p(n^{-1/2})$ of Part~(2) yields asymptotic normality $\sqrt{n}(\widehat{\theta}^{(L)} - \theta_0) \ad N(0, A_{0,L}\Sigma_M A_{0,L}')$ and the $\chi^2_{r-d}$ Hansen $J$-limit.
\end{proof}

\subsection{Additional result: Universal \texorpdfstring{$m$}{m}-th order expansion for \texorpdfstring{$Y$}{Y}-dependent functionals}\label{app:universal-mth}

When a general functional $\theta_0 = \E[\phi(W, g_0)]$ depends directly on $Y$ (such as non-quadratic residual risk $\E[\rho(Y - g_0(X))]$, propensity-weighted outcomes $\E[Y w(D, g_0(X))]$, or nonlinear control-function moments) so that higher-order Riesz representers are unknown conditional expectations, pairing $D^r\phi(W_i, \gh)$ with $\widehat{\varepsilon}_i$ leaks $\Cov(D^r\phi(W_i, \gh), Y_i \mid X_i)$. Instead, one can expand $\phi(W, g_0) = \phi(W, \gh - \delta_g)$ via Gateaux derivatives,
\begin{align}\label{eq:general-taylor}
 \theta_0
 &= \E[\phi(W, \gh)]
    - \E\big[D^1\phi(W, \gh)[\delta_g]\big] \nonumber\\
 &\qquad + \sum_{r=2}^{m-1} \frac{(-1)^r}{r!}\,\E\big[D^r\phi(W, \gh)[\delta_g^{\otimes r}]\big]
    + R_m(\delta_g),
\end{align}
where $R_m(\delta_g) := (-1)^m\E[\int_0^1(1-t)^{m-1}D^m\phi(W, \gh-t\delta_g)[\delta_g^{\otimes m}]\,dt]/(m-1)!$. Let $\alpha_0(\cdot; \gh) \in L^2(P_X)$ denote the first-order Riesz representer satisfying $\E[D^1\phi(W, \gh)[h]] = \ip{\alpha_0(\cdot; \gh)}{h}$ for all $h \in L^2(P_X)$, and let $\ah(\cdot; \gh)$ be its training estimate with error $\delta_\alpha := \ah(\cdot; \gh) - \alpha_0(\cdot; \gh)$. Starting from the first-order DML estimator
\begin{equation}\label{eq:est1-gen}
 \thh_{\rm gen}^{(1)} := \frac{1}{n}\sum_{i=1}^n \big\{\phi(W_i, \gh) + \ah(X_i; \gh)\widehat{\varepsilon}_i\big\},
\end{equation}
and keeping observation $i$ separate from all $r$ kernel leaves $k_j(\cdot) := \Kh(\cdot, X_j)$ defines the \emph{general universal degree-$m$ estimator} (DDML-GU)
\begin{equation}\label{eq:est-m-univ}
 \thh_{\rm univ}^{(m)}
 := \thh_{\rm gen}^{(1)} - \widehat{B}_{\rm mix}^{(m-1)}
    + \sum_{r=2}^{m-1} \frac{1}{r!}\,\Un^{(r+1)}\Big[D^r\phi(W_i, \gh)[k_{j_1}, \dots, k_{j_r}]\,\widehat{\varepsilon}_{j_1}\cdots\widehat{\varepsilon}_{j_r}\Big],
\end{equation}
where the linear mixed correction uses the same distinct-record chain principle as in~\cite{robins2008,robins2017,ddml2026}. Put $k_x=\Kh(\cdot,x)$ and $L_w(h)=\ah(x;\gh)h(x)-D\phi(w,\gh)[h]$ with $x$ the covariate component of $w$. For $s\ge1$ define
\begin{align*}
 q_s(w_0,\ldots,w_s)&=L_{w_0}(k_{x_1})
     \left\{\prod_{j=1}^{s-1}\Kh(x_j,x_{j+1})\right\}\widehat\varepsilon_s,
 \\
 \widehat B_{\rm mix}^{(m-1)}&=
 \sum_{s=1}^{m-1}(-1)^{s-1}\binom{m-1}{s}\Un^{(s+1)}[q_s].
\end{align*}
For $s=1$ the product is one.

\begin{proposition}[Exact conditional bias of the universal $m$-th order estimator]\label{prop:univ-mth}
Let $n\ge m\ge3$. Conditional on training, suppose the target and score are integrable, and $t\mapsto\phi(W,\gh-t\delta_g)$ is $C^m$ almost surely with an absolutely integrable Taylor remainder. Assume that the derivatives used below are measurable symmetric continuous multilinear forms on the finite-dimensional span of the kernel sections and $\delta_g$, that residual-weighted kernel coordinates are integrable, and that every raw chain, raw star and derivative product in the bias identity is absolutely integrable. Suppose the first derivative has the Riesz representer specified above. Then
\begin{align}\label{eq:bias-m-univ}
 \E[\thh_{\rm univ}^{(m)} \mid \calT] - \theta_0
 &= -\ip{\delta_\alpha}{(I-\Pih)^{m-1}\delta_g} \nonumber\\
 &\quad - \sum_{r=2}^{m-1} \frac{(-1)^r}{r!}\,\E\Big[D^r\phi(W, \gh)\big[\delta_g^{\otimes r} - (\Pih\delta_g)^{\otimes r}\big]\Big]
   - R_m(\delta_g).
\end{align}
In particular, when $\Pih = \Pi$ and $\delta_g \in \calH_k$, $\thh_{\rm univ}^{(m)}$ has bias $-R_m(\delta_g)$ inside $\calH_k$ (with remainder $R_m(\delta_g) = O(\norm{\delta_g}_m^m)$ when $\sup_{0\le t\le1}|D^m\phi(W,\gh-t\delta_g)[h^{\otimes m}]| \lesssim |h(X)|^m$). Without a second-order Riesz representer, the $r = 2$ remainder equals $-\tfrac{1}{2}\E[D^2\phi(W, \gh)[(I + \Pih)\delta_g, (I - \Pih)\delta_g]]$, whose dependence on the Gram error can be linear even under exact regression bias recovery ($\delta_g \in \calH_k$).
\end{proposition}

\begin{proof}[Proof of Proposition~\ref{prop:univ-mth}]
Subtracting the Gateaux Taylor expansion~\eqref{eq:general-taylor} from $\E[\thh_{\rm gen}^{(1)} \mid \calT] = \E[\phi(W, \gh)] - \ip{\alpha_0 + \delta_\alpha}{\delta_g}$ gives
\[
 \E[\thh_{\rm gen}^{(1)} \mid \calT] - \theta_0
 = -\ip{\delta_\alpha}{\delta_g}
   - \sum_{r=2}^{m-1}\frac{(-1)^r}{r!}\,\E\big[D^r\phi(W, \gh)[\delta_g^{\otimes r}]\big]
   - R_m(\delta_g).
\]
Integrating the terminal residual conditional on its covariate gives $-\delta_g$. Each link to its left applies $\Pih$, and $\E[L_W(h)\mid\calT]=\ip{\delta_\alpha}{h}$. Hence $\E[q_s\mid\calT]=-\ip{\delta_\alpha}{\Pih^s\delta_g}$. The binomial identity $\sum_{s=1}^{m-1}(-1)^{s-1}\binom{m-1}{s}\Pih^s=I-(I-\Pih)^{m-1}$ gives the first term in~\eqref{eq:bias-m-univ}. For each $r \in \{2, \dots, m - 1\}$, applying Part~(1) of Lemma~\ref{lem:ustat-engine} with $L_i[h_1, \dots, h_r] := D^r\phi(W_i, \gh)[h_1, \dots, h_r]$ gives
\[
 \frac{1}{r!}\,\E\big[D^r\phi(W_i, \gh)[k_{j_1}, \dots, k_{j_r}]\,\widehat{\varepsilon}_{j_1}\cdots\widehat{\varepsilon}_{j_r} \mid \calT\big]
 = \frac{(-1)^r}{r!}\,\E\big[D^r\phi(W, \gh)[(\Pih\delta_g)^{\otimes r}]\big].
\]
Adding these terms to $\E[\thh_{\rm gen}^{(1)} - \widehat{B}_{\rm mix}^{(m-1)} \mid \calT] - \theta_0$ establishes~\eqref{eq:bias-m-univ}. Factoring $\delta_g^{\otimes 2} - (\Pih\delta_g)^{\otimes 2}$ by symmetry of $D^2\phi$ yields the $r = 2$ expression $-\tfrac{1}{2}\E[D^2\phi(W, \gh)[(I + \Pih)\delta_g, (I - \Pih)\delta_g]]$. For parallel regressions the argument applies coordinate by coordinate, with $\Pih=\operatorname{diag}(\Pih_1,\ldots,\Pih_q)$. Each star argument is a vector of residual-weighted kernel sections, with no further residual multiplier. Each chain sums over coordinates and keeps the same coordinate along all links.
\end{proof}
For an outcome observed only when $I_a=D^{(a)}=1$, let $p_a(x)=\Pr(I_a=1\mid X^{(a)}=x)$ be bounded away from zero and use $d\nu_a=p_a\,dP_{X^{(a)}}$ for the inner product and kernel in coordinate $a$. If $\alpha_{0,a}$ represents the derivative under $P_{X^{(a)}}$, its representer under $\nu_a$ is $\beta_{0,a}=\alpha_{0,a}/p_a$. The first correction uses $\sum_a I_a\widehat\beta_a(X^{(a)})\widehat\varepsilon^{(a)}$, and the chain starts with
\[
 L_W(h)=\sum_a I_a\widehat\beta_a(X^{(a)})h_a(X^{(a)})-D\phi(W,\gh)[h].
\]
Multiply each subsequent coordinate-$a$ chain record and each coordinate-$a$ star leaf by its own $I_a$. Then $\E L_W(h)=\sum_a\langle\widehat\beta_a-\beta_{0,a},h_a\rangle_{\nu_a}$, and each link integrates against $\nu_a$ since $\E[I_a\widehat\varepsilon^{(a)}\mid X^{(a)},\calT]=-p_a\delta_{g,a}$. Thus~\eqref{eq:bias-m-univ} holds with these inner products and representer errors, provided the moment and its derivatives are observed and the stated integrability conditions hold. Fully observed coordinates use $I_a=p_a=1$.

\section{Additional Computational Experiments}\label{app:extra-sim}

This appendix collects three supplementary Monte Carlo designs supporting Section~\ref{sec:estimators} and Section~\ref{sec:conclusion}: high-dimensional $p = 120$ cross-fitting and one-sided bias-aware sensitivity intervals (Design~C.1), finite-order bias and variance and successive-difference order selection (Design~C.2), and Shannon-entropy expansion-point overshoot alongside 3-record cubic completion $Q_3$ (Design~C.3).

\subsection{Design C.1: High-dimensional cross-fitting and bias-aware intervals (\texorpdfstring{$p = 120$}{p = 120})}

We test 5-fold cross-fitting on $N = 1{,}000$ observations with $p = 120$ independent standard normal covariates ($100$ replications). Binary choices follow $Y \sim \operatorname{Bernoulli}(\operatorname{expit}(0.75 + X'\beta_0))$, where the $120$-dimensional coefficient vector $\beta_0$ combines $5$ strong signals $(0.85, -0.75, 0.65, -0.55, 0.45)$ with a quadratically decaying tail $\beta_{0,j} = 1/j^2$ for $j = 6, \dots, 120$. We compare two ways of training the $L^1$-penalized logistic regression pilot $\gh$ ($\lambda = 0.035$) and the Ridge residual direction $\widehat{f}$ inside each training fold: \emph{split} (60\% of training data for $\gh$ and 40\% for $\widehat{f}$) and \emph{nested} (100\% of training data for $\gh$, with $\widehat{f}$ fitted on inner 2-fold out-of-fold residuals). On the 3-dimensional working space $\calH_3 = \operatorname{span}\{1, \gh, \widehat{f}\}$, we benchmark ordinary first-order DML against DDML-U3, DDML-JLOO, and two pilot-boosted DML baselines that shift $\gh \mapsto \operatorname{clip}(\gh + \widehat{f}, 0.04, 0.94)$ (where $\operatorname{clip}(u, a, b) := \min(\max(u, a), b)$) on the training fold before scoring at order 1 (Boosted DML) or order 2 (Boosted DDML-U2).

The base and boosted pilots used in the scores are clipped to $[0.04,0.94]$. For JLOO, let $v$ denote the raw updated prediction and $v_c$ its clipped value, with bounds $[0.02,0.96]$ for surplus and $[0.03,0.97]$ for entropy. The simulated score is $\phi(v_c)+\phi'(v_c)(Y-v)+\phi''(v_c)\widehat v_{-i}/2$, where $\widehat v_{-i}$ estimates the variance of the raw update. The smooth-score theorem applies to this implementation if clipping changes the expected score by a negligible amount at the scale of interest. The population targets use the original, unclipped functions at the true probabilities.

\begin{table}[!htbp]
\centering
\caption{Design C.1: High-dimensional 5-fold cross-fitting.}
\label{tab:design3}
\scriptsize\setlength{\tabcolsep}{2.4pt}
\begin{tabular}{@{}lrrrrrrrr@{}}
\toprule
 & \multicolumn{4}{c}{McFadden surplus ($\theta_0 = 1.3463$)} & \multicolumn{4}{c}{Shannon entropy ($\theta_0 = 0.5033$)} \\
\cmidrule(lr){2-5}\cmidrule(lr){6-9}
Estimator (scheme) & Bias & SD & Bias/SD & RMSE & Bias & SD & Bias/SD & RMSE \\
\midrule
DML (split) & $-0.1019$ & 0.0618 & $-1.65$ & 0.1190 & $+0.0288$ & 0.0164 & $+1.76$ & 0.0331 \\
Boosted DML (split) & $-0.2465$ & 0.0844 & $-2.92$ & 0.2604 & $+0.0807$ & 0.0218 & $+3.71$ & 0.0836 \\
Boosted DDML-U2 (split) & $+0.1845$ & 0.1403 & $+1.31$ & 0.2314 & $-0.0104$ & 0.0187 & $-0.56$ & 0.0213 \\
DDML-U3 (split) & $-0.0467$ & 0.0796 & $-0.59$ & 0.0919 & $+0.0141$ & 0.0170 & $+0.83$ & 0.0220 \\
DDML-JLOO (split) & $-0.0948$ & 0.0704 & $-1.35$ & 0.1179 & $+0.0254$ & 0.0149 & $+1.71$ & 0.0294 \\
\midrule
DML (nested) & $-0.0958$ & 0.0614 & $-1.56$ & 0.1137 & $+0.0251$ & 0.0153 & $+1.64$ & 0.0293 \\
Boosted DML (nested) & $-0.1586$ & 0.0841 & $-1.89$ & 0.1794 & $+0.0473$ & 0.0211 & $+2.24$ & 0.0518 \\
Boosted DDML-U2 (nested) & $+0.0519$ & 0.0977 & $+0.53$ & 0.1102 & $-0.0012$ & 0.0170 & $-0.07$ & 0.0169 \\
DDML-U3 (nested) & $-0.0322$ & 0.0765 & $-0.42$ & 0.0826 & $+0.0080$ & 0.0163 & $+0.49$ & 0.0181 \\
DDML-JLOO (nested) & $-0.0818$ & 0.0694 & $-1.18$ & 0.1070 & $+0.0194$ & 0.0141 & $+1.38$ & 0.0240 \\
\bottomrule
\end{tabular}
\par\smallskip\noindent\parbox{\linewidth}{\footnotesize\emph{Notes:} High-dimensional 5-fold cross-fitting ($p = 120$, $N = 1{,}000$, 100 replications, $L^1$-penalized logistic pilot, $\beta_{0,j} = 1/j^2$ for $j = 6, \dots, 120$) comparing split ($\rho_{\calH_3} = 0.715$) versus nested ($\rho_{\calH_3} = 0.608$) residual training, $k = 3$ for DDML-U3 and DDML-JLOO, and pilot-boosted baselines Boosted DML and Boosted DDML-U2 using $\gh + \widehat{f}$.}
\end{table}

Nested residual training reduced the estimated proportion of regression error outside the working space from 0.715 to 0.608. On McFadden surplus, nested DDML-U3 reduced absolute bias by 66\% relative to nested DML ($-0.0958$ to $-0.0322$), and RMSE fell from 0.1137 to 0.0826. On Shannon entropy the corresponding reduction in absolute bias was 68\% ($+0.0251$ to $+0.0080$), and RMSE fell from 0.0293 to 0.0181. Nested Boosted DDML-U2 had RMSE 0.0169 for entropy. The targets in Table~\ref{tab:design3} integrate each functional against the Gaussian index in the stated design.

\begin{table}[!htbp]
\centering
\caption{Design C.1: Coverage under a common signed sensitivity rule and unadjusted interval widths.}
\label{tab:design3-cov}
\scriptsize\setlength{\tabcolsep}{2.6pt}
\begin{tabular}{@{}lrrrrrrrr@{}}
\toprule
 & \multicolumn{4}{c}{McFadden surplus ($\theta_0 = 1.3463$)} & \multicolumn{4}{c}{Shannon entropy ($\theta_0 = 0.5033$)} \\
\cmidrule(lr){2-5}\cmidrule(lr){6-9}
Estimator (scheme) & $q_Y=0\%$ & $q_Y=2\%$ & $q_Y=5\%$ & Width & $q_Y=0\%$ & $q_Y=2\%$ & $q_Y=5\%$ & Width \\
\midrule
DML (split) & 0.43 & 0.64 & 0.90 & 0.197 & 0.34 & 0.57 & 0.89 & 0.046 \\
Boosted DML (split) & 0.15 & 0.30 & 0.52 & 0.325 & 0.02 & 0.06 & 0.20 & 0.073 \\
Boosted DDML-U2 (split) & 0.80 & 0.80 & 0.80 & 0.503 & 0.92 & 0.93 & 0.93 & 0.073 \\
DDML-U3 (split) & 0.89 & 0.94 & 0.97 & 0.306 & 0.81 & 0.93 & 0.98 & 0.060 \\
DDML-JLOO (split) & 0.69 & 0.84 & 0.96 & 0.260 & 0.41 & 0.66 & 0.97 & 0.047 \\
\midrule
DML (nested) & 0.48 & 0.66 & 0.92 & 0.194 & 0.38 & 0.64 & 0.91 & 0.044 \\
Boosted DML (nested) & 0.45 & 0.60 & 0.83 & 0.300 & 0.26 & 0.41 & 0.70 & 0.067 \\
Boosted DDML-U2 (nested) & 0.94 & 0.95 & 0.96 & 0.352 & 0.91 & 0.95 & 0.95 & 0.064 \\
DDML-U3 (nested) & 0.93 & 0.96 & 0.98 & 0.301 & 0.89 & 0.98 & 0.99 & 0.060 \\
DDML-JLOO (nested) & 0.71 & 0.89 & 0.97 & 0.253 & 0.61 & 0.86 & 0.98 & 0.047 \\
\bottomrule
\end{tabular}
\par\smallskip\noindent\parbox{\linewidth}{\footnotesize\emph{Notes:} Empirical coverage in 100 replications ($p=120$, $N=1{,}000$, five folds). Width is the mean length of the unadjusted 95\% interval. Positive $q_Y$ widens the upper endpoint for surplus and the lower endpoint for entropy across all rows. Within each training scheme all rows use the same residual and curvature calibration. DML and boosted DML require budgets for their respective full pilot errors; the U2 curvature product can have either sign. Fold variances are combined with squared fold weights. Within folds we use score variances for DML and boosted DML, delete-one jackknives for U2 and U3, and a fixed 20-group jackknife for JLOO. This fixed-group choice is a design-specific calibration. Proposition~\ref{prop:bias-aware} applies when the estimator's signed bias budget and standard-error assumptions hold.}
\end{table}

Table~\ref{tab:design3-cov} reports empirical coverage of nominal 95\% intervals in 100 replications. The unadjusted DML intervals covered McFadden surplus in 43\%--48\% of replications and Shannon entropy in 34\%--38\%. For nested DDML-U3, the three sensitivity settings $q_Y=0\%,2\%,5\%$ gave coverages of 93\%, 96\%, and 98\% for surplus, and 89\%, 98\%, and 99\% for entropy. The average unadjusted surplus interval had width 0.301 for nested DDML-U3 and 0.352 for nested Boosted DDML-U2. At $q_Y=2\%$, average widths under one-sided and symmetric widening of the nested DDML-U3 intervals were 0.3406 and 0.3801 for surplus and 0.0701 and 0.0801 for entropy.

\subsection{Design C.2: Bias and variance across five orders of debiasing}

To isolate the effect of the debiasing order in Theorem~\ref{prop:mth-order}, we generate $n = 400$ binary choices ($500$ replications) with $Z_1 \sim \operatorname{Uniform}[-1, 1]$, true choice probability $g_0(Z_1) = 0.72 + 0.16 Z_1 \in [0.56, 0.88]$ (giving $\theta_0 = \E[-\log(1 - g_0(Z_1))] = 1.3337$), and a large downward miscalibration $\delta_g(Z_1) = -0.26 - 0.10 Z_1$ (so $\gh(Z_1) = g_0(Z_1) + \delta_g(Z_1) \in [0.40, 0.52]$ sits well inside the unit interval) whose shape is captured exactly up to scale by the rank-one learned direction ($\delta_g \in \calH_1 = \operatorname{span}\{\widehat{f}\}$). Using Newton's $O(nm^2)$ power-sum recurrence~\eqref{eq:newton} for McFadden consumer surplus $\phi^{(r)}(g) = (r-1)!/(1-g)^r$, we evaluate $\thh^{(m)}$ for $m = 1, 2, 3, 4, 5$ alongside $\thh_{\rm JLOO}$.

\begin{table}[!htbp]
\centering
\caption{Design C.2: Orders 1 through 5 (DDML-U$m$) and DDML-JLOO on McFadden surplus.}
\label{tab:design4}
\footnotesize\setlength{\tabcolsep}{5.5pt}
\begin{tabular}{@{}lrrrrrr@{}}
\toprule
Metric & DML & DDML-U2 & DDML-U3 & DDML-U4 & DDML-U5 & DDML-JLOO \\
\midrule
Bias & $-0.2264$ & $-0.0972$ & $-0.0488$ & $-0.0272$ & $-0.0166$ & $-0.0039$ \\
Standard deviation & 0.0415 & 0.0619 & 0.0724 & 0.0791 & 0.0833 & 0.0872 \\
RMSE & 0.2301 & 0.1152 & 0.0873 & 0.0837 & 0.0849 & 0.0873 \\
\bottomrule
\end{tabular}
\par\smallskip\noindent\parbox{\linewidth}{\footnotesize\emph{Notes:} McFadden consumer surplus with $n = 400$, 500 replications, and a rank-one learned kernel.}
\end{table}

\begin{figure}[!htbp]
\centering
\includegraphics[width=0.96\linewidth]{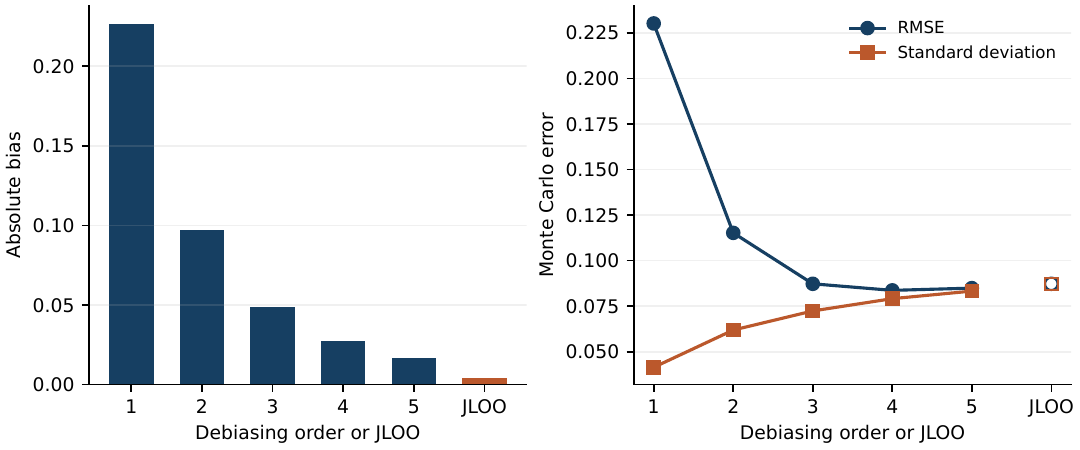}
\caption{Design C.2. Absolute bias (left), and RMSE and standard deviation (right), for DDML-U1 through DDML-U5 and DDML-JLOO.}
\label{fig:design4}
\end{figure}

Absolute bias declined at each successive order, from 0.2264 at order 1 to 0.0166 at order 5. The standard deviation increased from 0.0415 to 0.0833. Order 4 attained the smallest RMSE, 0.0837. DDML-JLOO, reported as a separate estimator, had absolute bias 0.0039 and RMSE 0.0873.

On an independent set of 500 replications, we minimized the criterion in Section~\ref{sec:conclusion} over orders 1 through 4. This implementation normalizes the feature on the evaluation sample and estimates variance by deleting each of 20 groups in turn. The fixed-order comparison in Table~\ref{tab:design4} uses an independently normalized feature. The criterion selected orders 2, 3, and 4 in 24.4\%, 74.4\%, and 1.2\% of replications. The adaptive estimate had bias $-0.0556$ and RMSE 0.0980. On the same draws, the RMSEs of fixed orders 2, 3, and 4 were 0.1132, 0.0855, and 0.0820.

\subsection{Design C.3: Entropy overshoot and quadratic-in-error cubic completion (\texorpdfstring{$Q_3$}{Q3})}

\begin{remark}[Quadratic-in-error cubic completion and 3-record implementation]\label{rem:cubic-completion}
In the exact order-3 bias identity~\eqref{eq:bias3-direct} of Corollary~\ref{prop:bias-direct}, the cubic remainder $\tfrac{1}{6}\E[\phi^{(3)}\delta_g(\delta_g^2 - (\Pih\delta_g)^2)]$ is linear in the approximation error $\eta_g := (I - \Pih)\delta_g$. Write $\Delta_g := \Pih\delta_g$ and expand the updated one-step score $\phi(\gh - \Delta_g) + \phi'(\gh - \Delta_g)(Y - \gh + \Delta_g)$ to third order. That expansion suggests replacing $+\tfrac{1}{6}\Un^{(3)}[\phi_i^{(3)}\Kh(X_i, X_j)\Kh(X_i, X_\ell)\widehat{\varepsilon}_i\widehat{\varepsilon}_j\widehat{\varepsilon}_\ell]$ by
\begin{align*}
 &\quad +\frac{1}{2}\,\Un^{(3)}\big[\phi_i^{(3)}\Kh(X_i, X_j)\Kh(X_i, X_\ell)\widehat{\varepsilon}_i\widehat{\varepsilon}_j\widehat{\varepsilon}_\ell\big] \\
 &\quad -\frac{1}{3}\,\Un^{(4)}\big[\phi_i^{(3)}\Kh(X_i, X_j)\Kh(X_i, X_\ell)\Kh(X_i, X_q)\widehat{\varepsilon}_j\widehat{\varepsilon}_\ell\widehat{\varepsilon}_q\big].
\end{align*}
By the algebraic identity $\delta_g^3 - 3\delta_g \Delta_g^2 + 2\Delta_g^3 = \eta_g^2(\delta_g + 2\Delta_g)$, this replacement makes the cubic remainder \emph{quadratic} in $\eta_g$, namely $+\tfrac{1}{6}\E[\phi^{(3)} \eta_g^2(\delta_g + 2\Delta_g)]$.

For a rank-one kernel $\Kh(x, x') = f(x)f(x')$ with $V_j := f(X_j)\widehat{\varepsilon}_j$ and $\mu_V := -\E[V_j \mid \calT]$, we can even keep the U-statistic degree at three. Center $L_j := -V_j - \mu_*$ around a training slope estimate $\mu_*$, and replace the degree-4 term with $+\tfrac{1}{3}Q_3$, where
\[
 Q_3 := \sum_{s=0}^{2}\binom{3}{s}\mu_*^{3-s}\Un^{(s+1)}\big[D_{3,i}L_{j_1}\cdots L_{j_s}\big]
        + \widehat{d}_3\,\Un^{(3)}\big[L_{j_1}L_{j_2}L_{j_3}\big],
\]
with $D_{3,i} := \phi_i^{(3)}f(X_i)^3$ and $\widehat{d}_3$ estimating $d_3 := \E[D_{3,i} \mid \calT]$. By the binomial theorem, $\E[Q_3 \mid \calT] = d_3 \mu_V^3 + (\widehat{d}_3 - d_3)(\mu_V - \mu_*)^3$, preserving $O(n)$ computation with at most three records per term.
Here $\mu_*$ and $\widehat d_3$ are training-measurable. The feasible estimator adds $(\widehat d_3-d_3)(\mu_V-\mu_*)^3/3$ to the cubic bias displayed above. A root-$n$ comparison with the oracle coefficient requires this product to be $o_p(n^{-1/2})$; either exact calibration makes it zero. The $O(n)$ evaluation of $Q_3$ was verified against brute-force triple summation to machine precision ($< 10^{-14}$ relative error).
\end{remark}

We examine two complementary designs at $n = 1{,}000$ ($400$ replications) on five independent $\operatorname{Bernoulli}(1/2)$ covariates $(X_0, X_1, X_2, X_3, X_4)$ with $S_0 := 2X_0 - 1$, $U_1 := X_1 X_2$, and $U_2 := X_3 X_4$. In Panel~A (expansion-point overshoot on Shannon entropy, illustrating Section~\ref{sec:rank1}), $g_0(X) = 0.12 + 0.03 S_0 + 0.60 U_1 + 0.10 U_2$ ($\theta_0 = 0.4423$) and $Y \sim \operatorname{Bernoulli}(g_0(X))$. Given the exact error direction $f \propto 0.60(U_1 - 0.25) + 0.10(U_2 - 0.25)$, we compare starting from the weak pilot $\gh_{\rm weak} = 0.295 + 0.03 S_0$ with starting from the half-updated pilot $\gh_{\rm half} = \tfrac{1}{2}(\gh_{\rm weak} + g_0)$. The weak pilot is an intentional stress test in which an omitted interaction jump of $+0.60$ pushes $|\delta_g| \le 0.525$ outside the Taylor radius of convergence of $H(g)$ around $\gh_{\rm weak} \approx 0.30$.

In Panel~B (cubic regression asymmetry with imperfect regression bias recovery), $g_0(X) = 0.50 + 0.20 S_0 + 1.20(U_1 - 0.25) + 0.50(U_2 - 0.25)$, $Y = g_0(X) + U$ with $U \sim N(0, 0.60^2)$, the pilot is $\gh(X) = 0.50 + 0.20 S_0$, and the target is $\theta_0 = \E[(g_0(X) - 0.5)^3] = 0.1737$. The learned direction $f \propto U_1 - 0.25$ omits the second interaction $U_2$ ($\rho_{\calH} = 0.385$). We compare ordinary DML, order~2, standard order~3 ($\thh^{(3)}$), the 3-record cubic-completed estimator ($\thh_{Q_3}^{(3)}$ from Remark~\ref{rem:cubic-completion}), and DDML-JLOO.

\begin{table}[!htbp]
\centering
\caption{Design C.3: Expansion-point overshoot and cubic completion.}
\label{tab:design5}
\footnotesize\setlength{\tabcolsep}{4.5pt}
\begin{tabular}{@{}llrrrr@{}}
\toprule
Panel and design & Estimator & Bias & SD & RMSE & 95\% Cov. \\
\midrule
Panel A: Shannon entropy & DML & $+0.1617$ & 0.0133 & 0.1622 & 0.000 \\
(weak pilot $\gh_{\rm weak}$, & DDML-U2 & $-0.0064$ & 0.0193 & 0.0203 & 0.925 \\
exact direction) & DDML-U3 & $+0.0273$ & 0.0164 & 0.0318 & 0.583 \\
 & DDML-JLOO & $-0.0002$ & 0.0196 & 0.0196 & 0.920 \\
\midrule
Panel A: Shannon entropy & DML & $+0.0445$ & 0.0123 & 0.0462 & 0.043 \\
(half-updated pilot $\gh_{\rm half}$, & DDML-U2 & $+0.0049$ & 0.0172 & 0.0178 & 0.940 \\
exact direction) & DDML-U3 & $+0.0032$ & 0.0180 & 0.0183 & 0.948 \\
 & DDML-JLOO & $+0.0016$ & 0.0187 & 0.0188 & 0.938 \\
\midrule
Panel B: Cubic asymmetry & DML & $-0.1737$ & 0.0031 & 0.1737 & 0.000 \\
($\E[(g_0 - 0.5)^3]$, & DDML-U2 & $-0.1733$ & 0.0108 & 0.1736 & 0.000 \\
$\rho_{\calH} = 0.385$) & DDML-U3 ($\thh^{(3)}$) & $-0.0102$ & 0.0380 & 0.0393 & 0.885 \\
 & DDML-U3 ($Q_3$) & $-0.0121$ & 0.0320 & 0.0342 & 0.928 \\
 & DDML-JLOO & $-0.0121$ & 0.0320 & 0.0342 & 0.928 \\
\bottomrule
\end{tabular}
\par\smallskip\noindent\parbox{\linewidth}{\footnotesize\emph{Notes:} Both panels use $n = 1{,}000$ and 400 replications, with targets obtained by averaging over the 32 equally likely covariate configurations. Panel~A reports Shannon entropy ($\theta_0 = 0.4423$); Panel~B reports cubic regression asymmetry ($\theta_0 = 0.1737$, $\rho_{\calH} = 0.385$). Panel~A uses the same stabilized JLOO entropy score as Design~C.1. Coverage uses empirical score SEs for DML, pair-projection SEs for DDML-U2 in Panel~A, exact delete-one jackknife SEs for DDML-U3 in Panel~A, and 20-group jackknife SEs for DDML-JLOO and all Panel~B estimators.}
\end{table}

With the weak pilot in Panel A, order 2 had RMSE 0.0203 and order 3 had RMSE 0.0318. After moving the pilot halfway toward the truth, order-3 absolute bias fell from 0.0273 to 0.0032 and empirical coverage rose from 58.25\% to 94.75\%. In Panel B, the standard order-3 correction reduced RMSE from 0.1736 at order 2 to 0.0393. The cubic completion and JLOO both had RMSE 0.0342.

\end{document}